\documentclass[acmsmall,screen,nonacm]{acmart}

\AtBeginDocument{}
\usepackage{algorithm}
\usepackage{algorithmic}
\usepackage{mathtools}
\usepackage{enumitem}
\usepackage{array}
\usepackage{booktabs}
\usepackage{float}
\usepackage{microtype}
\usepackage{url}
\theoremstyle{acmdefinition}
\newtheorem*{runex}{Running example}
\theoremstyle{acmplain}

\newtheorem{theorem}{Theorem}[section]
\newtheorem{proposition}[theorem]{Proposition}
\newtheorem{lemma}[theorem]{Lemma}
\newtheorem{corollary}[theorem]{Corollary}
\newtheorem{definition}[theorem]{Definition}

\DeclareMathOperator{\children}{ch}
\DeclareMathOperator{\rootof}{root}
\DeclareMathOperator{\parentof}{parent}
\DeclareMathOperator{\Nodes}{Nodes}
\DeclareMathOperator{\ValidRun}{ValidRun}
\DeclareMathOperator{\Runs}{Runs}
\DeclareMathOperator{\Pred}{Pred}
\DeclareMathOperator{\Quot}{quot}
\DeclareMathOperator{\Lift}{Lift}
\DeclareMathOperator{\Eq}{Eq}
\DeclareMathOperator{\Fiber}{Fib}
\DeclareMathOperator{\BadPairs}{BadPairs}
\DeclareMathOperator{\ITE}{ITE}
\DeclareMathOperator{\poly}{poly}
\DeclareMathOperator{\Ess}{Ess}
\DeclareMathOperator{\Sol}{Sol}
\DeclareMathOperator{\Bag}{Bag}
\DeclareMathOperator{\width}{width}
\newcommand{\Bool}{\{0,1\}}
\newcommand{\Comp}{\mathsf{Comp}}
\newcommand{\Obs}{\mathsf{obs}}
\newcommand{\Init}{\mathsf{Init}}
\newcommand{\Valid}{\mathsf{Valid}}
\newcommand{\Halt}{\mathsf{Halt}}
\newcommand{\Next}{\mathsf{Next}}
\newcommand{\Step}{\mathsf{Step}}
\newcommand{\Bad}{\mathsf{Bad}}
\newcommand{\Trace}{\mathsf{Trace}}
\newcommand{\Rules}{\mathsf{Rules}}
\newcommand{\CheckValid}{\mathsf{CheckValid}}
\newcommand{\CheckUnsat}{\mathsf{CheckUnsat}}
\newcommand{\TrustedBase}{\mathsf{TCB}}
\newcommand{\OpSem}{\mathfrak E}
\newcommand{\OutcomeTable}{\mathsf{Tab}}
\newcommand{\MinInc}{\operatorname{Min}_{\subseteq}}
\newcommand{\Disc}{\mathcal D}
\newcommand{\DiscClutter}{\mathcal H_Q}
\newcommand{\MinDisc}{\mathcal D^{\min}}
\newcommand{\CompatRel}{\mathcal K}
\newcommand{\Sel}{\mathsf{Sel}}
\newcommand{\InitStates}{\mathsf{InitStates}}
\newcommand{\dmax}{d_{\max}}
\newcommand{\SymRel}{\mathsf{RSym}}
\newcommand{\IdRel}{\mathsf{Id}}
\DeclareMathOperator{\Blocker}{blocker}
\DeclareMathOperator{\Bell}{Bell}
\newcommand{\PBranch}{\mathsf P_{\mathrm{branch}}}
\newcommand{\ArtifactSchema}{\texttt{evm-witness-certificate-v1}}
\newcolumntype{L}[1]{>{\raggedright\arraybackslash}p{#1}}
\acmConference[FSE '27]
{35th ACM Symposium on the Foundations of Software Engineering}
{July 12--16, 2027}
{Shenzhen, China}
\begin{document}
	
	\title[Minimum-Cost Observation Selection]{Minimum-Cost Observation Selection with Reusable Boundary Summaries}
	
	\author{Xin Zhang}
	\authornote{Both authors contributed equally to this research.}
	\email{xin.zhang@ttu.edu}
	\affiliation{
		\department{Department of Computer Science}
		\institution{Texas Tech University}
		\city{Lubbock}
		\state{Texas}
		\country{USA}}
	\author{Na Wang}
	\authornotemark[1]
	\affiliation{
		\institution{Texas Tech University}
		\city{Lubbock}
		\state{Texas}
		\country{USA}}
	\author{Victor S. Sheng}
	\affiliation{
		\department{Department of Computer Science}
		\institution{Texas Tech University}
		\city{Lubbock}
		\state{Texas}
		\country{USA}}

	\begin{abstract}
		Program analysis often runs with some unknown inputs, and measurements such as transaction fields, stored values, or trace events are costly. More challenging is determining which measurements to request, often before any values are seen. Too few, and the analysis may be inconclusive in some cases. Too many, and the cost increases unnecessarily. We investigate how to select these measurements at minimum cost, ensuring their values determine a Boolean analysis result in every possible scenario. These scenarios are called \emph{compatible valuations} of the unknown inputs. A set of observations is \emph{sufficient} if any two compatible valuations with different results differ on some selected observation. If all scenarios were listed in a table, this problem would be weighted hitting set, but the table could be exponentially large. We construct a tree-structured finite-state representation using finite-domain constraint encoding and tree decomposition, and solve the problem on it using dynamic programming. Dynamic programming maintains a table at each tree node, indexed by relations between boundary states that are indistinguishable by the selected observations. We characterize this table precisely. Two partial selections are interchangeable in any context if and only if they induce the same relation. An entry can be deleted without changing any optimum if and only if another has a smaller relation and no higher cost. Budgeted selection is $\mathsf{NP}$-complete on explicit trees and $\Sigma_2^{\mathsf P}$-complete on circuits. For a Boolean encoding of width $t$, the algorithm's runtime is $2^{2^{O(t)}}$ times a polynomial. If this can be reduced to $2^{2^{o(t)}}$, $3$-SAT can be solved in $2^{(n+m)^{o(1)}}$ time. Our implementations agree with exhaustive enumeration for all $40{,}590$ tested selections. Reusing a subtree's table in $7$ to $40$ contexts is $6.9$ to $39.8$ times faster than rebuilding it.
	\end{abstract}


	
	
	\maketitle
	
	\section{Introduction}
	
	Program analysis and verification often face unresolved inputs, states, or environmental choices. In Ethereum smart contract analysis, formal semantics and symbolic analyzers reason about code, state, and execution without acquiring every concrete value \citep{hildenbrandt2018kevm,grishchenko2018semantic,luu2016making,tsankov2018securify}. We study a complementary problem. When the outcome of a bounded analysis must be determined, which transaction fields, stored values, and execution trace measurements, each available individually at its own price, are sufficient? Selecting too few leaves the outcome undetermined in some cases. Selecting too many unnecessarily increases cost. We investigate how to select a set of observations at minimum total cost, whose values determine the specified outcome in every still possible scenario. Unlike in adaptive acquisition, this set is selected before any values are returned, suitable for scenarios where measurement schemes or batch requests must be submitted in advance.
	
	Specifically, known information is a partial description. Consistent with this, there are finitely many possible assignments for unresolved inputs and environment choices. We call them \emph{compatible valuations} or \emph{cases}. Deterministic queries and finite-valued observations are determined by cases. A set of observations is sufficient if and only if it distinguishes any two cases with different outcomes. If all cases are explicitly listed in a result table, the problem becomes the weighted hitting set problem, a formulation that follows existing methods for discernibility and observation selection \citep{skowron1992discernibility,debouk2002sensor,jiang2003sensor,bittner2012symbolic}. However, the size of this table may be exponential in its implicit description.
	
	While tree structures allow constraints to be computed locally \citep{dechter1989tree,freuder1990complexity}, it is insufficient to retain only the minimum-cost observation set for each subtree. Two subtree runs might agree on the selected observations but reach different boundary states—that is, the states where the subtree connects to the rest of the tree. The part outside the subtree is called the context, which may assign different results to them. Therefore, the interface must record which pairs of boundary states two such runs can simultaneously reach. We call this the boundary compatibility relation. With a cost table on this interface, optimization does not require enumerating complete runs. The problem is what information and cost table entries must be retained for reuse.
	
	We prove that whether two observation sets within a subtree can be interchanged in all legal contexts without changing sufficiency depends precisely on whether their boundary compatibility relations are equal. Taking cost into account, comparing by relational inclusion, we determine a unique set of entries that is both non-redundant and retains the optimal value in each context. If the connection between the subtree and the context depends only on a portion of the boundary state information, then retaining only the relations on this portion yields an exact interface. In constraint decomposition, this means first filtering locally, then retaining only variables common to parent and child nodes.
	
	\textbf{Contributions.}
	
	\begin{enumerate}[leftmargin=*]
		
		\item \emph{The exact interface for compositional solving} (Sections \ref{sec:relation-dp} and \ref{sec:interface-lower-bound}). The sufficiency of two observation sets within a subtree is equal in any context if and only if their boundary compatibility relations are equal (Theorem \ref{thm:full-abstraction}). All possible relations between boundary states can occur, so in the worst case there is no smaller correct summary (Theorem \ref{thm:interface-lower-bound}).
		
		\item \emph{An exact pruning criterion} (Sections \ref{sec:projected-interface} and \ref{sec:cost-aware-profiles}). An entry can be deleted without changing the optimal value in any context if and only if there is another entry with no higher cost whose relation is contained in the first entry's relation. The remaining entries form a unique, non-redundant table (Theorem \ref{thm:profile-removal}, Corollary \ref{cor:profile-frontier}). When the connection is fixed, merging boundary states that have the same effect at the parent node yields a smaller exact table (Theorem \ref{thm:projected-interface}, Corollary \ref{cor:parent-interface}).
		
		\item \emph{Algorithms and complexity} (Sections \ref{sec:decomposition}, \ref{sec:relation-dp}, and \ref{sec:boundaries}). The time to solve this problem by dynamic programming over these tables is a factor depending only on the constraint encoding domain size and the tree decomposition width, multiplied by a polynomial in the input length. Therefore, the problem is fixed-parameter tractable in these two parameters. For Boolean encodings, this factor is doubly exponential in the width (Corollary \ref{cor:constraint-treewidth-fpt}). Budgeted selection is NP-complete when the input is an explicit tree and complete at level two of the polynomial hierarchy when the input is a circuit (Theorems \ref{thm:explicit-np} and \ref{thm:sigma-two}). A width-preserving reduction from 3-SAT shows that the doubly exponential dependency on the width is necessary in the Boolean case unless 3-SAT can be solved in time whose exponent is an arbitrarily small positive power of the input size (Theorem \ref{thm:eth-treewidth}).
		
		\item \emph{Evaluation} (Section \ref{sec:evaluation}). The three implementations agree with exhaustive enumeration on 97 small-scale configurations and with each other on larger generated instances. Reusing a subtree table across 7 to 40 contexts is 6.9 to 39.8 times faster than rebuilding each time, with a median proportion of table combinations removed by pruning of 29\%.
		
	\end{enumerate}
	
	This dynamic program is adapted from paired constraint reasoning and the tree decomposition algorithm for abductive reasoning \citep{dechter1989tree,gottlob2010treewidth}. To the best of our knowledge, both characterizations are novel. Appendix F.3 illustrates how a given operational semantics can be unrolled for a fixed number of steps to obtain the input encoding (Section \ref{sec:constraint-encodings}).

	\section{The Observation-Selection Problem}
	\label{sec:setting}
	
	\paragraph{Running example.}
	Figure~\ref{fig:running-example} shows the logic of a 40-byte EVM program $\PBranch$ (bytecode in Appendix~G.1). It reads five Boolean calldata words $(i,u_0,a_0,u_1,a_1)$ and writes $1$ to storage slot~$0$, the \emph{bad state}, exactly when the branch chosen by the selector $i$ has both of its flags set. An analyst who does not know the calldata wants to decide whether the bad state is reached and can request seven measurements: the selector $c_i=i$ and, for each branch $j$, the flags $p_j=u_j$ and $q_j=a_j$ and their parity $r_j=u_j\oplus a_j$. The set $\{c_i,p_0,p_1\}$ does not decide the result: the calldata $(0,1,0,0,0)$ and $(0,1,1,0,0)$ return the same three values, yet only the second reaches the bad state. The cheapest sets that always decide the result have five observations, namely $c_i$ and any two of the three observations of each branch. Both branches must be covered because the selector is unknown when the request is issued; an adaptive analyst who reads $c_i$ first needs three observations.
	
	\begin{figure}[t]
		\small\raggedright
		\begin{minipage}[t]{0.40\linewidth}
			\textbf{(a) Program logic}\\[3pt]
			\texttt{if i == 0:\ \ t := u0 \& a0}\\
			\texttt{else:\ \ \ \ \ \ \ t := u1 \& a1}\\
			\texttt{if t != 0:\ \ storage[0] := 1}\\
			\texttt{stop}
		\end{minipage}\hfill
		\begin{minipage}[t]{0.56\linewidth}
			\textbf{(b) Candidate observations, $j\in\{0,1\}$}\\[3pt]
			\begin{tabular}{@{}llll@{}}
				\toprule
				$c_i=i$ & $p_j=u_j$ & $q_j=a_j$ & $r_j=u_j\oplus a_j$\\
				\bottomrule
			\end{tabular}
		\end{minipage}
		
		\medskip
		\textbf{(c) Tree-structured representation (Section~\ref{sec:decomposition}): root $v_\star$ with children $v_i$, $v_0$, $v_1$}\\[3pt]
		\begin{tabular}{@{}llll@{}}
			\toprule
			Node & State space & State of the case $(i,u_0,a_0,u_1,a_1)$ & Observations at the node\\
			\midrule
			leaf $v_i$ & $\Bool$ & $i$ & $c_i$\\
			leaf $v_j$ & $\Bool^2$ & $(u_j,a_j)$ & $p_j,\ q_j,\ r_j$\\
			root $v_\star$ & $\Bool$ & $b=\ITE(i,u_1\land a_1,u_0\land a_0)$;\ \ result $\rho(b)=b$ & none\\
			\bottomrule
		\end{tabular}
		\caption{Running example. The program reaches the bad state $\mathrm{storage}[0]=1$ exactly when $Q=\ITE(i,u_1\land a_1,u_0\land a_0)$ equals $1$. With unit costs, the cheapest fixed set of observations that determines $Q$ for all $32$ inputs has five members.}
		\Description{Panel a: four lines of pseudo-code that select one of two conjunctions by the input i and write storage slot zero when the conjunction is nonzero. Panel b: the seven candidate observations, namely the selector and, for each branch, two flags and their parity. Panel c: a table of the four tree nodes with their state spaces, states and observations.}
		\label{fig:running-example}
	\end{figure}
	
	\subsection{Compatible valuations, observations, and sufficiency}
	
	We fix the unknowns, what is known about them, the result to be determined, and the observations on offer. Let $Z$ be a finite tuple of primitive fields, each ranging over a finite domain, and let $\mathcal Z$ be the resulting finite valuation domain. Let $\delta$ be a partial description and let
	$F_\delta:\mathcal Z\to\Bool$
	encode compatibility with $\delta$. Throughout the paper, $\Bool$ denotes the two-element Boolean algebra with false value $0$ and true value $1$. Boolean connectives have their usual meanings; a $\Bool$-valued term $e$ used as a proposition abbreviates $e=1$. Define
	$\Comp(\delta)=\{z\in\mathcal Z:F_\delta(z)=1\}$
	and assume that $\Comp(\delta)$ is nonempty. An element of $\Comp(\delta)$ is a \emph{compatible valuation}, or \emph{case}: one complete assignment to the unknowns that $\delta$ does not exclude. In the running example, $Z=(i,u_0,a_0,u_1,a_1)$, $\mathcal Z=\Bool^5$, the description $\delta$ imposes no constraint, and $\Comp(\delta)=\Bool^5$ has $32$ elements. The query and all observations are functions of the case.
	
	Let $Q:\Comp(\delta)\to\Bool$ be the specified deterministic query. For bounded bad-state reachability, $Q(z)=1$ exactly when the execution determined by $z$ reaches a state satisfying the chosen bad-state predicate within the bound. 
	Let $U$ be a finite set of candidate observations. Each $c\in U$ has a finite value set $V_c$ and a total function
	$\Obs_c:\Comp(\delta)\to V_c.$
	A distinguished value represents a missing trace measurement, so observations remain total. A candidate may be a derived function, provided that its value is independently available at the stated acquisition cost.
	
	The cost function is
	$w:U\to\mathbb Q_{\geq 0}.$
	Each cost is represented by a binary-encoded numerator and a positive binary-encoded denominator. Every rational value used by the optimization algorithm is stored in lowest terms with a positive denominator. Cost sums and comparisons are exact. For $R\subseteq U$, write
	$\Obs_R(z)=(\Obs_c(z))_{c\in R},\; w(R)=\sum_{c\in R}w(c).$
	
	\begin{definition}[Sufficient observation set]
		A set $R\subseteq U$ is sufficient when
		\begin{center}
			$\forall z,z'\in\Comp(\delta),\ \Obs_R(z)=\Obs_R(z')\Longrightarrow Q(z)=Q(z').$
		\end{center}
	\end{definition}
	
	Equivalently, there is a function $\eta_R:\operatorname{im}(\Obs_R)\to\Bool$ such that $Q=\eta_R\circ\Obs_R$ on $\Comp(\delta)$. Given the acquisition costs defined above, we seek
	$\min\{w(R):R\subseteq U,\ R\text{ is sufficient}\}.$
	The finite relation
	$\OutcomeTable_\delta=\{((\Obs_c(z))_{c\in U},Q(z)):z\in\Comp(\delta)\}$
	contains one attribute for each candidate observation and one final attribute $Q$, whose value in the row induced by $z$ is $Q(z)$.
	
	\begin{runex}
		Here $Q(z)=\ITE(i,u_1\land a_1,u_0\land a_0)$, which equals $1$ on $8$ of the $32$ cases, and $U=\{c_i,p_0,q_0,r_0,p_1,q_1,r_1\}$ with unit costs. The set $R_1=\{c_i,p_0,p_1\}$ is not sufficient: $z=(0,1,0,0,0)$ and $z'=(0,1,1,0,0)$ satisfy $\Obs_{R_1}(z)=\Obs_{R_1}(z')=(0,1,0)$, but $Q(z)=0$ and $Q(z')=1$. The set $R_2=\{c_i,p_0,q_0,p_1,q_1\}$ is sufficient, with $\eta_{R_2}(c,p_0,q_0,p_1,q_1)=\ITE(c,p_1\land q_1,p_0\land q_0)$. Of the $2^7=128$ subsets of $U$, $16$ are sufficient, and the minimum cost is $5$.
	\end{runex}

	\paragraph{Choice of query and acquisition policy.}
	The selected set is nonadaptive: its membership is fixed before any value is returned. An adaptive policy can be cheaper, as the running example shows with three observations against five. A request that returns several fields at a fixed price is one tuple-valued observation. A query that quantifies over adversarial choices needs its own exact encoding; Appendix~A.2 treats this case and results with more than two values.
	
	\subsection{Discernibility sets and transversals}
	
	For compatible valuations with opposite results, define the discernibility set
	$D(z_0,z_1)=\{c\in U:\Obs_c(z_0)\neq\Obs_c(z_1)\}$ and the discernibility hypergraph $\Disc_Q(\delta)=\{D(z_0,z_1):z_0,z_1\in\Comp(\delta),\ Q(z_0)\neq Q(z_1)\}.$ For any finite family $\mathcal F\subseteq 2^U$, define
	$\MinInc\mathcal F=\{A\in\mathcal F:\nexists B\in\mathcal F\text{ with }B\subsetneq A\}$.
	Thus $\MinInc\mathcal F$ consists of the inclusion-minimal members of $\mathcal F$.
	
	A finite hypergraph $\mathcal H\subseteq 2^U$ has ground set $U$, and each member $E\in\mathcal H$ is called a hyperedge. It is a clutter \cite{cornuejols2001combinatorial} when no two distinct hyperedges $E,E'\in\mathcal H$ satisfy $E\subsetneq E'$.
	The discernibility clutter is $\DiscClutter(\delta)=\MinInc\Disc_Q(\delta).$ It is a clutter by construction.
	
	For any finite hypergraph $\mathcal H\subseteq 2^U$, define its blocker, or minimal-transversal hypergraph, by
	$\Blocker(\mathcal H)=\MinInc\{R\subseteq U:\forall E\in\mathcal H,\ R\cap E\neq\varnothing\}.$ The conventions are $\MinInc\varnothing=\varnothing$ and $\Blocker(\varnothing)=\{\varnothing\}$. If $\varnothing\in\mathcal H$, then $\Blocker(\mathcal H)=\varnothing$. Thus the definitions cover both the constant-result case and the case in which no candidate subset is sufficient.
	
	\begin{proposition}[Discernibility characterization]
		\label{prop:discernibility}
		A set $R\subseteq U$ is sufficient if and only if it intersects every member of $\DiscClutter(\delta)$. Consequently, the family of inclusion-minimal sufficient sets is $\Blocker(\DiscClutter(\delta))$.
	\end{proposition}
	
	\emph{Proof idea.} A set $R$ fails to be sufficient exactly when two cases with different results agree on all of $R$, that is, when $R$ misses their discernibility set; it is enough to test the inclusion-minimal sets. Appendix~B gives the details.
	
	\begin{runex}[continued]
		The clutter has seven members: $\{c_i\}$ and, for each branch $j$, the three pairs $\{p_j,q_j\}$, $\{p_j,r_j\}$ and $\{q_j,r_j\}$ (Appendix~G.1.3). The pair $z,z'$ above has discernibility set $\{q_0,r_0\}$, which $R_1$ misses. A set meets all seven members exactly when it contains $c_i$ and at least two observations of each branch; this gives the $16$ sufficient sets and the nine minimum ones.
	\end{runex}

	Proposition~\ref{prop:discernibility} gives the explicit-table characterization. For an implicit formulation, take two copies of the constraints that define $\Comp(\delta)$, one for each of two cases, require the two results to differ, and associate each observation with the constraint that its two values agree. A selection is sufficient exactly when adding its constraints makes this fixed background unsatisfiable. Equivalently, observation-selection variables can serve as positive abductive hypotheses whose consequence is equality of the two results. Appendix~A.1 proves both cost-preserving equivalences and bounds the width of the paired encoding. The following sections develop the boundary information needed to solve this selection problem compositionally.

	\section{Finite-Domain Constraint Encodings}
	\label{sec:constraint-encodings}

	A bounded instance is supplied as a finite-domain constraint encoding that preserves compatible valuations, the result, and each observation value. Section~\ref{sec:constraint-network-form} defines the encoding and shows where it comes from.
	
	\subsection{Finite-domain constraint-network form}
	\label{sec:constraint-network-form}

	\begin{definition}[Finite-domain constraint network]
		\label{def:constraint-network}
		A finite-domain constraint network $\Xi$ has a finite variable set, a nonempty finite canonically indexed domain $\mathsf{Dom}(x)$ for each variable, and finitely many scoped relations. Each constraint is represented either by an explicit finite relation over the canonical indices or by a uniform deterministic membership procedure whose running time is polynomial in the combined binary encoding length of the constraint description and the indexed tuple over its scope. The solution set is denoted by $\Sol(\Xi)$. The primal graph of $\Xi$, denoted by $G_\Xi$, has vertex set $\mathsf{Var}(\Xi)$ and joins two distinct variables exactly when they occur together in the scope of one constraint.
	\end{definition}
	
	\begin{definition}[Finite-domain constraint encoding of the bounded instance]
		\label{def:constraint-encoding}
		A constraint encoding consists of a network $\Xi$, primitive-valuation variables $Z_\Xi$, a Boolean result variable $b_{\mathrm{res}}$, and one variable $y_c\in V_c$ for each $c\in U$, such that $\pi_{Z_\Xi}:\Sol(\Xi)\to\Comp(\delta)$ is bijective and every $\alpha\in\Sol(\Xi)$ with $z=\pi_{Z_\Xi}(\alpha)$ satisfies
		$\alpha(b_{\mathrm{res}})=Q(z),\; \alpha(y_c)=\Obs_c(z)\text{ for every }c\in U.$
		A structured carrier may be represented by one variable or a bijectively encoded tuple; treewidth is measured after this representation choice.
	\end{definition}

	\begin{runex}[continued]
		A constraint encoding of the running example has the five Boolean variables of $Z_\Xi$, two auxiliary variables with the constraints $t_j=u_j\land a_j$, the result variable with the constraint $b_{\mathrm{res}}=\ITE(i,t_1,t_0)$, and one variable $y_c$ per observation with its defining constraint, for example $y_{r_0}=u_0\oplus a_0$. Each of the $32$ cases extends to exactly one solution.
	\end{runex}
	
	\paragraph{Where encodings come from.}
	For a program, the encoding is obtained by unrolling its operational semantics for a fixed number $k$ of steps. Appendix~F.3 makes this precise for any supplied typed operational semantics over finite domains. The trusted base fixes the finite carriers, the correspondence between source and target operators, and sound certificate checkers (Definition~\ref{def:trusted-computing-base}). If the checkers accept every translation judgment and every initial-state and transition obligation, each compatible valuation determines exactly one $k$-step target trace, one result value and one value per observation, and these coincide with the source semantics (Theorem~\ref{thm:bounded-correspondence}). Flattening the accepted unrolling yields a constraint encoding (Proposition~\ref{prop:constraint-network-form}).

	\section{Exact Tree-Structured Finite-State Representations}
	\label{sec:decomposition}
	
	\subsection{Tree runs and exactness}
	
	Let $T$ be a finite rooted ordered tree. Write $\Nodes(T)$ for its node set, $|T|=|\Nodes(T)|$ for its number of nodes, and $\rootof(T)$ for its root, and $T_v$ for the subtree rooted at a node $v\in \Nodes(T)$. For each node $v$, write
	$\children(v)=(u_1,\ldots,u_m)$
	for its ordered tuple of children; the notation $u\in\children(v)$ ranges over the entries of this tuple in their displayed order. Every node $v$ has a nonempty finite state space $S_v$. A local transition relation
	$\Gamma_v\subseteq(S_{u_1}\times\cdots\times S_{u_m})\times S_v$
	specifies which child-state tuples can produce each parent state. At a leaf, the child product is the singleton containing the empty tuple, so $\Gamma_v$ specifies the admitted leaf states.
	
	For a state assignment $\boldsymbol{\omega}=(\omega_v)_{v\in \Nodes(T)}$, define the valid-run predicate
	\begin{equation}
		\ValidRun_\Gamma(\boldsymbol{\omega})=\bigwedge_{v\in \Nodes(T)}[((\omega_u)_{u\in\children(v)},\omega_v)\in\Gamma_v].
	\end{equation}
	A run is an assignment satisfying $\ValidRun_\Gamma(\boldsymbol{\omega})$, and
	\begin{equation}
		\Runs(T,\Gamma)=\{\boldsymbol{\omega}\in\prod_{v\in \Nodes(T)}S_v:\ValidRun_\Gamma(\boldsymbol{\omega})\}.
	\end{equation}
	We call a run on the whole tree $T$ a full run when it is useful to distinguish it from a subtree run.
	For $a\in S_v$, let $\Runs_v(a)$ be the valid runs on the subtree $T_v$ rooted at $v$ with boundary state $a$. Let $\Pred_v(a)$ denote the set of child-state tuples that are locally compatible with parent state $a$, and define
	\begin{equation}
		\Pred_v(a)=\{(a_u)_{u\in\children(v)}:((a_u)_{u\in\children(v)},a)\in\Gamma_v\}.
	\end{equation}
	\begin{definition}[Exact tree-structured representation]
		\label{def:exact-decomposition}
		An exact tree-structured finite-state representation of $(\Comp(\delta),Q,(\Obs_c)_{c\in U})$ consists of:
		\begin{enumerate}[label=(\roman*),leftmargin=*]
			\item a finite tree $T$, finite state spaces $(S_v)_{v\in \Nodes(T)}$, and local relations $(\Gamma_v)_{v\in \Nodes(T)}$;
			\item state maps $h_v:\Comp(\delta)\to S_v$ satisfying
			$\{(h_v(z))_{v\in \Nodes(T)}:z\in\Comp(\delta)\}=\Runs(T,\Gamma)$;
			\item a root decoder $\rho:S_{\rootof(T)}\to\Bool$ with $Q(z)=\rho(h_{\rootof(T)}(z))$;
			\item an assignment $\beta:U\to \Nodes(T)$ and local maps $o_c:S_{\beta(c)}\to V_c$ with $\Obs_c(z)=o_c(h_{\beta(c)}(z))$.
		\end{enumerate}
	\end{definition}
	
	Observation factorization is the identity $\Obs_c=o_c\circ h_{\beta(c)}$. Item~(ii) requires both projection soundness and surjectivity: all admitted runs are realized by compatible cases. Injectivity is unnecessary, since cases inducing the same run agree on every observation and the result. Subtree witnesses can be composed locally without introducing an unrealizable complete case.
	\begin{runex}[continued]
		Figure~\ref{fig:running-example}(c) lists an exact representation with four nodes (Appendix~G.1.5). The leaf $v_i$ has state $i$ and carries $c_i$. Each branch leaf $v_j$ has state $(u_j,a_j)$ and carries $p_j$, $q_j$ and $r_j$. The root $v_\star$ has state space $\Bool$ and no observation; its relation admits the child tuple $(i,(u_0,a_0),(u_1,a_1))$ with root state $b$ exactly when $b=\ITE(i,u_1\land a_1,u_0\land a_0)$, and $\rho(b)=b$. The state maps are $h_{v_i}(z)=i$, $h_{v_j}(z)=(u_j,a_j)$ and $h_{v_\star}(z)=Q(z)$. There are $32$ runs, one per case, so item~(ii) holds.
	\end{runex}
	
	\paragraph{Explicit representation data.}
	The algorithms take as input the tree $T$, the state spaces $(S_v)_v$, the local relations $(\Gamma_v)_v$, the root decoder $\rho$, the placement map $\beta$, and the local observation tables $(o_c)_{c\in U}$. The state maps $(h_v)_v$ witness exactness and are never stored or queried.
	
	For each node, let
	$B_v=\{c\in U:\beta(c)=v\},\; U_v=\bigcup_{u\in \Nodes(T_v)}B_u.$
	The bundles $B_v$ partition $U$. Every finite instance has a one-node exact representation whose states are the distinct complete outcome rows. This proves expressiveness but gives no tractability, because the state space may have size $|\OutcomeTable_\delta|$.
	
	\subsection{Construction from a tree decomposition of a constraint encoding}
	\label{sec:treewidth-construction}
	
	Let $\Xi$ be a finite-domain constraint encoding in the sense of Definition~\ref{def:constraint-encoding}. A tree decomposition of its primal graph is a pair $\mathcal T_\Xi=(T_\Xi,\Bag)$, where $T_\Xi$ is a tree and every node $t\in\Nodes(T_\Xi)$ has a bag $\Bag(t)\subseteq\mathsf{Var}(\Xi)$ such that every primal-graph vertex occurs in a bag, every primal-graph edge has both endpoints in a common bag, and the nodes whose bags contain any fixed variable induce a connected subtree. Its width is
	$\width(\mathcal T_\Xi)=\max_{t\in\Nodes(T_\Xi)}|\Bag(t)|-1.$
	Every constraint scope is a clique of $G_\Xi$ and is therefore contained in some bag. Assign each constraint to one such bag. Root the decomposition at a bag containing $b_{\mathrm{res}}$. Replacing a node of outdegree greater than two by a binary tree of copies of its bag preserves the width and yields a rooted ordered tree of maximum arity two. Assign the constraints of each underlying bag to one designated copy and assign no constraint to its remaining copies. Because the width is unchanged, we reuse the notation $\mathcal T_\Xi=(T_\Xi,\Bag)$ for this rooted binary refinement. Tree clustering and bounded-width constraint processing use the same standard bag-consistency principle \citep{dechter1989tree,freuder1990complexity}; here it is used to establish the exact representation required by Definition~\ref{def:exact-decomposition}.
	
	\begin{theorem}[Exact representation from a finite-domain constraint encoding]
		\label{thm:constraint-tree-construction}
		Fix a finite-domain constraint encoding $\Xi$ and a supplied tree decomposition $\mathcal T_\Xi$ of its primal graph. Let
		$\dmax=\max_{x\in\mathsf{Var}(\Xi)}|\mathsf{Dom}(x)|,$
		and let $N_\Xi$ be the total binary encoding length of the complete supplied instance: all variable and finite-domain encodings, canonical element labels, explicit constraint tables, membership-procedure or evaluator descriptions, the supplied decomposition, and all observation costs. There is an algorithm that constructs an exact tree-structured finite-state representation with the following properties:
		\begin{enumerate}[label=(\roman*),leftmargin=*]
			\item the representation tree has maximum node arity two;
			\item every node state space satisfies
			$|S_t|\leq\dmax^{\width(\mathcal T_\Xi)+1};$
			\item the total binary encoding length of the explicitly stored representation data described above and the construction time are
			$\dmax^{O(\width(\mathcal T_\Xi)+1)}\poly(N_\Xi).$
		\end{enumerate}
		The root decoder reads $b_{\mathrm{res}}$, and every observation $c$ is assigned to a bag containing $y_c$ and is recovered by reading that coordinate.
	\end{theorem}
	
	The construction and proof are given in Appendix~B.
	
	\subsection{Trimming}
	
	A state $a\in S_v$ is \emph{useful} when some full run has state $a$ at $v$. A local transition is useful when it occurs in a full run. A representation is \emph{trimmed} when all its states and transitions are useful.
	
	\begin{lemma}[Subtree substitution]
		\label{lem:subtree-substitution}
		If $a\in S_v$ is useful, every run in $\Runs_v(a)$ extends to a full run.
	\end{lemma}
	
	The proof is given in Appendix~B.

	\begin{proposition}[Trimming]
		\label{prop:support-pruning}
		Deleting every state that is not useful and every local transition incident to a deleted state yields a trimmed representation with exactly the same full run set. Consequently, the restriction preserves exactness, all observation vectors and result values, every sufficient set, the discernibility hypergraph, the discernibility clutter, and the optimum cost.
	\end{proposition}
	
	The proof is given in Appendix~B.
	We assume that representations are trimmed from this point onward. In particular, every state occurs in some full run and is the root state of at least one valid subtree run.

	\paragraph{Optional state merging.}
	Two states $a,b\in S_v$ can be merged when they have the same value of every observation placed at $v$, the same predecessor set $\Pred_v$, the same decoder value if $v$ is the root, and otherwise the same parent fiber $\Fiber_v$, which is the set of sibling-state tuples and parent states with which the state occurs in a transition of the parent. This equivalence is the coarsest one that all local maps and transition relations respect. It is computable in polynomial time from the tables, and its quotient is again a trimmed exact representation with the same sufficient sets and optimum (Theorem~\ref{thm:coarsest-congruence} and Corollary~\ref{cor:canonical-quotient} in Appendix~C.1). In the running example it merges nothing, because the observations at each leaf separate all leaf states.

	\section{Bottom-Up Computation of Minimal Discernibility Sets}
	\label{sec:recursive-hypergraph}

	For boundary states $a,b\in S_v$, let $\MinDisc_v(a,b)$ be the inclusion-minimal sets of observations on which a run rooted at $a$ differs from a run rooted at $b$. The exact bottom-up recurrence in Appendix~B.2 combines local observation differences with child families over compatible predecessor pairs. Appendix~B.2 proves that this recurrence computes precisely those inclusion-minimal families. At the root it yields the following characterization.
	
	\begin{corollary}[Complete discernibility clutter]
		\label{cor:root-clutter}
		For every exact tree-structured finite-state representation,
		$
		\DiscClutter(\delta)=\MinInc\bigcup_{a,b\in S_{\rootof(T)}:\rho(a)\neq\rho(b)}\MinDisc_{\rootof(T)}(a,b).
		$
	\end{corollary}
	
	The recurrence, its minimal-union argument, and the proof of the root characterization appear in Appendix~B.2.

	The recurrence is exact: it includes the discernibility sets that arise from simultaneous changes in several child subtrees. In the running example, $\MinDisc_{v_0}((1,1),(0,0))=\{\{p_0,q_0\}\}$ at the leaf $v_0$, and the union at the root yields the seven sets of Section~\ref{sec:setting}. The families can be exponentially large, since a clutter on $n$ observations can have $\binom{n}{\lfloor n/2\rfloor}$ members; Section~\ref{sec:relation-dp} therefore optimizes without computing them.
	
	\section{Minimum-Cost Observation Selection by Boundary Relations}
	\label{sec:relation-dp}
	
	The bottom-up recurrence computes the complete discernibility clutter, but that output can be exponentially large. Minimum-cost selection instead needs only the boundary-state pairs that remain jointly realizable under the selected observations.
	
	\subsection{Boundary compatibility relations}
	
	For a set of local observations $\mathsf{LocalObs}\subseteq B_v$ at node $v$, define the local equality relation
	\begin{equation}
		\Eq_v(\mathsf{LocalObs})=\{(a,b)\in S_v^2:\forall c\in\mathsf{LocalObs},\ o_c(a)=o_c(b)\}.
	\end{equation}
	For $R\subseteq U_v$, define
	\begin{equation}
		\begin{aligned}
			(a,b)\in\CompatRel_v(R)\Longleftrightarrow{}&\exists\boldsymbol{\omega}\in\Runs_v(a),\exists\boldsymbol{\omega}'\in\Runs_v(b),\\
			&\forall c\in R,\ o_c(\omega_{\beta(c)})=o_c(\omega'_{\beta(c)}).
		\end{aligned}
	\end{equation}
	Thus $\CompatRel_v(R)$ records exactly the state pairs that can be realized by two subtree runs agreeing on every selected observation below $v$.
	
	\begin{runex}[continued]
		At the branch leaf $v_0$ a subtree run is a single state $(u_0,a_0)$. Selecting only $p_0$ gives $\CompatRel_{v_0}(\{p_0\})=\{((u,a),(u',a')):u=u'\}$, so the states $(1,0)$ and $(1,1)$ remain indistinguishable. Selecting any two of $p_0,q_0,r_0$ gives the identity relation. The eight subsets of $\{p_0,q_0,r_0\}$ induce five relations: all pairs, the three partitions into two classes, and the identity.
	\end{runex}

	For child relations $(K_u)_{u\in\children(v)}$, define
	\begin{equation}
		\begin{aligned}
			\Lift_v((K_u)_u)=\{(a,b)\in S_v^2:{}&\exists\boldsymbol{\alpha}\in\Pred_v(a),\exists\boldsymbol{\alpha}'\in\Pred_v(b),\\
			&\forall u\in\children(v),\ (\alpha_u,\alpha'_u)\in K_u\}.
		\end{aligned}
	\end{equation}
	At a leaf, the child condition is empty and the lift contains the pairs of admitted leaf states.
	
	\begin{lemma}[Relational composition]
		\label{lem:relational-composition}
		For every tree-structured finite-state representation, every node $v$, and every $R\subseteq U_v$,
		\begin{equation}
			\CompatRel_v(R)=\Eq_v(R\cap B_v)\cap\Lift_v((\CompatRel_u(R\cap U_u))_{u\in\children(v)}).
		\end{equation}
	\end{lemma}
	
	The proof is given in Appendix~B.
	
	\emph{Proof idea.} Two subtree runs rooted at $a$ and $b$ agree on $R$ exactly when their root states agree on the selected observations at $v$ and, for every child $u$, their restrictions to $T_u$ agree on $R\cap U_u$. The first condition is $\Eq_v(R\cap B_v)$. The second says that some predecessor tuples of $a$ and $b$ are related childwise by the relations $\CompatRel_u(R\cap U_u)$, which is the lift; witnesses for different children combine because the child subtrees are disjoint.

	Let
	$\BadPairs_\rho=\{(a,b)\in S_{\rootof(T)}^2:\rho(a)\neq\rho(b)\}.$
	
	\begin{theorem}[Root relation criterion]
		\label{thm:root-relation-criterion}
		For every exact tree-structured finite-state representation, a set $R\subseteq U$ is sufficient if and only if
		\begin{equation}
			\CompatRel_{\rootof(T)}(R)\cap\BadPairs_\rho=\varnothing.
		\end{equation}
	\end{theorem}
	
	The proof is given in Appendix~B.
	
	\emph{Proof idea.} By exactness, full runs correspond to cases, the decoder gives the result and the local maps give the observations. Hence $R$ is insufficient exactly when two full runs agree on $R$ and have root states with different decoder values, that is, when $\CompatRel_{\rootof(T)}(R)$ contains a pair of $\BadPairs_\rho$.
	
	\begin{runex}[continued]
		For $R=U\setminus\{c_i\}$ the relations at $v_0$ and $v_1$ are identities and the relation at $v_i$ contains $(0,1)$. The child tuples $(0,(0,0),(1,1))$ and $(1,(0,0),(1,1))$ are related childwise and produce the root states $0$ and $1$. Hence $(0,1)\in\CompatRel_{v_\star}(R)\cap\BadPairs_\rho$ and $R$ is not sufficient: without $c_i$ the analyst cannot tell which branch was executed.
	\end{runex}

	For any finite set $\mathcal A$, define the diagonal relation and relation inverse by
	\begin{equation}
		\IdRel_{\mathcal A}=\{(a,a):a\in\mathcal A\},\; K^{-1}=\{(b,a):(a,b)\in K\}\text{ for }K\subseteq\mathcal A^2.
	\end{equation}
	Because the representation is trimmed, every relation $\CompatRel_v(R)$ is reflexive and symmetric. Write
	\begin{equation}
		\SymRel_v=\{K\subseteq S_v^2:\IdRel_{S_v}\subseteq K,\ K=K^{-1}\}.
	\end{equation}
	Its cardinality is $2^{\binom{|S_v|}{2}}$. Local equality relations belong to $\SymRel_v$. The lift of reflexive symmetric child relations is also reflexive and symmetric: symmetry follows by exchanging the predecessor tuples, and reflexivity follows from a useful predecessor tuple and the child diagonals. In general, $\CompatRel_v(R)$ need not be transitive; throughout the paper it is treated as a reflexive symmetric relation, not as an equivalence relation.
	
	\paragraph{Local relation domain.}
	Let $\mathsf{ERel}_v$ be the equivalence relations on $S_v$, and let $\Bell(s)$ be the number of partitions of an $s$-element set. Every local equality relation is in $\mathsf{ERel}_v$, since it is an intersection of observation kernels. Thus there are at most $\Bell(|S_v|)$ local possibilities, although composed relations still require $\SymRel_v$.
	
	\subsection{Exact cost recurrence and reconstruction}
	
	Throughout this section, the minimum of an empty feasible family is defined to be $+\infty$. For $J\in\SymRel_v$, define
	\begin{equation}
		\lambda_v(J)=\min\{w(\mathsf{LocalObs}):\mathsf{LocalObs}\subseteq B_v,\ \Eq_v(\mathsf{LocalObs})=J\}.
	\end{equation}
	
	For finite $\lambda_v(J)$, write $\mathsf{LocalSel}_v(J)$ for a minimizing local selection. A fixed-order observation scan computes these costs and stores predecessor pointers; Appendix~C.3 gives the scan and witness reconstruction.
	
	For $K\in\SymRel_v$, define the minimum-cost table
	\begin{equation}
		C_v(K)=\min\{w(R):R\subseteq U_v,\ \CompatRel_v(R)=K\}.
	\end{equation}
	
	\begin{lemma}[Exact cost recurrence]
		\label{lem:cost-recurrence}
		For every node $v$ and every $K\in\SymRel_v$,
		\begin{equation}
			\begin{aligned}
				C_v(K)=\min\{&\lambda_v(J)+\sum_{u\in\children(v)}C_u(K_u):\\
				&K=J\cap\Lift_v((K_u)_{u\in\children(v)}),\ J\in\mathsf{ERel}_v,\ K_u\in\SymRel_u\}.
			\end{aligned}
		\end{equation}
	\end{lemma}
	
	For each finite $C_v(K)$, let $\Sel_v(K)$ be the observation set reconstructed from minimizing local and child choices. Appendix~C.3 gives the stored tuples and recursive formula.

	\begin{theorem}[Exact dynamic programming and reconstruction indexed by boundary relations]
		\label{thm:relation-dp}
		For every node $v$ and every finite entry $C_v(K)$,
		\begin{equation}
			\begin{aligned}
				\CompatRel_v(\Sel_v(K))&=K,\\
				w(\Sel_v(K))&=C_v(K).
			\end{aligned}
		\end{equation}
		The minimum cost of a sufficient observation set is
		\begin{equation}
			\min\{C_{\rootof(T)}(K):K\cap\BadPairs_\rho=\varnothing\}.
		\end{equation}
		For any minimizing finite root relation
		\begin{equation}
			K^\star\in\operatorname*{argmin}\{C_{\rootof(T)}(K):K\cap\BadPairs_\rho=\varnothing\},
		\end{equation}
		the set $\Sel_{\rootof(T)}(K^\star)$ is a globally minimum-cost sufficient observation set. If no finite feasible root entry exists, no sufficient subset exists.
	\end{theorem}
	
	The proofs of Lemma~\ref{lem:cost-recurrence} and Theorem~\ref{thm:relation-dp} are given in Appendix~B.
	Appendix~C.4 gives the explicit postorder computation and reconstruction procedure.

	\begin{runex}[continued]
		With unit costs, the table at $v_i$ has two entries: all pairs at cost $0$ and the identity at cost $1$. Each branch leaf has the five entries listed above, at costs $0$, $1$, $1$, $1$ and $2$. The root has no observation, so the recurrence lifts the $2\cdot5\cdot5=50$ combinations of child entries. A lifted relation on the two root states either contains the pair $(0,1)$ or is the identity. Exactly one combination yields the identity, namely the identity at all three leaves, at cost $1+2+2=5$; the stored pointers return $c_i$ and two observations of each branch.
	\end{runex}

	Appendix~C.5 gives the representation-level time and space bounds for the explicitly encoded tables and rational costs. Combining these bounds with the constraint-network construction gives the following end-to-end guarantee.
	
	\begin{corollary}[End-to-end parameterized algorithm from a constraint encoding]
		\label{cor:constraint-treewidth-fpt}
		Let $\Xi$ be a finite-domain constraint encoding with a supplied tree decomposition $\mathcal T_\Xi$, let $\dmax$ be its maximum variable-domain cardinality, and let $N_\Xi$ be the complete supplied-instance length defined in Theorem~\ref{thm:constraint-tree-construction}. Then minimum-cost sufficient observation selection is solvable exactly in
		\begin{equation}
			2^{O\!\left(\dmax^{2(\width(\mathcal T_\Xi)+1)}\right)}\poly(N_\Xi)
		\end{equation}
		time. The problem is therefore fixed-parameter tractable in $(\dmax,\width(\mathcal T_\Xi))$. If every network variable is Boolean, the bound becomes
		$2^{2^{O(\width(\mathcal T_\Xi))}}\poly(N_\Xi).$
	\end{corollary}

	The bound assumes a supplied decomposition. Established abduction algorithms have the same double-exponential dependence on width \citep{lampis2018qbf}, and Theorem~\ref{thm:eth-treewidth} shows that it is necessary for Boolean encodings under standard hypotheses.

	\begin{corollary}[Computing a decomposition]
		\label{cor:computed-decomposition}
		Let $N_{\mathrm{enc}}$ be the binary length of a finite-domain constraint encoding, its distinguished variables, and its costs, without a decomposition. Exact selection is fixed-parameter tractable in $\bigl(\dmax,\operatorname{tw}(G_\Xi)\bigr)$. For $\dmax\geq2$, a running-time bound is
		\begin{equation}
			2^{O\!\left(\dmax^{4(\operatorname{tw}(G_\Xi)+1)}\right)}\poly(N_{\mathrm{enc}}).
		\end{equation}
		If $\dmax=1$, the result is constant and the empty selection is optimal.
	\end{corollary}
	
	A single-exponential-time treewidth approximation supplies width at most $2\operatorname{tw}(G_\Xi)+1$ \citep{korhonen2021treewidth}. Substitution into the preceding corollary gives the bound; Appendix~C.6 includes the construction and input accounting. Supplying a decomposition retains the sharper bound in its actual width.
	
	\subsection{Full abstraction for the sufficiency-status contextual criterion}
	\label{sec:interface-lower-bound}

	We use canonical run semantics: complete cases are valid runs, observations read local states, and the root decoder gives the result. A one-hole context is a finite rooted ordered tree with a distinguished nonroot leaf of state space $S_v$. The hole has no local relation or context observation; every other node has finite states and a local relation, and the root has a Boolean decoder. Replacing the hole by a fixed trimmed subtree $\mathfrak X$ rooted at $v$ gives the composite. The two observation catalogues are disjoint, and each context observation reads one context-node state. A context is admissible when the composite has a valid run. For $R,R'\subseteq U_v$, write $R\equiv_{\mathfrak X}^{\mathsf{suff}}R'$ when their sufficiency status agrees in every admissible context for each fixed selection of context observations. Appendix~D.1 gives the formal definitions. This criterion concerns sufficiency, not trace equivalence or bisimulation.
	
	\begin{theorem}[Full abstraction of the boundary compatibility relation]
		\label{thm:full-abstraction}
		For a subtree representation and all $R,R'\subseteq U_v$,
		\begin{equation}
			R\equiv_{\mathfrak X}^{\mathsf{suff}}R'
			\Longleftrightarrow
			\CompatRel_v(R)=\CompatRel_v(R').
		\end{equation}
	\end{theorem}
	
	\begin{corollary}[Minimum cost on contextual classes]
		\label{cor:canonical-cost-profile}
		Fix a trimmed subtree representation. Let $\mathcal S_v$ be any set. We call a map $\sigma_v:2^{U_v}\to\mathcal S_v$ a sound contextual summary map if
		$\sigma_v(R)=\sigma_v(R')$ implies $R\equiv_{\mathfrak X}^{\mathsf{suff}}R'$ for all $R,R'\subseteq U_v$.
		Then equality of summary values implies equality of boundary compatibility relations. Consequently, retaining only the minimum cost $C_v(K)$ for each reachable relation loses no information for exact additive-cost composition.
	\end{corollary}

	\begin{theorem}[Worst-case index of contextual equivalence for sufficiency]
		\label{thm:interface-lower-bound}
		For every $s\geq2$, there is a trimmed representation of maximum arity two, maximum node-state cardinality $s$, boundary $\mathcal A_s=\{1,\ldots,s\}$, and an observation set $U_s$ with $|U_s|=\binom{s}{2}$ such that, as $R$ ranges over $2^{U_s}$, the induced boundary compatibility relations realize every reflexive symmetric relation on $\mathcal A_s$. Hence every sound contextual summary map $\sigma:2^{U_s}\to\mathcal S$ satisfies
		$|\operatorname{im}\sigma|\geq2^{\binom{s}{2}},\; |\mathcal S|\geq2^{\binom{s}{2}}.$
	\end{theorem}
	
	\emph{Proof ideas} (details in Appendix~D.1). For Theorem~\ref{thm:full-abstraction}, equal relations at the hole propagate to equal relations at the context root by Lemma~\ref{lem:relational-composition}, and Theorem~\ref{thm:root-relation-criterion} then gives equal sufficiency status. Conversely, if a pair $(a,b)$ lies in exactly one of the two relations, the context with a single Boolean root, transitions $((a),0)$ and $((b),1)$, and identity decoder makes exactly one of the two selections sufficient. For Theorem~\ref{thm:interface-lower-bound}, each unordered pair $\{a,b\}$ of boundary states receives a gadget with one Boolean observation $c_{\{a,b\}}$ whose value is $0$ under $a$, $1$ under $b$, and free under every other state. Selecting it removes exactly $(a,b)$ and $(b,a)$ from the relation, so the subsets realize all $2^{\binom{s}{2}}$ reflexive symmetric relations.
	
	Theorem~\ref{thm:interface-lower-bound} counts the summaries needed for reuse in arbitrary contexts. One closed instance of the same construction is easy: for a fixed decoder $\rho$, the optimum selects the observations $c_{\{a,b\}}$ with $\rho(a)\neq\rho(b)$. A restricted context class, such as one contract family, can require fewer classes.
	
	\subsection{Interfaces determined by a boundary projection}
	\label{sec:projected-interface}
	
	An application may expose only part of a boundary state. Fix a surjection $\pi_v:S_v\to\mathcal I_v$. A context is $\pi_v$-restricted when its transition at the parent of the hole is invariant under replacement of the hole state by another state with the same $\pi_v$-value; all other incident states are held fixed. No observation is assigned to the hole. This restricts the connection itself, not merely the context observation functions. Define the image relation
	\begin{equation}
		\label{eq:projected-relation}
		\pi_v^{[2]}(K)=\{(\pi_v(a),\pi_v(b)):(a,b)\in K\},\;
		\CompatRel_v^{\pi}(R)=\pi_v^{[2]}(\CompatRel_v(R)).
	\end{equation}
	
	\begin{theorem}[Contextual equivalence at a projected interface]
		\label{thm:projected-interface}
		For a fixed trimmed subtree, two selections have the same sufficiency status in every admissible $\pi_v$-restricted context, for every fixed context selection, if and only if their relations $\CompatRel_v^{\pi}$ agree. There are at most $2^{\binom{|\mathcal I_v|}{2}}$ such classes. For each reflexive symmetric relation $H$ on $\mathcal I_v$, the exact cost profile is
		\begin{equation}
			\label{eq:projected-cost}
			C_v^{\pi}(H)=\min\{C_v(K):K\in\SymRel_v,\ \pi_v^{[2]}(K)=H\}.
		\end{equation}
		Retaining one minimizing selection per finite entry preserves every optimum in this context class.
	\end{theorem}
	
	The reverse implication needs only observation-free unary contexts that distinguish two interface values. For $\pi_v$ equal to the identity, these two-state tests already characterize the unrestricted equivalence of Theorem~\ref{thm:full-abstraction}. For a smaller specified context family, image equality remains sufficient but need not be necessary.
	
	For a fixed tree, the parent fiber $\Fiber_v(a)$ is the set of sibling-state tuples and parent states compatible with $a$ at the parent transition; Appendix~C.1 specifies its coordinates. At a nonroot node take $\pi_v^{\mathrm{par}}$ to identify states with equal parent fibers. At the root take $\pi_v^{\mathrm{par}}=\rho$ with carrier $\operatorname{im}\rho$.
	
	\begin{corollary}[Parent-fiber interfaces for a fixed tree]
		\label{cor:parent-interface}
		At each nonroot node $v$, the partition induced by $\pi_v^{\mathrm{par}}$ is the coarsest one through which the parent transition factors in coordinate $v$. The projected cost recurrence is exact for this family of interfaces. It preserves the optimum of the closed instance and a minimizing selection without requiring equal predecessor sets or equal local observation values within an interface class.
	\end{corollary}
	
	Local observations are processed before outward projection. The state spaces themselves are not quotiented. In the trimmed constraint construction, parent-fiber classes coincide with assignments to the parent--child separator. Appendix~D.2.3 gives the recurrence and reconstruction. These interfaces support a fixed connection, or further contexts satisfying its factorization condition; changing the parent transition can invalidate that condition. At a fixed root, candidates may instead be tested immediately and only the cheapest sufficient witness retained.

	\begin{runex}[continued]
		At $v_0$ the parent transition depends on $(u_0,a_0)$ only through $u_0\land a_0$, so the parent fibers have two classes, $\{(0,0),(0,1),(1,0)\}$ and $\{(1,1)\}$. Projecting the five entries of the table at $v_0$ leaves two: the full relation on the two classes at cost $0$ and the identity at cost $2$. The projected recurrence at the root combines $2\cdot2\cdot2=8$ entries instead of $50$ and returns the same optimum $5$.
	\end{runex}

	\subsection{Cost-aware reduction of reusable profiles}
	\label{sec:cost-aware-profiles}
	
	Contextual equivalence determines which selections can share a semantic summary. Minimum-cost optimization permits a further reduction: a selection can be discarded when another induces a subrelation of its boundary compatibility relation at no greater cost. Relation inclusion, not the number of compatible pairs, is the relevant condition. This preserves the optimum without identifying the selections' sufficiency behavior, so a reusable cost profile need not retain every contextual class.
	
	Fix a trimmed subtree rooted at $v$, and write
	\begin{equation}
		\mathsf{ReachRel}_v=\{K\in\SymRel_v:C_v(K)<+\infty\}.
	\end{equation}
	A retained family $\mathsf{KeepRel}_v\subseteq\mathsf{ReachRel}_v$ keeps the
	exact cost $C_v(K)$ and one minimizing witness for each of its members.
	The observation catalogue and acquisition costs remain fixed.
	
	\begin{theorem}[Exact criterion for removing profile entries]
		\label{thm:profile-removal}
		A retained family $\mathsf{KeepRel}_v$ preserves the minimum total cost in every
		admissible one-hole finite-state context, for every fixed selection of context
		observations, if and only if
		\begin{equation}
			\label{eq:profile-coverage}
			\forall K\in\mathsf{ReachRel}_v\;
			\exists K'\in\mathsf{KeepRel}_v:
			K'\subseteq K\ \land\ C_v(K')\leq C_v(K).
		\end{equation}
		Here the restricted optimization ranges over subtree selections whose
		boundary relations belong to $\mathsf{KeepRel}_v$, and an infeasible minimum
		has value $+\infty$.
	\end{theorem}
	
	Sufficiency of the criterion follows from monotonicity of relational
	composition. For necessity, a finite-valued context observation can label the
	two endpoints of each forbidden boundary pair with a common value, while
	assigning different labels to different pairs. This construction realizes an
	arbitrary symmetric off-diagonal conflict relation. Consequently, a context
	can require precisely that the subtree relation be contained in any specified
	$K$. The complete construction and proof appear in
	Appendix~D.3.
	
	Define the cost-aware frontier by
	\begin{equation}
		\label{eq:profile-frontier}
		\mathsf{FrontRel}_v=
		\{K\in\mathsf{ReachRel}_v:
		\nexists K'\in\mathsf{ReachRel}_v\text{ with }
		K'\subsetneq K\text{ and }C_v(K')\leq C_v(K)\}.
	\end{equation}
	
	\begin{corollary}[Unique irredundant retained family]
		\label{cor:profile-frontier}
		The family $\mathsf{FrontRel}_v$ is the unique inclusion-minimal subfamily of
		$\mathsf{ReachRel}_v$ preserving every contextual optimum in
		Theorem~\ref{thm:profile-removal}. Removing dominated entries after each local
		observation update and each subtree composition preserves the root optimum
		and a minimizing observation set. The resulting tables contain the exact
		costs of the frontier entries, not the complete table $C_v$.
	\end{corollary}
	
	\begin{runex}[continued]
		Let $w(p_0)=3$, $w(q_0)=2$ and $w(r_0)=1$. The relation induced by $p_0$ alone costs $3$. The identity relation, induced by $\{q_0,r_0\}$, also costs $3$ and is strictly smaller, so the first entry is dominated and removed; four of the five entries at $v_0$ remain. With unit costs no entry is dominated, because a strictly smaller relation needs an additional observation.
	\end{runex}
	
	The pruning rule applies dominance and antichain ideas \citep{doyen2010antichain}. The new part is necessity: each frontier entry is the only optimal entry for some admissible context, so none can be dropped from a relation-indexed table. The frontier can be as large as the table. In the construction of Theorem~\ref{thm:interface-lower-bound} with strictly positive costs, a proper subrelation requires a strict superset of observations and therefore costs more, so all $2^{\binom{s}{2}}$ relations are on the frontier. The statement concerns relation-indexed tables; implicit encodings of the same table are a separate question.

	A restricted class of contexts can need fewer entries: on the same construction, unary restriction-and-decoder contexts need $1+(3^s-2^{s+1}+1)/2$ entries, that is, $2,7,26,91$ at $s=2,\ldots,5$ (Appendix~D.3.1).

	\section{A Finite EVM Illustration}
	\label{sec:evm-witness}
	
	The running example is the literal 40-byte runtime bytecode $\PBranch$ listed in Appendix~G.1, executed from an empty stack and zero storage in a nonstatic call with sufficient gas. Executing all $32$ calldata values confirms the result $Q=\ITE(i,u_1\land a_1,u_0\land a_0)$, where a bad state has storage slot zero equal to one, and every execution halts within $21$ instruction transitions (Proposition~\ref{prop:concrete-execution}). Appendix~G.1.3 derives the seven-member clutter of Section~\ref{sec:setting}. Hence every sufficient set contains $c_i$ and two observations of each branch, and for arbitrary costs the optimum selects $c_i$ and the two cheapest observations of each branch. The three pairs in a branch also show that this clutter is not the clutter of any path-sensitizable Boolean gate tree (Corollary~\ref{cor:witness-not-path}). The companion artifact contains the interpreter and the exhaustive certificate (Appendix~G.1.4).
	
	\section{Expressiveness and Computational Complexity}
	\label{sec:boundaries}
	
	The input representation determines the complexity of selection. An explicit finite-state tree permits a polynomial-time check of any fixed selection, whereas an unrestricted circuit description can require a universal search for a counterexample pair.
	
	\begin{theorem}[Selection from explicit finite-state trees]
		\label{thm:explicit-np}
		For a finite-state tree with at least one valid run, given by explicit state, transition, observation, and decoder tables, deciding whether a sufficient set has cost at most a supplied rational budget is $\mathsf{NP}$-complete. Hardness holds for a single node, Boolean observations, and unit costs.
	\end{theorem}
	
	A certificate is the selection itself: fixed-selection relational composition and exact cost comparison take polynomial time. The single-node reduction from vertex cover and the full proof are in Appendix~E.4. This input format uses canonical run semantics. More generally, every finite clutter is realizable by a one-node representation (Appendix~E.1).
	
	On the full Boolean cube with coordinate observations, the sufficient sets are precisely those containing the essential-variable set. Its cardinality decision is $\mathsf{coNP}$-complete for a circuit-represented result (Appendix~E.2). With compatibility constraints and derived observations, the succinct classification is different.
	
	\begin{theorem}[Succinct observation selection]
		\label{thm:sigma-two}
		Given a valuation domain $\Bool^{d}$, a compatibility circuit, a Boolean result circuit, finite-valued observation circuits, binary-encoded nonnegative rational costs, and a rational budget, deciding whether a sufficient observation set within budget exists is $\Sigma_2^{\mathsf P}$-complete. Hardness holds with Boolean observations, unit costs, budget $|U|/2$, and result equal to the NOR of all observation bits.
	\end{theorem}
	
	Each finite-valued circuit has a declared output width; observation equality is bitwise equality of its designated outputs. Appendix~E.3 gives the input conventions and reduction. The next result concerns Boolean constraint encodings and their width.
	
	\begin{theorem}[Width dependence for Boolean encodings]
		\label{thm:eth-treewidth}
		There is a polynomial-time reduction that maps a $3$-CNF formula with $n$ variables and $m$ clauses to an instance of budgeted sufficient observation selection, given as a Boolean constraint encoding $\Xi$ with a primal-graph decomposition of width $t_{\mathrm{dec}}\leq\lceil\log_2(n+m+1)\rceil+2$, such that the formula is satisfiable if and only if the instance has a sufficient set of cost at most $n$. The instance has unit costs, Boolean observations, and explicit constraints of arity at most three. Consequently:
		\begin{enumerate}[label=(\roman*),leftmargin=*]
			\item An algorithm that decides budgeted selection in time $2^{2^{g(t_{\mathrm{dec}})}}\poly(N_\Xi)$ for a nondecreasing function $g$ decides $3$-SAT in time $2^{2^{g(\lceil\log_2(n+m+1)\rceil+2)}}\poly(n+m)$.
			\item If $g(t)=o(t)$, this time is $2^{(n+m)^{o(1)}}$. Hence budgeted selection has no $2^{2^{o(t_{\mathrm{dec}})}}\poly(N_\Xi)$-time algorithm unless $\mathsf{NP}\subseteq\bigcap_{\varepsilon>0}\mathsf{DTIME}(2^{n^{\varepsilon}})$.
			\item Under the Satisfiability Hypothesis \citep{stearns1990power,mithardness2026sh}, budgeted selection has no $2^{2^{\kappa t_{\mathrm{dec}}}}\poly(N_\Xi)$-time algorithm for any fixed $\kappa<1$.
		\end{enumerate}
	\end{theorem}

	The reduction indexes one reference case, $n$ variable cases and $m$ clause cases by $\lceil\log_2(n+m+1)\rceil$ index bits. The budget allows one of two observations per variable, which encodes a truth assignment, and a clause case is distinguished from the reference case exactly when the assignment satisfies the clause. The observation formulas share only the index bits, which gives the logarithmic width (Appendix~E.5).
	
	The reduction is unconditional, so Theorem~\ref{thm:eth-treewidth} does not rest on the Exponential-Time Hypothesis \citep{impagliazzo2001ksat}, which recent preprints claim to refute by $k$-SAT algorithms with running time $2^{O(n\log\log n/\sqrt{\log n})}$ \citep{openai2026eth,anthropic2026eth}. Such algorithms are far from the bound $2^{(n+m)^{o(1)}}$ in item~(ii) and are consistent with the hypothesis in item~(iii) \citep{mithardness2026sh}. Together with the upper bound $2^{2^{2t_{\mathrm{dec}}+O(1)}}\poly(N_\Xi)$ of Corollary~\ref{cor:constraint-treewidth-fpt}, item~(iii) places the optimal coefficient of $t_{\mathrm{dec}}$ in the inner exponent between $1$ and $2$ for Boolean encodings.

	\begin{corollary}[Polynomial-size exact compilation]
		\label{cor:general-compilation-barrier}
		A polynomial-time transformation of every succinct instance into a polynomial-size explicit exact representation preserving its observation catalogue, costs, and sufficient sets would imply $\Sigma_2^{\mathsf P}=\mathsf{NP}$. If the representation also has maximum arity two and $s=O(\sqrt{\log N_{\mathrm{succ}}})$, it would imply $\Sigma_2^{\mathsf P}=\mathsf P$.
	\end{corollary}
	
	The two implications use different hypotheses and are proved in Appendix~E.4. Without a useful representation, the exact counterexample-guided procedure in Appendix~H.1 remains applicable.

	\section{Evaluation}
	\label{sec:evaluation}
	
	The evaluation answers three questions about the algorithms of Section~\ref{sec:relation-dp} on explicit finite-state representations. \emph{RQ1 (correctness):} do the implementations return minimum-cost sufficient sets? Experiment~1 compares them with exhaustive enumeration on $97$ small configurations, including the running example. \emph{RQ2 (cost):} how does optimization time grow with the number of states $s$ and the tree size $n$, and how does the relation-indexed dynamic program compare with two alternatives? Experiment~2 uses $180$ generated instances. \emph{RQ3 (reuse and pruning):} what is gained by reusing a subtree table across contexts (Corollary~\ref{cor:canonical-cost-profile}) and by removing dominated entries (Corollary~\ref{cor:profile-frontier})? Experiment~3 uses $100$ base instances and $2{,}680$ instance--context tasks.
	
	We compare three implementations written for this paper: the relation-indexed dynamic program of Appendix~C.4 (Relation DP); a dynamic program over paired assignments that joins, filters and projects pairs of local transitions (CSP DP); and counterexample-guided selection with a hitting-set master and a two-copy SMT query (SMT--CEGIS, Appendix~H.1).

	\subsection{Experiment 1: exactness against exhaustive enumeration}
	\label{sec:exp1}
	
	The correctness suite contains $97$ configurations: $90$ constrained Boolean chains primitive instances, two representations of the forty-byte EVM instance, and five boundary cases. The latter cover constant results, an insufficient catalogue, a restricted context, duplicate observations, and zero costs. Appendix~H.2.1 specifies the input counts, observation counts, seeds, and checks.
	
	For every configuration, an exhaustive reference table determines sufficiency for every observation subset. We compare these decisions with the relation criterion before and after congruence reduction. The list of sufficient subsets also supplies an exhaustive minimum-cost reference for each tested cost assignment. All three solvers are checked with quotient preprocessing enabled and disabled; a returned selection must be sufficient in the reference table and have the reference minimum cost. Different selections of equal minimum cost are accepted.

	All 40,590 subset comparisons agree with the reference, both before and after quotient reduction. The 289 weighted tasks comprise 205 finite optima and 84 infeasibility cases. Across the six solver and preprocessing combinations, all 1,734 records complete: 1,230 return optimal selections and 504 report infeasibility. No optimum-cost, infeasibility, or reconstruction discrepancy is recorded, and all completed answers also pass the post-optimization SMT check. These counts distinguish test configurations, cost assignments, and solver executions rather than treating them as independent samples.
	
	For the running example, both state representations return the unit-cost optimum $5$, and the seven-member clutter is recovered exactly. Three further suites check the constructions used in the proofs (Appendix~H.2.8). All $1{,}098$ subset-to-relation comparisons on the construction of Theorem~\ref{thm:interface-lower-bound} at $s=2,\ldots,5$ agree with the closed-form relation. Full Relation DP, frontier Relation DP and paired CSP agree with complete-run enumeration in all $1{,}800$ solver--context checks on $19$ small instances. All $2{,}196$ subset relations under positive and zero costs and all $1{,}098$ tagged-context realizations agree as well.
	
	\subsection{Experiment 2: structured scaling and composition}
	\label{sec:exp2}
	
	\subsubsection{Protocol and implementations}
	
	The scaling grid has $180$ instances: two families, $s\in\{2,3,4\}$, $n\in\{15,63,127\}$, and seeds $1000$--$1009$. The deterministic family has functional local transitions. The relational family can admit a second output for a nonroot child-state tuple, so that a full run is the case. Every leaf has an identity observation, each nonroot internal node has a parity observation with probability $0.5$, and the root decoder is a parity. Costs are integer multiples of $1/8$ between $0$ and $24$ and are compared exactly (Appendix~H.2.2). All three methods receive the same tables, costs, trimming and quotient preprocessing; Relation DP is also run without the quotient. Each configuration is timed once, and $30$ instances are run three more times per method to assess timing variation.
	
	Each pipeline runs in a fresh process on one CPU core with a $300$-second deadline and an $8$-GiB virtual-memory limit; the deadline covers preprocessing, optimization and independent checking. The check is a fresh two-copy SMT query on the unreduced representation. For a returned selection it establishes sufficiency and recomputes the cost; for an infeasibility answer it finds two cases with different results that agree on all candidates. Minimality is checked by agreement between the implementations. Total times include instance loading, preprocessing, solver construction, optimization and the check.

	\subsubsection{Completed cases and computational cost}
	
	Relation DP and CSP DP each complete 174 of 180 pipelines, comprising 104 optimal selections and 70 infeasibility decisions. SMT--CEGIS completes 132, comprising 76 optimal selections and 56 infeasibility decisions. The remaining 6, 6, and 48 pipelines reach the time limit. Across the 174 cases completed by both structured methods, feasibility status always agrees, and the 104 finite optimum costs agree exactly. SMT--CEGIS agrees with Relation DP on all 132 jointly completed cases, including the 76 finite optima. Including the no-quotient runs, all 654 completed main records pass their independent checks.
	
	\begin{table}[t]
		\caption{Scaling-grid optimization times at $n=63,127$, conditional on completion of the SMT-checked pipeline. Times are seconds; the complete grid is in Appendix~H.2.3. Each cell gives completed records out of ten and their median optimization time; solver construction and post-optimization checking are excluded. Missing phase records prevent identifying whether optimization completed in a timed-out pipeline.}
		\label{tab:scaling}
		\centering\small
		\setlength{\tabcolsep}{4pt}
		\begin{tabular}{@{}lrrccc@{}}
			\toprule
			Family & $s$ & $n$ & Relation DP & CSP DP & SMT--CEGIS \\
			\midrule
			Deterministic & $2$ & $63$ & 10/10; 0.0037 & 10/10; 0.0084 & 10/10; 2.5939 \\
			Deterministic & $2$ & $127$ & 10/10; 0.0057 & 10/10; 0.0119 & 10/10; 7.2851 \\
			Deterministic & $3$ & $63$ & 10/10; 0.0075 & 10/10; 0.0288 & 5/10; 54.6964 \\
			Deterministic & $3$ & $127$ & 10/10; 0.0091 & 10/10; 0.0476 & 0/10; -- \\
			Deterministic & $4$ & $63$ & 10/10; 0.0146 & 10/10; 0.1046 & 1/10; 165.2537 \\
			Deterministic & $4$ & $127$ & 4/10; 0.0279 & 4/10; 0.2402 & 0/10; -- \\
			\midrule
			Relational & $2$ & $63$ & 10/10; 0.0031 & 10/10; 0.0086 & 10/10; 0.7136 \\
			Relational & $2$ & $127$ & 10/10; 0.0048 & 10/10; 0.0124 & 10/10; 1.4383 \\
			Relational & $3$ & $63$ & 10/10; 0.0038 & 10/10; 0.0249 & 10/10; 7.7985 \\
			Relational & $3$ & $127$ & 10/10; 0.0047 & 10/10; 0.0417 & 8/10; 64.8848 \\
			Relational & $4$ & $63$ & 10/10; 0.0053 & 10/10; 0.0678 & 8/10; 14.5451 \\
			Relational & $4$ & $127$ & 10/10; 0.0072 & 10/10; 0.1318 & 0/10; -- \\
			\bottomrule
		\end{tabular}
	\end{table}
	
	Table~\ref{tab:scaling} reports optimization time; Appendix~H.2.3 gives the checked totals. The completed instances include $22$ constant-result cases with empty optimal selections and $70$ infeasible cases. All infeasible cases come from the relational family, whose $60$ instances with $s\in\{3,4\}$ have no sufficient subset, so the relational rows at these sizes measure infeasibility detection.
	
	On jointly completed cases, the median total-time ratios relative to Relation DP are $11.00$ for SMT--CEGIS and $1.071$ for CSP DP; on nonconstant finite optima they are $10.74$ on $54$ cases and $1.037$ on $82$ cases. The independent check dominates total time. For deterministic $s=4,n=63$, Relation DP has median optimization, checking, and total times of $0.0146$, $43.428$, and $43.468$ seconds, and for optimization alone the median CSP-to-relation ratio over the $174$ paired completions is $4.79$. The six pipelines that time out for both structured methods left no phase records, so the phase in which they stopped is unknown (Appendix~H.2.3).

	\subsubsection{Contextual classes, quotient reduction, and reuse}
	
	On the construction of Theorem~\ref{thm:interface-lower-bound} with decoder $\rho(j)=j\bmod 2$, Relation DP reaches peak table sizes $2$, $8$, $64$ and $1024$ at $s=2,3,4,5$, matching $2^{\binom{s}{2}}$, and all three methods agree on the twenty finite optimum costs obtained from five cost assignments per size. Rejecting insufficient candidates at the root before insertion lowers the peaks to $2,4,16,256$, the values recorded by CSP DP, with the same optima (Appendix~H.2.6). Quotient preprocessing leaves the maximum state cardinality unchanged in all $174$ completed pairs, and the median ratio of time without it to time with it is $0.988$. In the deterministic family the congruence cannot merge any states, because distinct parent states have disjoint predecessor sets and identity observations separate the leaf states. In a first reuse comparison on ten deterministic $31$-node bases with twenty contexts each, Relation DP completes all ten batches and SMT--CEGIS nine, and all $180$ jointly returned costs agree. At $s=3$ the median batch time is $0.00978$ seconds for Relation DP and $64.766$ seconds for SMT--CEGIS (Appendix~H.2.5). Section~\ref{sec:exp3} gives the controlled comparison.
	
	\subsection{Experiment 3: controlled reuse and cost-profile reduction}
	\label{sec:exp3}
	
	\subsubsection{Protocol and checks}
	The grid contains $100$ base instances: a deterministic and a feasible relational family, $(s,n)\in\{(3,31),(3,63),(4,31),(4,63),(5,15)\}$, and ten seeds per setting. Identity observations at nondeterministic nodes make the complete catalogue sufficient in the relational family, so every optimum is finite; costs are positive integer multiples of $1/8$.
	
	A context is identified by the set of boundary pairs that it forbids. At $s=3$ each base has seven contexts, six observation-free restriction-and-decoder tests and one tagged test (Appendix~D.3); at $s=4,5$ it has twenty of each kind. This gives $2{,}680$ instance--context tasks.
	
	Four configurations use the same inputs: full cached Relation DP, the same recurrence rebuilt for each context, cached frontier Relation DP, and cached paired CSP. Each instance--method pair is measured ten times under two fresh-process protocols, first-build and prewarmed (three untimed builds and scans). Optimization time is the sum of constructor, table-building and scanning times. After the timed batch, an exact finite-state two-run check and an integer-cost check validate every answer without SMT. Each job has one CPU core, a $120$-second budget and an $8$-GiB address-space limit (Appendix~H.2.9).
	
	All $8{,}000$ jobs complete, yielding $214{,}400$ query records. Costs and returned sets agree across all methods, protocols and repetitions on every task. The complete Relation DP and paired-CSP tables are equal on all $100$ bases, and each frontier equals the nondominated subfamily of its full table. Cached, rebuilt and frontier Relation DP share one recurrence, so their agreement tests reuse and pruning.

	\subsubsection{Reuse and representation costs}
	Table~\ref{tab:controlled-reuse} reports prewarmed optimization ratios. Rebuilding takes $6.88$--$6.95$ times the cached time for seven contexts and $39.43$--$39.82$ times for forty. The corresponding first-build ranges are $6.70$--$6.86$ and $38.87$--$39.60$. After warm-up, the median per-build cost of rebuilding, relative to one cached construction, ranges from $0.986$ to $1.002$ across settings. Thus the measured reuse ratios approach the number of contexts when scan costs are small.
	
	With both methods caching, paired CSP takes $4.16$--$6.49$ times the optimization time of Relation DP. For feasible relational $s=4,n=63$, the rebuilding and CSP ratios are $39.716$ and $6.487$, with $95\%$ bootstrap intervals $[39.609,39.837]$ and $[6.354,6.861]$. Ratios are paired within each base and repetition, reduced to a median over ten repetitions, and then summarized across the ten bases in a setting. Bootstrap resampling is over base instances. Checking is excluded from these ratios and reported separately in Appendix~H.2.9.
	
	\begin{table}[t]
		\caption{Prewarmed optimization-time ratios relative to full cached Relation DP. D denotes deterministic and R feasible relational instances. Each row uses ten base instances, each measured ten times per method. Values below one favor the named method. Optimization includes construction and scans but excludes warm-up and answer checking.}
		\label{tab:controlled-reuse}
		\centering\small
		\setlength{\tabcolsep}{6pt}
		\begin{tabular}{@{}crrrccc@{}}
			\toprule
			Family & $s$ & $n$ & Contexts & Rebuilt relation & Cached CSP & Cached frontier \\
			\midrule
			D & $3$ & $31$ & $7$ & 6.877 & 4.157 & 1.044 \\
			D & $3$ & $63$ & $7$ & 6.945 & 4.280 & 1.037 \\
			D & $4$ & $31$ & $40$ & 39.810 & 5.903 & 0.922 \\
			D & $4$ & $63$ & $40$ & 39.817 & 6.165 & 0.921 \\
			D & $5$ & $15$ & $40$ & 39.432 & 4.735 & 0.992 \\
			R & $3$ & $31$ & $7$ & 6.893 & 4.748 & 0.957 \\
			R & $3$ & $63$ & $7$ & 6.952 & 5.043 & 0.951 \\
			R & $4$ & $31$ & $40$ & 39.549 & 6.344 & 0.866 \\
			R & $4$ & $63$ & $40$ & 39.716 & 6.487 & 0.866 \\
			R & $5$ & $15$ & $40$ & 39.433 & 5.551 & 0.910 \\
			\bottomrule
		\end{tabular}
	\end{table}
	
	\subsubsection{Cost-aware profile reduction}
	Frontier pruning reduces root-profile size in $47$ of $100$ bases, peak node-table size in $74$, and both summed node-table size and child-relation combinations in $97$. Median per-base reductions are $20.00\%$, $15.03\%$, and $29.21\%$ for peak size, summed size, and combinations. The $1{,}214$ recorded removals count deletion events during local updates and subtree composition, not only root entries. For feasible relational $s=4,n=63$, summed size and combinations decrease by medians of $24.86\%$ and $45.02\%$.
	
	Runtime depends on the balance between removed work and dominance testing. Pruning is faster than the full table in eight of the ten settings, with prewarmed ratios from $0.866$ to $0.992$, and slower in the two deterministic $s=3$ settings, with ratios $1.037$ and $1.044$. The median over the $100$ per-base ratios is $0.942$. Appendix~H.2.9 reports both protocols with their intervals.
	
	\subsection{Threats to validity}
	
	\emph{Internal.} Relation DP and CSP DP use separate recurrences and share instance loading, cost validation, trimming and quotient code, so their agreement checks the recurrences; Experiment~1 covers the shared code by exhaustive enumeration on small instances. Sufficiency of every returned set is checked by a separate two-run query, and minimality on large instances rests on agreement between implementations. Unsatisfiability answers of the SMT solver are trusted.
	\emph{Construct.} In Experiment~2 the independent check dominates total time in several settings, so optimization time and checked-pipeline time are reported separately, and all ratios are conditional on completion.
	\emph{External.} The instances are generated finite-state trees with synthetic prices, together with one 40-byte program. The results characterize the three implementations on these families; off-the-shelf abduction, QBF, MaxSAT and knowledge-compilation tools are outside the comparison.

	\section{Related Work}
	\label{sec:related}
	
	Minimum observation selection is established in sensor placement, diagnosability, critical-pair analysis, and discernibility-based reduction \citep{debouk2002sensor,jiang2003sensor,bittner2012symbolic,cabasino2013sensor,santoro2017diagnosis,christopher2024critical,diedrich2024critical,skowron1992discernibility}. These works underlie the explicit-table and counterexample-guided formulations. Query determinacy asks whether view answers fix a query result \citep{nash2010views}; sufficiency is this condition on the set of compatible valuations, with the further objective of selecting views at minimum cost. Unlike tests distinguishing all objects, only opposite-result pairs must be separated here. For a fixed selection, insufficiency is witnessed by two complete runs, relating the condition to $2$-safety hyperproperties and self-composition \citep{clarkson2010hyperproperties,barthe2011selfcomposition}. The budgeted search additionally quantifies over selections.
	
	Functional dependency is also used for verification reduction, while incremental SAT and interpolation can detect dependency on base functions and construct a witnessing function \citep{jiang2004dependency,lee2007dependency}. Independent-support extraction and definability for model counting identify determining variable sets \citep{ivrii2016support,lagniez2020definability}. Our observations may be derived functions, and only a specified result must be determined. Dependency detection or an inclusion-minimal determining set does not by itself solve the minimum-cost problem.

	In software engineering, the closest relatives choose where to instrument a program: optimal profiling places a minimum-cost set of counters from which all remaining counts follow \citep{ball1994optimally}, and automated log placement selects log statements that disambiguate execution paths under an overhead budget \citep{zhao2017log20}. Those problems determine paths or counts of one program; ours determines an arbitrary Boolean result under compatibility constraints and prices.

	Global explanations have a direct connection to the essential-variable characterization on the full Boolean cube \citep{bassan2024global}. Domain constraints and background knowledge can change sufficient explanations \citep{gorji2022constraints,yu2023background}. A local explanation fixes values for one input; our global selection must determine results for every compatible input, with those selected values allowed to vary. Eiter and Gottlob establish second-level complexity for abduction \citep{eiter1995abduction}; shortest implicants and minimum sufficient reasons have related, representation-dependent classifications \citep{umans2001implicants,barcelo2020interpretability}. Theorem~\ref{thm:sigma-two} supplies a restricted reduction for the global selection problem rather than introducing a new complexity level.
	
	Tree-decomposition algorithms for abduction merge hypothesis choices with the same boundary behavior \citep{gottlob2008abduction,gottlob2010treewidth}. QBF formulations yield double-exponential treewidth bounds, and quantified satisfiability has lower bounds of the same double-exponential form under ETH \citep{lampis2018qbf,lampis2018alternation}; Section~\ref{sec:boundaries} discusses the status of that hypothesis. Our paired encoding connects directly to this line. The interface theorems characterize interchangeability and cost removal for full and projected boundary relations; Theorem~\ref{thm:eth-treewidth} reduces $3$-SAT directly to this selection problem with logarithmic width; its consequences rest on hypotheses that the recent subexponential $k$-SAT algorithms do not affect. The projection and dominance operations use established constraint-processing and antichain principles \citep{dechter1989tree,freuder1990complexity,doyen2010antichain}. Conditional lower bounds for QBF and projected model counting use related width-compression ideas \citep{fichte2020qbf,fichte2018projected}; our reduction must preserve this problem's observation choices and unique auxiliary extensions.
	
	Rank-based dynamic programming retains representative partial solutions for weighted connectivity problems \citep{bodlaender2015rank}. Our cost-removal theorem fixes both the relation-indexed representation and its continuation tests; it does not rule out other symbolic or representative encodings. Value-of-information selection instead optimizes expected utility or uncertainty reduction, including conditional observation plans \citep{krause2009information}, whereas we require exact determination for every compatible valuation.
	
	Minimal and optimum abstraction selection seek an analysis configuration sufficient to prove a query \citep{liang2011abstractions,zhang2013abstractions}; here the selected objects are measurements that determine a result. Implicit-hitting-set abduction provides a mature solver comparison point \citep{ignatiev2016abduction}. Contextual equivalence and finite-state reduction supply semantic background \citep{milner1977fully,thatcher1968generalized,hogberg2007bisimulation}. Formal EVM systems provide execution semantics from which bounded encodings can be derived \citep{hildenbrandt2018kevm,grishchenko2018semantic,luu2016making,tsankov2018securify,frank2020ethbmc,permenev2020verx}. The Boolean separation concerns only the class defined in Appendix~G.2. Appendix~A.1 summarizes the comparison.

	\section{Scope and Limitations}
	\label{sec:limitations}
	\emph{Problem.} Selection is nonadaptive, prices are additive, and every observation can be requested independently; a request that returns several fields is one tuple-valued observation. The query is deterministic, and a query with internal quantification needs its own exact encoding (Appendix~A.2).
	\emph{Theory.} Exactness requires that every admitted run is realized by a compatible valuation. Running time depends on the state-space size of the representation, or on the domain cardinality and width of the constraint encoding; a $256$-bit word is a domain of $2^{256}$ values. The contextual guarantees hold for the declared context class, and a parent-fiber interface is tied to its parent transition. The width bound of Theorem~\ref{thm:eth-treewidth} is for Boolean domains.
	\emph{EVM.} The bounded-unrolling theorem is relative to a supplied operational semantics and trusted base. Relating that semantics to a particular EVM fork is a separate obligation, and the translation-and-certificate workflow has not been run end to end; the running example is verified by direct execution.
	\emph{Evaluation.} Instances and prices are generated; Section~\ref{sec:evaluation} lists the threats to validity.

	\section{Conclusion}
	
	We studied how to choose in advance, at minimum cost, the observations that determine a Boolean analysis result for every compatible valuation. The boundary compatibility relation is the exact interface for solving this problem compositionally: equal relations mean interchangeable partial selections in every context, and inclusion together with cost identifies the unique irredundant table. Projection to parent fibers specializes the table to a fixed connection. The problem is $\mathsf{NP}$-complete on explicit trees and $\Sigma_2^{\mathsf P}$-complete on circuits, and a width-preserving reduction from $3$-SAT shows that the double-exponential dependence on width is necessary for Boolean encodings unless $3$-SAT has $2^{(n+m)^{o(1)}}$-time algorithms. On generated instances the implementations agree with exhaustive enumeration, and reusing a subtree table across $7$ to $40$ contexts is $6.9$ to $39.8$ times faster than rebuilding it; pruning removes a median of $29\%$ of the table combinations, with running-time ratios between $0.87$ and $1.04$. The next step is to apply the method to bounded executions of deployed contracts, which requires validated encodings of small width.

	\section*{Ethics and Privacy Statement}
	The study uses generated instances and a fixed bytecode example, without personal data or deployed-contract interaction. Practical acquisition requires appropriate authorization, data retention, and responsible disclosure.
	
	\label{sec:main-end}
	\clearpage
	\label{sec:references-start}

	\clearpage
	\appendix
	
	\section{Logical Formulations and Query Semantics}
	\subsection{Comparison with Exact Observation-Selection Frameworks}
	\label{app:comparison}
	
	Appendix~A.1 separates the established finite-table and critical-pair components from the compositional results proved here.
	
	\begin{table*}[t]
		\caption{Relationship to exact observation-selection and structured reasoning methods.}
		\label{tab:comparison}
		\centering
		\small
		\setlength{\tabcolsep}{3pt}
		\begin{tabular}{@{}L{1.05in}L{1.65in}L{2.45in}@{}}
			\toprule
			Work & Relevant method & Relationship to this paper \\
			\midrule
			Debouk et al.; Jiang et al. \citep{debouk2002sensor,jiang2003sensor} & Costed sensor selection & Establish selection under observation costs for discrete-event systems. \\
			Bittner et al.; Diedrich et al. \citep{bittner2012symbolic,diedrich2024critical} & Symbolic observability and critical-pair refinement & Antecedents of the global double-copy fallback. \\
			Cabasino et al.; Santoro et al.; Christopher and Grastien \citep{cabasino2013sensor,santoro2017diagnosis,christopher2024critical} & Verifier-based and diagnostic observation selection & Optimize information sufficient for the specified diagnostic criterion. \\
			Ivrii et al. \citep{ivrii2016support} & Independent supports through group unsatisfiability & A related symbolic dependency formulation; Appendix~A.1 treats a specified result and finite-valued observations. \\
			Gottlob et al. \citep{gottlob2008abduction} & Tree-decomposed abduction & Merges hypothesis selections with the same boundary behavior; a direct structural antecedent. \\
			Lampis et al. \citep{lampis2018qbf} & Treewidth-aware quantified reasoning & Provides relevant double-exponential bounds; our semantic index is not a competing running-time lower bound. \\
			Dechter and Pearl; Freuder \citep{dechter1989tree,freuder1990complexity} & Bounded-width constraint processing & Supplies the bag-consistency principle used in the exact representation construction. \\
			This paper & Relation-indexed minimum-cost composition & Characterizes contextual sufficiency, its worst-case index, and the irredundant cost-profile frontier. \\
			\bottomrule
		\end{tabular}
	\end{table*}

	\subsubsection{Functional dependency and sufficiency}
	\begin{proposition}[Functional-dependency form] 
		A set $R\subseteq U$ is sufficient if and only if the functional dependency $R\to Q$ holds on $\OutcomeTable_\delta$.
	\end{proposition}
	
	\begin{proof}
		The dependency states that any two rows agreeing on all attributes in $R$ agree on the result attribute. Substituting the rows induced by compatible valuations gives exactly the definition of sufficiency.
	\end{proof}
	
	\subsubsection{Cost-preserving logical formulations}
	\label{app:logical-comparison}
	
	Fix a constraint encoding $\Xi$ from Definition~\ref{def:constraint-encoding}, and write $\Xi(X^0)$ and $\Xi(X^1)$ for its constraints over two disjoint copies of the variable set. Denote the copied distinguished variables by $b_{\mathrm{res}}^i$ and $y_c^i$. Define
	\begin{center}
		$\begin{aligned}
			A_\Xi&=\Xi(X^0)\land\Xi(X^1),\\
			E_c&=[y_c^0=y_c^1],\\
			\mathsf{TwinBad}_\Xi&=A_\Xi\land[b_{\mathrm{res}}^0\neq b_{\mathrm{res}}^1].
		\end{aligned}$
	\end{center}
	The fixed background is $\mathsf{TwinBad}_\Xi$ and the selectable constraint groups are $E_c$, each with cost $w(c)$. For an abductive formulation, introduce fresh Boolean hypotheses $\mathsf{hyp}_c$ and a fresh Boolean manifestation $m$, and set
	\begin{center}
		$\begin{aligned}
			\mathsf{Abd}_\Xi={}&A_\Xi\land[m\Longleftrightarrow(b_{\mathrm{res}}^0=b_{\mathrm{res}}^1)]\\
			&\land\bigwedge_{c\in U}(\mathsf{hyp}_c\Longrightarrow E_c).
		\end{aligned}$
	\end{center}
	Only positive hypotheses $\mathsf{hyp}_c$ may be selected, at the corresponding observation costs.
	
	\begin{proposition}[Logical equivalences and width]
		\label{prop:logical-reductions}
		For every $R\subseteq U$, the following statements are equivalent:
		\begin{enumerate}[label=(\roman*),leftmargin=*]
			\item $R$ is sufficient;
			\item $\mathsf{TwinBad}_\Xi\land\bigwedge_{c\in R}E_c$ is unsatisfiable;
			\item $\mathsf{Abd}_\Xi\land\bigwedge_{c\in R}\mathsf{hyp}_c$ is satisfiable and entails $m$.
		\end{enumerate}
		These correspondences preserve the cost of every selection. If $\Xi$ has a supplied primal-graph tree decomposition of width $t$, the paired background with all selectable groups and the abductive formulation have finite-domain constraint encodings with supplied primal-graph decompositions of width at most $\max\{2t+1,2\}$.
	\end{proposition}
	
	\begin{proof}
		A model of the formula in (ii) gives two solutions of $\Xi$ with different results and equal selected observations. The bijection in Definition~\ref{def:constraint-encoding} identifies these with exactly the compatible cases witnessing failure of sufficiency. This proves the first equivalence, including the possibility that the fixed background is already unsatisfiable when the result is constant.
		
		The abductive theory is consistent for every selection. Choose any compatible case, use its unique solution in both copies, and set $m$ and all selected hypotheses to true. Conversely, a model of the abductive theory with $m=0$ gives different results and equality of all selected observations. Any such counterexample pair extends to a model with $m=0$ by setting the selected hypotheses to true and the remaining ones to false. Thus (iii) holds precisely when no counterexample pair exists. Assigning cost $w(c)$ to group $E_c$ and hypothesis $\mathsf{hyp}_c$ preserves the objective. In particular, finding a subset-minimal inconsistent family is not sufficient to establish a minimum-cost answer.
		
		For the width bound, replace each underlying bag by the union of its two copies. Every new bag has at most $2(t+1)$ variables. The copied constraints retain containing bags, and a bag containing $y_c$ gives a paired bag containing both $y_c^0$ and $y_c^1$. The result variables are covered in the same way. Attach a bag $\{\mathsf{hyp}_c,y_c^0,y_c^1\}$ for each implication and a bag $\{m,b_{\mathrm{res}}^0,b_{\mathrm{res}}^1\}$ for the manifestation, at paired bags containing the corresponding two variables. These size-three attachments preserve the connected-bag condition and establish the bound.
	\end{proof}
	
	For Boolean $\Xi$, each local relation can be expanded into clauses excluding its forbidden assignments. The construction takes $2^{O(t+1)}\poly(N_\Xi)$ time and keeps primal width $O(t+1)$. Its clause-incidence graph has width $O(t+1)$ as well: for each clause, attach a bag containing the clause vertex and its variables to a bag containing its scope. The incidence graph here has a vertex for each variable and clause, with edges for occurrences. This supplies an explicit parameter comparison with propositional formulations; it does not assume a polynomial-size CNF expansion for unrestricted succinct relations.
	
	The reductions connect the problem to the symbolic approaches discussed in Section~\ref{sec:related}. They do not establish a faster general abduction algorithm. For a subtree with selected observations $R$, projecting the doubled subtree constraints onto its two boundary variables yields exactly $\CompatRel_v(R)$ by definition. Theorem~\ref{thm:full-abstraction} characterizes when equality of this particular projection is also necessary for interchangeability in every admissible context. A closed-model solver may use the fixed root criterion earlier and need not preserve that unrestricted interface.
	
	\subsection{Fixed Observation Sets and Query Semantics}
	\label{app:query-semantics}
	
	\paragraph{Nonadaptive acquisition.}
	The optimization chooses a fixed set $R$ before the complete case is known. It is appropriate when the measurement schema, instrumentation locations, or batch request must be committed before observation values are available. This is a condition on the intended acquisition interface, not a claim that adaptive acquisition is unavailable in every application. Adaptive acquisition instead chooses a decision tree whose next observation may depend on values already returned; its objective must specify, for example, worst-case or expected path cost. Such a policy is not one of the feasible objects in the present optimization.
	
	The distinction is visible in the finite EVM illustration. Under unit costs, every sufficient fixed set contains the selector observation and at least two observations from each branch, so its optimum is $5$. An adaptive policy first obtains the selector and then the two input-bit observations of the selected branch. Their conjunction determines the result, using at most $3$ observations. No fixed-set optimality claim compares against this adaptive policy. The example also assumes direct availability of the parity observations; calculating a parity only after purchasing both inputs would require a different acquisition model.
	
	\paragraph{Quantified verification results.}
	A deterministic query may itself contain quantification. Let $\mathcal P_{\mathrm{cfg}}$ be a finite configuration domain, let $\mathcal A_{\mathrm{adv}}(p_{\mathrm{cfg}})$ be a specified finite set of adversarial inputs for $p_{\mathrm{cfg}}\in\mathcal P_{\mathrm{cfg}}$, and let $B_{\mathrm{run}}(p_{\mathrm{cfg}},\alpha_{\mathrm{adv}})\in\Bool$ indicate whether the corresponding bounded execution reaches a bad state. The functions
	\begin{equation}
		\begin{aligned}
			Q_{\exists}(p_{\mathrm{cfg}})=1&\Longleftrightarrow \exists\alpha_{\mathrm{adv}}\in\mathcal A_{\mathrm{adv}}(p_{\mathrm{cfg}}),\ B_{\mathrm{run}}(p_{\mathrm{cfg}},\alpha_{\mathrm{adv}})=1,\\
			Q_{\forall}(p_{\mathrm{cfg}})=1&\Longleftrightarrow \forall\alpha_{\mathrm{adv}}\in\mathcal A_{\mathrm{adv}}(p_{\mathrm{cfg}}),\ B_{\mathrm{run}}(p_{\mathrm{cfg}},\alpha_{\mathrm{adv}})=0
		\end{aligned}
	\end{equation}
	are deterministic Boolean queries on configurations. Empty adversarial domains use the usual existential-false and universal-true conventions. With observations defined on $p_{\mathrm{cfg}}$, either function can instantiate $Q$ in Section~\ref{sec:setting} if an exact encoding of its graph is supplied. Because all domains are finite, complete expansion always defines such a graph; it need not give a compact encoding.
	
	In particular, inserting a free adversarial witness into a single-run unrolling does not by itself encode the graph of either quantified result. Different witnesses may have different bounded outcomes, and they may produce multiple extensions of the same configuration. The bijection and result-consistency conditions in Definition~\ref{def:constraint-encoding} must hold for the intended configuration domain and the quantified result. The single-run EVM schema establishes those conditions for a complete case that fixes its execution choices; it does not establish them for a configuration-level quantified query without a separate construction. Complexity bounds are measured in the size and width of the encoding actually supplied.
	
	\paragraph{Finite-valued results.}
	The representation and optimization arguments also apply to a deterministic result in a finite carrier $V_{\mathrm{res}}$. Replace the Boolean decoder by $\rho:S_{\rootof(T)}\to V_{\mathrm{res}}$ and define $\BadPairs_\rho$ by unequal decoder values. The paired-run, cost-recurrence, and reconstruction proofs are unchanged. If $|V_{\mathrm{res}}|\geq2$, two distinct output values implement all separating contexts used for full abstraction and profile removal; the Boolean hardness results remain special cases. A singleton result carrier makes the empty selection optimal. The EVM reachability schema and its concrete instance retain their Boolean interpretation.

	\subsubsection{Fixed-price observation groups}
	\label{app:observation-groups}
	Let $\mathcal G_{\mathrm{req}}$ be a finite catalogue of available requests. Request $g\in\mathcal G_{\mathrm{req}}$ returns a tuple of fields with a fixed nonnegative price $w_{\mathrm{req}}(g)$. Treat the complete returned tuple as one observation, and charge the price once when that request is selected. Two cases agree on the request precisely when they agree on every returned coordinate. Consequently, the sufficiency criterion and all additive-cost recurrences apply unchanged. Requests may overlap in their returned fields; overlap neither duplicates a selected request's cost nor invalidates the equality test. Locality still requires the tuple to factor through one node state, which may require a larger state or an ancestor placement. This models fixed bundles, not an arbitrary set-dependent discount function or an adaptive request policy. A changed request catalogue or price vector generally requires recomputing the cost profile, even if reachable relation semantics remain available.

	\section{Proofs for Exact Representations and Discernibility Recurrences}
	\label{app:core-proofs}
	\subsection{Exact construction and trimming}
	\begin{proof}[Proof of Theorem~\ref{thm:constraint-tree-construction}]
		For every variable $x$, the bags containing $x$ form a connected subtree of $T_\Xi$. If $x$ and $x'$ occur in one constraint scope, they are adjacent in $G_\Xi$ and therefore occur together in a bag. Thus the connected bag-subtrees associated with the variables in any fixed constraint scope intersect pairwise. Connected subtrees of a tree satisfy the Helly property \cite{dourado2012complexity}, so all variables in the scope occur together in at least one bag. Hence every constraint can be assigned to one containing bag. Root at a bag containing $b_{\mathrm{res}}$. A node with more than two children can be replaced by a binary tree of copies of its bag; this preserves every bag condition and the width. Assign the constraints of each underlying bag to one designated copy and assign no constraint to the remaining copies. Reuse $\mathcal T_\Xi=(T_\Xi,\Bag)$ for the refined decomposition, and let $\Xi_t$ be the constraints assigned to node $t$.
		
		For every node $t$, define
		\begin{equation}
			S_t=\prod_{x\in\Bag(t)}\mathsf{Dom}(x).
		\end{equation}
		For a node $t$ with ordered children $u$, define the local relation by
		\begin{equation}
			\begin{aligned}
				&((\alpha_u)_{u\in\children(t)},\alpha_t)\in\Gamma_t\\
				&\Longleftrightarrow
				\left[\bigwedge_{u\in\children(t)}
				\alpha_u|_{\Bag(u)\cap\Bag(t)}=\alpha_t|_{\Bag(u)\cap\Bag(t)}\right]
				\land
				\left[\bigwedge_{\psi\in\Xi_t}
				\alpha_t|_{\operatorname{scope}(\psi)}\text{ satisfies }\psi\right].
			\end{aligned}
		\end{equation}
		The first conjunction is empty at a leaf. Choose, for each $c\in U$, one node $\beta(c)$ whose bag contains $y_c$ and define $o_c(\alpha)=\alpha(y_c)$. The root bag contains $b_{\mathrm{res}}$, so define $\rho(\alpha)=\alpha(b_{\mathrm{res}})$.
		
		By Definition~\ref{def:constraint-encoding}, every $z\in\Comp(\delta)$ has a unique extension $\alpha_z\in\Sol(\Xi)$. Define
		\begin{equation}
			h_t(z)=\alpha_z|_{\Bag(t)}.
		\end{equation}
		Adjacent restrictions agree on bag intersections, and each assigned constraint is satisfied, so $(h_t(z))_t$ is a valid run.
		
		Conversely, take a valid run $(\alpha_t)_t$. For any variable $x$, adjacent consistency and connectedness of the bags containing $x$ imply that every occurrence of $x$ in the run has the same value. These values define one global assignment $\alpha$ on $\mathsf{Var}(\Xi)$. Every constraint is satisfied at the bag to which it was assigned, so $\alpha\in\Sol(\Xi)$. Let $z=\pi_{Z_\Xi}(\alpha)$. The bijection in Definition~\ref{def:constraint-encoding} implies $z\in\Comp(\delta)$ and $\alpha=\alpha_z$. Therefore the run is $(h_t(z))_t$. This proves
		\begin{equation}
			\{(h_t(z))_{t\in\Nodes(T_\Xi)}:z\in\Comp(\delta)\}=\Runs(T_\Xi,\Gamma).
		\end{equation}
		The output identities in Definition~\ref{def:constraint-encoding} give $Q(z)=\rho(h_{\rootof(T_\Xi)}(z))$ and $\Obs_c(z)=o_c(h_{\beta(c)}(z))$.
		
		Every bag contains at most $\width(\mathcal T_\Xi)+1$ variables, so $|S_t|\leq\dmax^{\width(\mathcal T_\Xi)+1}$. The refined tree has size linear in the supplied decomposition size. Since every node has at most two children, the Cartesian product containing a local relation has at most $\dmax^{3(\width(\mathcal T_\Xi)+1)}$ tuples. Enumerating these tuples, testing overlap equality, and evaluating the assigned constraint-membership procedures gives total explicit size and construction time $\dmax^{O(\width(\mathcal T_\Xi)+1)}\poly(N_\Xi)$.
	\end{proof}
	
	\begin{proof}[Proof of Lemma~\ref{lem:subtree-substitution}]
		Choose a full run with boundary state $a$ at $v$ and replace its restriction to $T_v$ by the given subtree run. Transitions inside the subtree remain valid, transitions outside are unchanged, and the parent of $v$ sees the same boundary state $a$.
	\end{proof}
	
	\begin{proof}[Proof of Proposition~\ref{prop:support-pruning}]
		No full run of the underlying representation uses a deleted state. Since only transitions incident to deleted states are removed, every full run of the underlying representation survives the restriction. Conversely, every full run of the restricted representation is also a full run of the underlying representation. Hence the two representations have exactly the same full run set.
		
		Every retained state remains useful because a full run witnessing its usefulness contains only useful states and therefore survives the restriction. It remains to verify usefulness of the retained transitions. Let
		\begin{equation}
			\gamma=((a_u)_{u\in\children(v)},a)\in\Gamma_v
		\end{equation}
		be a retained transition. For every child $u$, the state $a_u$ is useful, so choose a subtree run $\boldsymbol{\omega}^{u}\in\Runs_u(a_u)$. Combining these child runs with $\gamma$ gives a run $\boldsymbol{\omega}\in\Runs_v(a)$ whose root transition is $\gamma$. The parent state $a$ is useful, and Lemma~\ref{lem:subtree-substitution} therefore extends $\boldsymbol{\omega}$ to a full run containing $\gamma$. Thus every retained transition is useful, including the vacuous leaf case, and the restricted representation is trimmed.
		
		Every valuation-induced run is a full run, so the restricted state maps remain well defined and have the same image. The root decoder and local observation maps are unchanged on retained states. The induced complete outcome relation is therefore unchanged, which preserves exactness, every sufficient set, the global discernibility hypergraph, its inclusion-minimal clutter, and the optimum cost.
	\end{proof}
	
	\subsection{Discernibility characterization and recurrence}
	\label{app:discernibility-recursion}
	\begin{proof}[Proof of Proposition~\ref{prop:discernibility}]
		Suppose first that $R$ misses some $E\in\DiscClutter(\delta)$. Since $\DiscClutter(\delta)\subseteq\Disc_Q(\delta)$, there are compatible valuations with opposite results whose discernibility set is $E$. They agree on every observation in $R$, so $R$ is not sufficient.
		
		Conversely, suppose that $R$ is not sufficient. Then there are $z_0,z_1\in\Comp(\delta)$ with $Q(z_0)\neq Q(z_1)$ and
		$R\cap D(z_0,z_1)=\varnothing.$
		Because $U$ is finite, the realized discernibility set $D(z_0,z_1)$ contains an inclusion-minimal member $E\in\Disc_Q(\delta)$. Hence $E\in\DiscClutter(\delta)$ and $R\cap E=\varnothing$. This proves the equivalence. The final statement follows from the definition of the blocker.
	\end{proof}
	
	For $a,b\in S_v$, define the local discernibility set
	$L_v(a,b)=\{c\in B_v:o_c(a)\neq o_c(b)\}.$
	Recall that $\Runs_v(a)$ is the set of valid runs on $T_v$ whose state at $v$ is $a$. For $\boldsymbol{\omega}\in\Runs_v(a)$ and $\boldsymbol{\omega}'\in\Runs_v(b)$, define
	$D_v(\boldsymbol{\omega},\boldsymbol{\omega}')=\{c\in U_v:o_c(\omega_{\beta(c)})\neq o_c(\omega'_{\beta(c)})\}$
	and
	$\Disc_v(a,b)=\{D_v(\boldsymbol{\omega},\boldsymbol{\omega}'):\boldsymbol{\omega}\in\Runs_v(a),\ \boldsymbol{\omega}'\in\Runs_v(b)\}.$
	The family is empty if either $\Runs_v(a)$ or $\Runs_v(b)$ is empty.
	
	We recursively define $\MinDisc_v(a,b)$. For each pair
	$\boldsymbol{\alpha}\in\Pred_v(a),
	\boldsymbol{\alpha}'\in\Pred_v(b),$
	let $E_u$ range over $\MinDisc_u(\alpha_u,\alpha'_u)$ for each child $u$. The recurrence is
	\begin{equation}
		\MinDisc_v(a,b)=\MinInc\left\{L_v(a,b)\cup\bigcup_{u\in\children(v)}E_u:\begin{array}{l}\boldsymbol{\alpha}\in\Pred_v(a),\ \boldsymbol{\alpha}'\in\Pred_v(b),\\ E_u\in\MinDisc_u(\alpha_u,\alpha'_u)\text{ for every }u\end{array}\right\}.
	\end{equation}
	For a leaf, the child tuple and child union are empty. Thus the family is $\{L_v(a,b)\}$ when both states are admitted and is empty otherwise.
	
	\begin{lemma}[Minimal unions]
		\label{lem:minimal-unions}
		Let $I$ be finite, let $L$ be fixed, and let $(\mathcal Y_i)_{i\in I}$ be finite set families. Replacing every $\mathcal Y_i$ by $\MinInc\mathcal Y_i$ does not change the inclusion-minimal members of
		$
		\{L\cup\bigcup_{i\in I}Y_i:Y_i\in\mathcal Y_i\text{ for every }i\}.
		$
	\end{lemma}
	
	\begin{proof}[Proof of Lemma~\ref{lem:minimal-unions}]
		If $I=\varnothing$, both constructions yield the singleton family $\{L\}$. If $\mathcal Y_i=\varnothing$ for some $i\in I$, both generated families are empty. Assume henceforth that every $\mathcal Y_i$ is nonempty.
		
		Every $Y_i\in\mathcal Y_i$ contains some
		$Y'_i\in\MinInc\mathcal Y_i$ with $Y'_i\subseteq Y_i$.
		Hence every union generated from the underlying families contains a union
		generated from the minimal subfamilies. Conversely, every union generated
		from the minimal subfamilies is also generated from the underlying families.
		
		Let $X$ be inclusion-minimal among the unions generated from the underlying
		families. The first observation gives a union $X'$ generated from the
		minimal subfamilies with $X'\subseteq X$. Since $X'$ is also generated from
		the underlying families, minimality of $X$ implies $X'=X$. Thus $X$ is
		generated from the minimal subfamilies, and it is inclusion-minimal there
		as well.
		
		Conversely, let $X$ be inclusion-minimal among the unions generated from
		the minimal subfamilies. If some union $Y$ generated from the underlying
		families satisfied $Y\subsetneq X$, then the first observation would give
		a union $Y'$ generated from the minimal subfamilies with
		$Y'\subseteq Y\subsetneq X$, contradicting the minimality of $X$.
	\end{proof}
	
	\begin{theorem}[Exact bottom-up recurrence for discernibility sets]
		\label{thm:state-pair-recursion}
		For every node $v$ and every $a,b\in S_v$,
		$
		\MinDisc_v(a,b)=\MinInc\Disc_v(a,b).
		$
	\end{theorem}
	
	\begin{proof}[Proof of Theorem~\ref{thm:state-pair-recursion}]
		For a leaf $v$, there are no child subtrees, so the recurrence reduces to
		$\{L_v(a,b)\}$ whenever both states admit a subtree run, and to the empty
		family otherwise. This is exactly $\MinInc\Disc_v(a,b)$. Now let $v$ be an internal node and assume the claim holds for every child of $v$. A subtree run rooted at $a$ consists of a predecessor tuple $\boldsymbol{\alpha}\in\Pred_v(a)$ together with an arbitrary subtree run rooted at $\alpha_u$ for each child $u$ of $v$. The same description applies to a run rooted at $b$, with a predecessor tuple $\boldsymbol{\alpha}'\in\Pred_v(b)$ and a subtree run rooted at $\alpha'_u$ for each child $u$ of $v$. Since the observation bundles partition $U_v$, the discernibility set of the two runs is exactly
		$L_v(a,b)\cup\bigcup_{u\in\children(v)}D_u,$
		where $D_u\in\Disc_u(\alpha_u,\alpha'_u)$. Therefore $\Disc_v(a,b)$ is the union construction in the recursive definition with each $\MinDisc_u$ replaced by $\Disc_u$. The induction hypothesis and Lemma~\ref{lem:minimal-unions} show that inclusion minimization gives exactly $\MinDisc_v(a,b)$.
	\end{proof}
	
	\begin{proof}[Proof of Corollary~\ref{cor:root-clutter}]
		By exactness, compatible valuations map onto all valid runs, and the result of a run is $\rho$ of its root state. Thus the realized opposite-result discernibility family is
		$\Disc_Q(\delta)=\bigcup_{a,b:\rho(a)\neq\rho(b)}\Disc_{\rootof(T)}(a,b).$
		Apply Theorem~\ref{thm:state-pair-recursion} and inclusion-minimize the union over root-state pairs.
	\end{proof}
	
	\subsection{Boundary composition, cost recurrence, and reconstruction}
	\begin{proof}[Proof of Lemma~\ref{lem:relational-composition}]
		Suppose $(a,b)\in\CompatRel_v(R)$, witnessed by runs
		$\boldsymbol{\omega}\in\Runs_v(a)$ and
		$\boldsymbol{\omega}'\in\Runs_v(b)$. Agreement on the observations in
		$R\cap B_v$ gives $(a,b)\in\Eq_v(R\cap B_v)$. Restricting the two runs
		to each child subtree $T_u$ gives predecessor states
		$\alpha_u,\alpha'_u$ with
		$(\alpha_u,\alpha'_u)\in\CompatRel_u(R\cap U_u)$.
		Hence $(a,b)$ belongs to the right-hand side.
		
		Conversely, suppose $(a,b)$ belongs to the right-hand side. The lift
		supplies predecessor tuples for $a$ and $b$, together with witnessing
		child runs for each relation
		$\CompatRel_u(R\cap U_u)$. Combining these child runs with the two
		predecessor tuples gives runs rooted at $a$ and $b$. Local equality
		gives agreement on $R\cap B_v$, while the child witnesses give
		agreement on $R\cap U_u$ for every child $u$. Since $B_v$ and the
		child observation sets $U_u$ partition $U_v$, the two runs agree on
		every observation in $R$. Thus $(a,b)\in\CompatRel_v(R)$.
	\end{proof}
	
	\begin{proof}[Proof of Theorem~\ref{thm:root-relation-criterion}]
		Suppose that $(a,b)\in\CompatRel_{\rootof(T)}(R)\cap\BadPairs_\rho$. By definition, two full runs rooted at $a$ and $b$ agree on every observation in $R$.
		Exactness realizes these runs by compatible valuations $z,z'$. The
		root decoder gives $Q(z)=\rho(a)\neq\rho(b)=Q(z')$, while observation
		factorization gives $\Obs_c(z)=\Obs_c(z')$ for every $c\in R$.
		Hence $R$ is insufficient.
		
		Conversely, if $R$ is insufficient, there are compatible valuations
		$z,z'$ with $Q(z)\neq Q(z')$ and
		$\Obs_c(z)=\Obs_c(z')$ for every $c\in R$. Their induced full runs
		therefore witness a pair in $\CompatRel_{\rootof(T)}(R)$, and their
		root states belong to $\BadPairs_\rho$. Hence the intersection is
		nonempty.
	\end{proof}
	
	\begin{proof}[Proof of Lemma~\ref{lem:cost-recurrence}]
		Every $R\subseteq U_v$ decomposes uniquely into $\mathsf{LocalObs}=R\cap B_v$ and child selections $R_u=R\cap U_u$. Since $B_v$ and the child observation sets $U_u$ partition $U_v$, the costs add, and Lemma~\ref{lem:relational-composition} gives
		\begin{equation}
			\CompatRel_v(R)=\Eq_v(\mathsf{LocalObs})\cap\Lift_v((\CompatRel_u(R_u))_{u\in\children(v)}).
		\end{equation}
		Set $J=\Eq_v(\mathsf{LocalObs})$ and $K_u=\CompatRel_u(R_u)$. The resulting tuple is feasible in the displayed recurrence, while $\lambda_v(J)\leq w(\mathsf{LocalObs})$ and $C_u(K_u)\leq w(R_u)$. Hence the recurrence value is at most $w(R)$, and therefore at most $C_v(K)$ after minimizing over all $R$ inducing $K$.
		
		Conversely, take any feasible tuple in the recurrence with finite objective value. Since the objective value is finite, $\lambda_v(J)<+\infty$ and $C_u(K_u)<+\infty$ for every child $u$. Choose $\mathsf{LocalSel}_v(J)$ and, for every child $u$, a minimum-cost set $R_u\subseteq U_u$ inducing $K_u$; such a set exists because $U_u$ is finite and $C_u(K_u)<+\infty$. Their union induces $K$ by Lemma~\ref{lem:relational-composition} and has the displayed candidate cost. Thus $C_v(K)$ is at most every finite recurrence candidate. The two inequalities prove equality.
	\end{proof}
	
	\begin{proof}[Proof of Theorem~\ref{thm:relation-dp}]
		Proceed by induction on subtree height. At a leaf,
		\begin{equation}
			\Sel_v(K)=\mathsf{LocalSel}_v(J_v^K).
		\end{equation}
		The stored backpointer satisfies $K=J_v^K\cap\Lift_v(\langle\rangle)$. Lemma~\ref{lem:relational-composition} and the minimizing local choice therefore give
		\begin{equation}
			\CompatRel_v(\Sel_v(K))=K,\; w(\Sel_v(K))=\lambda_v(J_v^K)=C_v(K).
		\end{equation}
		
		At an internal node, the induction hypothesis gives
		\begin{equation}
			\CompatRel_u(\Sel_u(K_u^K))=K_u^K,\; w(\Sel_u(K_u^K))=C_u(K_u^K)
		\end{equation}
		for every child $u$. The recursive definition of $\Sel_v(K)$, Lemma~\ref{lem:relational-composition}, and the defining equality stored in $\mathsf{Back}_v(K)$ imply
		\begin{equation}
			\CompatRel_v(\Sel_v(K))=J_v^K\cap\Lift_v((K_u^K)_{u\in\children(v)})=K.
		\end{equation}
		Because the node-local and child observation sets are pairwise disjoint,
		\begin{equation}
			w(\Sel_v(K))=\lambda_v(J_v^K)+\sum_{u\in\children(v)}C_u(K_u^K)=C_v(K).
		\end{equation}
		This proves both reconstruction identities.
		
		By Theorem~\ref{thm:root-relation-criterion}, a root relation is feasible exactly when it is disjoint from $\BadPairs_\rho$. The semantic definition of $C_{\rootof(T)}$ and the reconstruction identities therefore show that the minimum over feasible root relations is the global optimum and that $\Sel_{\rootof(T)}(K^\star)$ realizes it. If no finite root entry is disjoint from $\BadPairs_\rho$, then no observation set induces a sufficient root relation, and hence no sufficient subset exists.
	\end{proof}
	
	\section{Quotient Reduction and Dynamic-Programming Proofs}
	\label{app:dp-proofs}
	
	\subsection{The coarsest congruence quotient of a fixed representation}
	\label{sec:coarsest-congruence}
	
	A family of equivalence relations $(\equiv_v)_{v\in \Nodes(T)}$ is a \emph{congruence family for the fixed representation} when all local observation maps and the root decoder are constant on equivalence classes and every local transition relation is saturated under the corresponding product equivalence: for every node $v$,
	\begin{equation}
		((a_u)_{u\in\children(v)},a)\in\Gamma_v
		\land a\equiv_v b
		\land\bigwedge_{u\in\children(v)}a_u\equiv_u b_u
		\Longrightarrow
		((b_u)_{u\in\children(v)},b)\in\Gamma_v.
	\end{equation}
	Because each $\equiv_v$ is symmetric, the implication is equivalent to invariance of $\Gamma_v$ under coordinatewise replacement by equivalent incident states.
	
	For a nonroot node $v$, let $\parentof(v)$ denote its parent. Let the ordered children of $\parentof(v)$ be $u_1,\ldots,u_m$, and suppose that $u_j=v$. For each $i\neq j$, let $\mu_i\in S_{u_i}$ denote a state of the corresponding sibling, and let $\upsilon\in S_{\parentof(v)}$ denote a state of the parent. Define
	\begin{equation}
		\label{eq:parent-fiber-definition}\Fiber_v(a)=\{((\mu_i)_{i\neq j},\upsilon):
		((\mu_1,\ldots,\mu_{j-1},a,\mu_{j+1},\ldots,\mu_m),\upsilon)
		\in\Gamma_{\parentof(v)}\}.
	\end{equation}
	where the retained child coordinates remain in their parent order. For $a,b\in S_v$, define $a\equiv_v^\star b$ if and only if all of the following hold:
	\begin{align}
		o_c(a)&=o_c(b) &&\text{for every } c\in B_v,\\
		\rho(a)&=\rho(b) &&\text{if } v=\rootof(T),\\
		\Pred_v(a)&=\Pred_v(b),\\
		\Fiber_v(a)&=\Fiber_v(b) &&\text{if } v\neq\rootof(T).
	\end{align}
	
	\begin{theorem}[Coarsest congruence family preserving the fixed representation]
		\label{thm:coarsest-congruence}
		The family $(\equiv_v^\star)_v$ is a congruence family, every congruence family for the fixed representation refines it, and its classes are computable in polynomial time from explicit tables.
	\end{theorem}
	
	\begin{corollary}[Coarsest congruence quotient of the fixed representation]
		\label{cor:canonical-quotient}
		For a trimmed exact representation, quotienting every state space, local relation, state map, local observation map, and the root decoder by $(\equiv_v^\star)_v$ yields a trimmed exact representation of the same instance. It preserves the complete outcome relation, the global discernibility hypergraph $\Disc_Q(\delta)$ and its inclusion-minimal clutter $\DiscClutter(\delta)$, every sufficient set, and the optimum cost. Among congruence quotients of the fixed representation, it has at most as many states at each node as any other quotient.
	\end{corollary}
	
	\subsection{Congruence quotient}
	
	The coordinate-deletion fibers $\Fiber_v$ and the relations $\equiv_v^\star$ are defined in Section~\ref{sec:coarsest-congruence} before their first use.
	
	\begin{proof}[Proof of Theorem~\ref{thm:coarsest-congruence}]
		The relation $\equiv_v^\star$ is an equivalence relation, since it is defined by equality of the local observation values, the root-decoder value when applicable, the predecessor set, and the parent fiber when applicable. Consider a transition $((a_u)_u,a)\in\Gamma_v$ with $a\equiv_v^\star b$ and $a_u\equiv_u^\star b_u$ for every child. Equality of predecessor sets first gives $((a_u)_u,b)\in\Gamma_v$. Replace the child coordinates one at a time. Equality of the corresponding relational fibers preserves membership in $\Gamma_v$ at every replacement, so $((b_u)_u,b)\in\Gamma_v$. Thus the family is a congruence family for the fixed representation.
		
		Now let $(\equiv_v)_v$ be any congruence family for the fixed representation and suppose $a\equiv_v b$. Observation and decoder equality are part of the definition. Replacing only the parent state in a local transition gives $\Pred_v(a)\subseteq\Pred_v(b)$; symmetry of $\equiv_v$ gives the reverse inclusion, and hence $\Pred_v(a)=\Pred_v(b)$. When $v$ is not the root, replacing only the occurrence of $a$ in a transition of $\parentof(v)$ gives $\Fiber_v(a)\subseteq\Fiber_v(b)$, and symmetry gives the reverse inclusion. Hence $a\equiv_v^\star b$, so every admissible family refines $(\equiv_v^\star)_v$. From explicit tables, the predecessor sets and parent fibers can be constructed as finite incidence lists. After sorting these lists, states can be grouped by identical signatures in time polynomial in the explicit representation size.
	\end{proof}
	
	For each node $v$, set $\overline S_v=S_v/{\equiv_v^\star}$ and let $\Quot_v:S_v\to\overline S_v$ be the quotient map. Define $\overline\Gamma_v$ as the image of $\Gamma_v$ under the product of the quotient maps on the child and parent coordinates, and define $\overline h_v=\Quot_v\circ h_v$. Since every local observation map and the root decoder are constant on equivalence classes, there are unique maps $\overline o_c:\overline S_{\beta(c)}\to V_c$ and $\overline\rho:\overline S_{\rootof(T)}\to\Bool$ satisfying $o_c=\overline o_c\circ\Quot_{\beta(c)}$ and $\rho=\overline\rho\circ\Quot_{\rootof(T)}$. The tree and observation placement are unchanged.
	
	\begin{proof}[Proof of Corollary~\ref{cor:canonical-quotient}]
		Mapping an underlying run to equivalence classes gives a quotient run. Conversely, fix a quotient run and choose, for each node $v$, a representative $a_v$ of the class assigned to $v$. Each quotient transition has an underlying representative transition. Saturation under product equivalence allows all incident states in that transition to be replaced by the chosen representatives. Hence $(a_v)_{v\in\Nodes(T)}$ is an underlying run, which exactness realizes by a compatible valuation. Observation values and the root result are constant on classes, so the quotient preserves the complete outcome relation and therefore the global discernibility hypergraph, its inclusion-minimal clutter, the sufficient-set family, and the optimum cost. Thus the quotient runs are exactly the runs induced by the quotient state maps $z\mapsto [h_v(z)]_{\equiv_v^\star}$.
		
		Every quotient state is the image of an underlying useful state, and a full run witnessing that state maps to a full quotient run containing its class. Every quotient transition is the image of an underlying transition; because the underlying representation is trimmed, a full run containing that transition maps to a full quotient run containing its quotient image. Hence every quotient state and transition is useful, so the quotient is trimmed.
		
		If $(\approx_v)_v$ is any other congruence family, Theorem~\ref{thm:coarsest-congruence} implies that $\approx_v$ refines $\equiv_v^\star$. The map $[a]_{\approx_v}\mapsto[a]_{\equiv_v^\star}$ is therefore a well-defined surjection at every node, proving the state-count comparison.
	\end{proof}
	\subsection{Selection reconstruction}
	\label{app:selection-reconstruction}
	
	Whenever $\lambda_v(J)<+\infty$, let
	\begin{equation}
		\mathsf{LocalSel}_v(J)\in\operatorname*{argmin}\{w(\mathsf{LocalObs}):\mathsf{LocalObs}\subseteq B_v,\ \Eq_v(\mathsf{LocalObs})=J\}
	\end{equation}
	denote a minimum-cost local witness. The sets $\mathsf{LocalSel}_v(J)$ need not be stored explicitly. Processing the local observations in a fixed order, it suffices to retain a predecessor relation and one selection bit for each reached relation at each observation prefix. These pointers allow $\mathsf{LocalSel}_v(J)$ to be reconstructed only when required by the global solution. Selecting $c$ intersects the current relation with the equality relation induced by $o_c$; omitting $c$ leaves the relation unchanged.

	For every finite entry $C_v(K)$, fix a minimizing tuple in Lemma~\ref{lem:cost-recurrence} and denote it by
	\begin{equation}
		\mathsf{Back}_v(K)=\left(J_v^K,(K_u^K)_{u\in\children(v)}\right).
	\end{equation}
	Define the reconstructed observation set $\Sel_v(K)$ recursively for finite entries by
	\begin{equation}
		\Sel_v(K)=
		\begin{cases}
			\mathsf{LocalSel}_v(J_v^K),&\children(v)=\langle\rangle,\\
			\mathsf{LocalSel}_v(J_v^K)\cup\displaystyle\bigcup_{u\in\children(v)}\Sel_u(K_u^K),&\children(v)\neq\langle\rangle.
		\end{cases}
	\end{equation}
	Reconstruction proceeds in postorder and is applied only to finite table entries.
	
	\subsection{Explicit dynamic program}
	
	\begin{algorithm}[H]
		\caption{Exact minimum-cost observation selection from an explicit tree-structured representation}
		\label{alg:relation-dp}
		\begin{algorithmic}[1]
			\REQUIRE Trimmed tree after optional congruence-quotient reduction, explicit local relations, local observation maps, costs, and root decoder
			\FOR{each node $v$}
			\STATE Scan the observations in $B_v$ in a fixed order
			\STATE Compute $\lambda_v(J)$ for every reached $J\in\mathsf{ERel}_v$
			\STATE Store one minimizing predecessor pointer for each reached prefix--relation entry
			\ENDFOR
			\FOR{each node $v$ in postorder}
			\STATE Initialize an empty table $C_v$; missing entries have value $+\infty$
			\FOR{each $J$ with $\lambda_v(J)<+\infty$ and each child tuple $(K_u)_{u\in\children(v)}$ with finite cost}
			\STATE $K\leftarrow J\cap\Lift_v((K_u)_{u\in\children(v)})$
			\STATE If the candidate cost improves $C_v(K)$, update $C_v(K)$ and set $\mathsf{Back}_v(K)\leftarrow(J,(K_u)_{u\in\children(v)})$
			\ENDFOR
			\ENDFOR
			\STATE Choose a minimum-cost finite root relation $K^\star$ disjoint from $\BadPairs_\rho$
			\STATE \textbf{return} $\Sel_{\rootof(T)}(K^\star)$ by evaluating the stored global and local pointers, or return infeasible
		\end{algorithmic}
	\end{algorithm}
	\subsection{Representation-level complexity bounds}
	
	\paragraph{Input representation.}
	States, transition tuples, local observation tables, the decoder, canonical value labels, and rational costs are explicitly encoded. The semantic witness maps from Definition~\ref{def:exact-decomposition} are not part of the optimization-stage input. Let
	\begin{equation}
		s=\max_v|S_v|,\; a_{\max}=\max_v|\children(v)|,\; \gamma_{\max}=\max_v|\Gamma_v|,\; \Omega_s=2^{\binom{s}{2}},
	\end{equation}
	and let $N$ be the total binary input length and $\ell_w$ the maximum numerator or denominator bit length.

	\begin{theorem}[Parameterized running time and space]
		\label{thm:fpt}
		For a trimmed exact representation, the optimization stage runs in
		\begin{equation}
			O\!\left(\left[|U|\Bell(s) s^2+|T|\Bell(s)\Omega_s^{a_{\max}}\bigl(\gamma_{\max}^2(a_{\max}+1)+s^2\bigr)\right]\poly(N)\right)
		\end{equation}
		Turing time. Every stored rational has $O(|U|\ell_w+\log(|U|+1))$ bits. With canonical relation indices and layered predecessor pointers, persistent space is
		\begin{equation}
			O\!\left(|T|\Omega_s\left[|U|\ell_w+\log(|U|+1)+(a_{\max}+1)(1+\log\Omega_s)\right]+|U|\Bell(s)(1+\log\Bell(s))\right)
		\end{equation}
		bits, excluding read-only input and output; extensional relation keys add $O(|T|\Omega_s s^2)$ bits. Thus the optimization stage is fixed-parameter tractable in $(s,a_{\max})$.
	\end{theorem}
	
	The proof is given in Appendix~C.6.
	
	\subsection{Complexity accounting}\label{app:complexity-accounting}
	
	\begin{proof}[Proof of Theorem~\ref{thm:fpt}]
		There are at most $\Omega_s$ reflexive symmetric relations on every node state space. Local equality relations are equivalence relations and therefore have at most $\Bell(s)$ possibilities. The local scan stores only these reached equivalence relations, with a canonical partition index or an explicit relation key. For each observation, its equality relation is computed from the explicit table in $O(s^2)$ time. The local scan performs at most two updates for each reached relation and observation, and each intersection costs $O(s^2)$, giving $O(|U|\Bell(s) s^2)$ time.
		
		At a node $v$, the global recurrence enumerates at most $\Bell(s)$ local relations and at most $\Omega_s^{|\children(v)|}\leq \Omega_s^{a_{\max}}$ child-relation tuples. Hence the number of local-relation and child-relation combinations is at most $\Bell(s)\Omega_s^{a_{\max}}$. A lift scans at most $\gamma_{\max}^2$ pairs of local transitions and checks at most $a_{\max}$ child-state pairs, at cost $O(\gamma_{\max}^2(a_{\max}+1))$. Intersecting the lift with the local relation costs $O(s^2)$. Thus the global recurrence costs $O\!\left(|T|\Bell(s)\Omega_s^{a_{\max}}\bigl(\gamma_{\max}^2(a_{\max}+1)+s^2\bigr)\right)$ unit-cost operations. Because the local transition relations are explicitly encoded, every polynomial dependence on $\gamma_{\max}$ is bounded by a polynomial in the explicit input length $N$. Hence $\gamma_{\max}$ contributes only to the polynomial input-size factor when establishing fixed-parameter tractability in $(s,a_{\max})$.
		
		It remains to bound the exact rational representation size in terms of the input. Every value $\lambda_v(J)$ is the cost of a subset of $B_v$, and every finite value $C_v(K)$ is the cost of a subset of $U_v$. The same is true of every candidate value formed by the recurrence, because the local bundle and the child subtrees are disjoint. Thus each finite rational encountered by the algorithm can be written as
		\begin{equation}
			\sum_{j=1}^{m}\frac{\mathsf{num}_j}{\mathsf{den}_j}
		\end{equation}
		for some $m\leq |U|$, where the binary lengths of $\mathsf{num}_j$ and $\mathsf{den}_j$ are at most $\ell_w$ and $\mathsf{den}_j>0$. Using $\prod_{j=1}^{m}\mathsf{den}_j$ as a common denominator gives denominator bit length at most $m\ell_w$ and numerator bit length at most $m\ell_w+\lceil\log_2(m+1)\rceil+1$. Reduction to lowest terms cannot increase either length. Hence every stored rational has bit length $O(|U|\ell_w+\log(|U|+1))$. Let $\ell_{\mathrm{cost}}=O(|U|\ell_w+\log(|U|+1))$ denote the maximum bit length of any stored rational. Since $|U|$ and $\ell_w$ are bounded by the explicit input length, $\ell_{\mathrm{cost}}=\poly(N)$. Standard binary algorithms perform the required integer additions, multiplications, greatest-common-divisor computations, and comparisons in time polynomial in $\ell_{\mathrm{cost}}$, and hence polynomial in $N$. Multiplying this bit-operation cost by the combinatorial operation counts established above gives the stated Turing-time bound.
		
		The local and global cost tables contain $O(|T|\Omega_s)$ rational entries. Every finite global entry stores one local-relation index and at most $a_{\max}$ child-relation indices, requiring $O((a_{\max}+1)(1+\log \Omega_s))$ bits. For node $v$, the layered local scan stores a predecessor index and one selection bit for each nonempty observation prefix and reached equivalence relation. The empty-prefix entry is implicit. Since the bundles $(B_v)_v$ partition $U$, there are $|U|$ nonempty prefix layers in total. Each layer has at most $\Bell(s)$ entries, whose partition indices need $O(1+\log\Bell(s))$ bits. Hence the local predecessor pointers require $O(|U|\Bell(s)(1+\log\Bell(s)))$ bits. Substituting the rational bit-length bound gives the stated persistent-space bound. Canonical relation indices avoid separate keys; extensional bit-matrix keys contribute the stated term in the theorem. Only reached entries are stored and initialized; absent costs are interpreted as $+\infty$. Thus no enumeration of the entire $\SymRel_v$ is needed, including in a one-node representation.
	\end{proof}
	\paragraph{Proof of Corollary~\ref{cor:constraint-treewidth-fpt}.}
	
	\begin{proof}
		Apply Theorem~\ref{thm:constraint-tree-construction}, trim the constructed representation, and optionally apply Corollary~\ref{cor:canonical-quotient}. The resulting model has maximum arity two, state bound $s\leq\dmax^{\width(\mathcal T_\Xi)+1}$, and explicit transition tables of size $\dmax^{O(\width(\mathcal T_\Xi)+1)}$. Hence
		$
		\Omega_s=2^{\binom{s}{2}}=2^{O\!\left(\dmax^{2(\width(\mathcal T_\Xi)+1)}\right)}.
		$
		Substitution into Theorem~\ref{thm:fpt}, together with the construction and trimming costs, gives the stated bound.
	\end{proof}
	
	\begin{proof}[Proof of Corollary~\ref{cor:computed-decomposition}]
		The primal graph is obtained by joining every pair in each supplied constraint scope; its explicit construction is polynomial in $N_{\mathrm{enc}}$. For a nonnegative integer $k_{\mathrm{tw}}$, Korhonen's algorithm either certifies that the graph has treewidth greater than $k_{\mathrm{tw}}$ or returns a decomposition of width at most $2k_{\mathrm{tw}}+1$, in time $2^{O(k_{\mathrm{tw}})}|\mathsf{Var}(\Xi)|$ \citep{korhonen2021treewidth}. Apply it for successive $k_{\mathrm{tw}}=0,1,\ldots$, stopping at the first returned decomposition. The process stops by $k_{\mathrm{tw}}=\operatorname{tw}(G_\Xi)$, and its cumulative time and output size are $2^{O(\operatorname{tw}(G_\Xi))}\poly(N_{\mathrm{enc}})$. 
		
		Apply Theorem~\ref{thm:constraint-tree-construction} and Corollary~\ref{cor:constraint-treewidth-fpt} to the returned decomposition. Its width is at most $2\operatorname{tw}(G_\Xi)+1$, so the exponent's domain factor is bounded by
		$\dmax^{2(2\operatorname{tw}(G_\Xi)+2)}=\dmax^{4(\operatorname{tw}(G_\Xi)+1)}$.
		For $\dmax\geq2$, the single-exponential construction and decomposition-output factors are absorbed by the displayed bound. If $\dmax=1$, each network variable has a unique value. The promised nonempty compatible domain then has one complete case, so every deterministic result is constant and the empty selection has minimum nonnegative cost. This case is handled directly without computing a decomposition.
	\end{proof}
	
	\begin{proposition}[Local profile computation and reconstruction]
		For each node $v$, the observation scan described before Theorem~\ref{thm:relation-dp} computes $\lambda_v(J)$ for every $J\in\SymRel_v$. For every finite entry, it stores layered predecessor pointers from which a minimum-cost witness $\mathsf{LocalSel}_v(J)\subseteq B_v$ can be reconstructed on demand.
	\end{proposition}
	
	\begin{proof}
		After processing a prefix $\mathsf{ScanPrefix}\subseteq B_v$, maintain for every relation $J$ the minimum cost of a subset $\mathsf{LocalObs}\subseteq\mathsf{ScanPrefix}$ with $\Eq_v(\mathsf{LocalObs})=J$, together with a predecessor pointer recording whether the last processed observation was omitted or selected. Initially the empty prefix realizes only $S_v^2$ at cost $0$, with witness $\varnothing$. When observation $c$ is processed, every subset of $\mathsf{ScanPrefix}\cup\{c\}$ either omits $c$ and retains its relation, or selects $c$ and intersects its former relation with the equality relation induced by $o_c$. Taking the less costly predecessor for each resulting relation preserves the invariant and its witness. Backtracking from any requested finite final entry yields a minimizing set $\mathsf{LocalSel}_v(J)$ for that entry.
	\end{proof}
	
	\begin{proposition}[Infeasibility detection]
		The final minimum in Theorem~\ref{thm:relation-dp} is $+\infty$ if and only if no sufficient subset of $U$ exists.
	\end{proposition}
	
	\begin{proof}
		If a finite root entry is disjoint from $\BadPairs_\rho$, Theorem~\ref{thm:relation-dp} reconstructs a set inducing that relation, and Theorem~\ref{thm:root-relation-criterion} makes the reconstructed set sufficient. Conversely, every sufficient set induces one finite root relation, and that relation is disjoint from $\BadPairs_\rho$. Hence absence of a finite feasible root entry is equivalent to absence of a sufficient set.
	\end{proof}
	
	The implementation may store only reached members of $\SymRel_v$ rather than all $2^{\binom{|S_v|}{2}}$ reflexive symmetric relations. The stated running time is a worst-case bound. Theorem~\ref{thm:interface-lower-bound} shows that every member of this domain can occur in one family of maximum node arity two. Thus every summary domain whose equality is sound for the sufficiency-status contextual criterion requires at least this many semantic values in the worst case, although an implementation need not enumerate or store the entire domain.
	
	\section{Contextual Interfaces and Cost-Profile Reduction}
	\subsection{Proofs for Boundary Interfaces}
	\label{app:interface-proofs}
	
	\begin{definition}[Canonical run semantics]
		\label{def:canonical-run-semantics}
		Let
		\begin{equation}
			\mathfrak M=(T,(S_x)_{x\in\Nodes(T)},(\Gamma_x)_{x\in\Nodes(T)},\rho,\beta,(o_c)_{c\in U_{\mathfrak M}})
		\end{equation}
		be a finite-state tree instance with Boolean root decoder. Its canonical run semantics is
		\begin{equation}
			\begin{aligned}
				\Comp(\mathfrak M)&=\Runs(T,\Gamma),\\
				Q_{\mathfrak M}(\boldsymbol{\omega})&=\rho(\omega_{\rootof(T)}),\\
				\Obs_c^{\mathfrak M}(\boldsymbol{\omega})&=o_c(\omega_{\beta(c)})
				\text{ for every }c\in U_{\mathfrak M}.
			\end{aligned}
		\end{equation}
		For $R\subseteq U_{\mathfrak M}$, write $\mathsf{Suff}_{\mathfrak M}(R)$ when
		\begin{equation}
			\begin{aligned}
				\forall\boldsymbol{\omega},\boldsymbol{\omega}'\in\Runs(T,\Gamma),
				\bigl[\forall c\in R,\ o_c(\omega_{\beta(c)})=o_c(\omega'_{\beta(c)})\bigr]
				\Longrightarrow
				\rho(\omega_{\rootof(T)})=\rho(\omega'_{\rootof(T)}).
			\end{aligned}
		\end{equation}
		The coordinate maps $h_x^{\mathfrak M}(\boldsymbol{\omega})=\omega_x$ make $\mathfrak M$ an exact tree-structured representation of this canonical run semantics. Consequently, Theorem~\ref{thm:root-relation-criterion} applies to every closed instance with this semantics.
	\end{definition}
	
	\begin{definition}[One-hole finite-state context and contextual equivalence]
		\label{def:sufficiency-context}
		Fix a trimmed finite-state subtree model $\mathfrak X$ with tree $T_{\mathfrak X}$, root $v$, boundary state space $\mathcal A=S_v$, and observation set $U_{\mathfrak X}=U_v$. A one-hole finite-state context $\mathfrak C$ over $\mathcal A$ consists of a finite rooted ordered tree $T_{\mathfrak C}$ with a distinguished nonroot leaf $v_{\mathrm{hole}}$ satisfying $S_{v_{\mathrm{hole}}}=\mathcal A$, no local relation at $v_{\mathrm{hole}}$, no context observation assigned to $v_{\mathrm{hole}}$, finite state spaces and local relations at every other context node, a Boolean root decoder $\rho_{\mathfrak C}$, and a finite context observation set $U_{\mathfrak C}$ with local observation maps. Assume $U_{\mathfrak C}\cap U_{\mathfrak X}=\varnothing$ and that the node sets are disjoint, renaming nodes if necessary.
		
		The composite $\mathfrak C[\mathfrak X]$ is formed by identifying $v_{\mathrm{hole}}$ with $v$ and replacing the hole by $T_{\mathfrak X}$. It retains the context transition relation at the parent of $v_{\mathrm{hole}}$, every local relation of $\mathfrak X$ at and below $v$, and the context relations at all remaining context nodes. Its observation set is $U_{\mathfrak C}\cup U_{\mathfrak X}$, and its root decoder is $\rho_{\mathfrak C}$. The context is $\mathfrak X$-admissible when
		$
		\Comp(\mathfrak C[\mathfrak X])\neq\varnothing.
		$
		For $R,R'\subseteq U_{\mathfrak X}$, define contextual equivalence for sufficiency by
		\begin{equation}
			\begin{aligned}
				R\equiv_{\mathfrak X}^{\mathsf{suff}}R'
				\Longleftrightarrow{}&
				\text{for every $\mathfrak X$-admissible context $\mathfrak C$ and every }R_{\mathfrak C}\subseteq U_{\mathfrak C},\\
				&\mathsf{Suff}_{\mathfrak C[\mathfrak X]}(R_{\mathfrak C}\cup R)
				\Longleftrightarrow
				\mathsf{Suff}_{\mathfrak C[\mathfrak X]}(R_{\mathfrak C}\cup R').
			\end{aligned}
		\end{equation}
		This contextual equivalence concerns only the sufficiency status of the composite; it does not assert trace equivalence, bisimulation, or preservation of arbitrary temporal properties.
	\end{definition}

	\begin{proof}[Proof of Theorem~\ref{thm:full-abstraction}]
		Assume first that $\CompatRel_v(R)=\CompatRel_v(R')$. Fix an $\mathfrak X$-admissible context $\mathfrak C$ and a context selection $R_{\mathfrak C}\subseteq U_{\mathfrak C}$. At the hole boundary, the two composite selections induce the same relation by assumption. Every context subtree not containing the hole is identical in the two composites and carries the same selected context observations, so it also induces the same relation in both composites. Applying Lemma~\ref{lem:relational-composition} successively along the unique path from the hole to the context root shows that the two composites induce the same root relation. By Appendix~D.1, each composite is an exact representation of its canonical run semantics. Theorem~\ref{thm:root-relation-criterion} therefore gives
		\begin{equation}
			\mathsf{Suff}_{\mathfrak C[\mathfrak X]}(R_{\mathfrak C}\cup R)
			\Longleftrightarrow
			\mathsf{Suff}_{\mathfrak C[\mathfrak X]}(R_{\mathfrak C}\cup R').
		\end{equation}
		Since the admissible context and context selection were arbitrary, $R\equiv_{\mathfrak X}^{\mathsf{suff}}R'$.
		
		Conversely, suppose $\CompatRel_v(R)\neq\CompatRel_v(R')$. Both relations are reflexive and symmetric because $\mathfrak X$ is trimmed. Hence there are distinct boundary states $a,b\in S_v$ such that $(a,b)$ belongs to exactly one of the two relations. Construct an observation-free unary context whose root $r$ has state space $S_r=\Bool$, whose unique child is the hole $v_{\mathrm{hole}}$, whose root decoder satisfies $\rho_{\mathfrak C}(q)=q$, and whose root transition relation is
		\begin{equation}
			\Gamma_r=\{((a),0),((b),1)\}.
		\end{equation}
		Trimming of $\mathfrak X$ supplies a subtree run rooted at $a$ and a subtree run rooted at $b$, so the context is $\mathfrak X$-admissible. Its context selection is empty. By the definition of $\Gamma_r$, every pair of composite runs with opposite decoded results has boundary states $a$ and $b$, in either order. Since the context has no observations, such a pair agrees on the selected observations exactly when $(a,b)\in\CompatRel_v(R)$, equivalently $(b,a)\in\CompatRel_v(R)$. Theorem~\ref{thm:root-relation-criterion} therefore makes exactly one of $R$ and $R'$ sufficient in this context. Thus $R\not\equiv_{\mathfrak X}^{\mathsf{suff}}R'$.
	\end{proof}
	
	\begin{proof}[Proof of Theorem~\ref{thm:interface-lower-bound}]
		Let $\mathcal A_s=\{1,\ldots,s\}$ and $U_s=\{c_e:e\in\binom{\mathcal A_s}{2}\}$. For every unordered pair $e=\{a,b\}\in\binom{\mathcal A_s}{2}$, let $\ell_e$ be a leaf with state space $S_{\ell_e}=\Bool$ and leaf relation
		\begin{equation}
			\Gamma_{\ell_e}=\{(\langle\rangle,0),(\langle\rangle,1)\}.
		\end{equation}
		Assign $c_e$ to $\ell_e$ by $\beta(c_e)=\ell_e$ and $o_{c_e}(z)=z$. Let $p_e$ be the unary parent of $\ell_e$, with state space $S_{p_e}=\mathcal A_s$. Define
		\begin{equation}
			\mathsf{Allow}_a^e=\{0\},\;\mathsf{Allow}_b^e=\{1\},\;\mathsf{Allow}_i^e=\{0,1\}\text{ for every }i\in\mathcal A_s\setminus\{a,b\},
		\end{equation}
		and define the transition relation at $p_e$ by
		\begin{equation}
			((z),i)\in\Gamma_{p_e}\Longleftrightarrow z\in\mathsf{Allow}_i^e.
		\end{equation} 
		Arrange the gadget roots $(p_e)_{e\in\binom{\mathcal A_s}{2}}$ below a binary tree, with state space $\mathcal A_s$ at every new internal node and transition relation
		\begin{equation}
			\{((i,i),i):i\in\mathcal A_s\}
		\end{equation}
		at every such node. Let $T_s$ be the resulting rooted tree. Every state and transition is useful, so the resulting model is trimmed.
		
		For boundary states $i,j$ and a gadget indexed by $e$, two runs through that gadget with parent states $i$ and $j$ can agree on $c_e$ if and only if $\mathsf{Allow}_i^e\cap\mathsf{Allow}_j^e\neq\varnothing$. This intersection is empty exactly when $e=\{i,j\}$. Hence, for every $R\subseteq U_s$,
		\begin{equation}
			\CompatRel_{\rootof(T_s)}(R)=\mathcal A_s^2\setminus\{(a,b),(b,a):\{a,b\}\in\binom{\mathcal A_s}{2},\ c_{\{a,b\}}\in R\}.
		\end{equation}
		As $R$ ranges over $2^{U_s}$, these are exactly all reflexive symmetric relations on $\mathcal A_s$. By Theorem~\ref{thm:full-abstraction}, distinct boundary compatibility relations determine distinct contextual equivalence classes for sufficiency. Hence every sound contextual summary map has at least $2^{\binom{s}{2}}$ distinct values.
	\end{proof}
	\paragraph{Proof of Corollary~\ref{cor:canonical-cost-profile}.}
	
	\begin{proof}
		If $\sigma_v(R)=\sigma_v(R')$, the hypothesis gives $R\equiv_{\mathfrak X}^{\mathsf{suff}}R'$. Theorem~\ref{thm:full-abstraction} therefore gives $\CompatRel_v(R)=\CompatRel_v(R')$. Hence every fiber of $\sigma_v$ is contained in one boundary-relation class.
		
		Fix a reachable relation $K$. Because $U_v$ is finite, the minimum in the definition of $C_v(K)$ is attained by some selection $R_K\subseteq U_v$. For every $R\subseteq U_v$ with $\CompatRel_v(R)=K$, the minimality of $R_K$ gives $w(R_K)\leq w(R)$. Replacing $R$ by $R_K$ in any context leaves the boundary relation at $v$ unchanged. Repeated application of Lemma~\ref{lem:relational-composition} therefore leaves every ancestor relation and the composite sufficiency status unchanged. Since the context and subtree observation sets are disjoint, the total cost does not increase. Thus retaining only $C_v(K)$ and one minimizing witness for each reachable relation loses no information for exact additive-cost composition.
	\end{proof}
	
	\paragraph{Solving the construction with a fixed decoder.}
	For the model in Theorem~\ref{thm:interface-lower-bound}, fix a Boolean decoder $\rho$ and close the model at its boundary. One minimum-cost sufficient set is
	\begin{center}
		$R_\rho=\{c_{\{a,b\}}:\rho(a)\neq\rho(b)\}.$
	\end{center}
	The displayed relation formula in the proof shows that only $c_{\{a,b\}}$ removes the pair $(a,b)$. Every cross-result pair therefore forces its corresponding observation. Selecting precisely these observations removes all such pairs, and nonnegative costs make additional observations unnecessary. The set is obtained by scanning the boundary pairs. Thus the construction realizes the maximal contextual index even though this closed optimization has a direct solution; the index is not a lower bound on its running time.
	
	\subsection{Projected Interfaces and Separator Recurrences}
	\label{app:projected-proofs}
	
	\subsubsection{Context factorization}
	
	Fix a trimmed subtree $\mathfrak X$ with root $v$ and a surjection $\pi_v:S_v\to\mathcal I_v$. Use the one-hole context of Definition~\ref{def:sufficiency-context}. Write $q_{\mathrm{par}}$ for the parent of its hole, and let the hole occupy coordinate $j_{\mathrm{hole}}$ in the ordered child tuple. The restriction in Section~\ref{sec:projected-interface} means the following: for every fixed assignment to the other children and the parent, replacing coordinate $j_{\mathrm{hole}}$ from $a$ to $b$ with $\pi_v(a)=\pi_v(b)$ preserves membership in $\Gamma_{q_{\mathrm{par}}}$ in both directions. Consequently, this relation factors through $\pi_v$ in the hole coordinate. The hole has no local relation or context observation, as required by Definition~\ref{def:sufficiency-context}.
	
	\begin{proof}[Proof of Theorem~\ref{thm:projected-interface}]
		For a fixed context and fixed context selection, two context extensions can form an indistinguishable pair with opposite results precisely when the hole is supplied with a suitable pair of subtree runs. At the first parent above the hole, the availability of such a pair depends on its hole states only through their $\pi_v$-values. Indeed, if a transition pair uses hole states $a,b$ and $(\pi_v(a),\pi_v(b))\in\CompatRel_v^{\pi}(R)$, choose witnesses $\widehat a,\widehat b$ with the same respective images and $(\widehat a,\widehat b)\in\CompatRel_v(R)$. The factorization condition permits these replacements in the two transitions. Subtree runs witnessing the latter pair agree on the selected subtree observations. All context observations are unchanged. The converse follows by taking the images of an actual pair of witnessing subtree runs. Thus the first-parent relation is determined exactly by $\CompatRel_v^{\pi}(R)$. Applying relational composition to the remaining ancestors proves that equal image relations give equal sufficiency status.
		
		For the converse, both image relations are reflexive on $\mathcal I_v$ because the subtree is trimmed and $\pi_v$ is onto; they are also symmetric. If they differ, some pair of distinct interface values $i_0,i_1\in\mathcal I_v$ belongs to exactly one. Construct a unary context with root state set $\Bool$, identity decoder, no observations, and transitions
		\begin{equation}
			\Gamma_{q_{\mathrm{par}}}=\{((a),0):\pi_v(a)=i_0\}\cup\{((a),1):\pi_v(a)=i_1\}.
		\end{equation}
		The relation factors through $\pi_v$. Each fiber has a subtree run, so the context is admissible. Its opposite-result pairs agree on the selected observations exactly when $(i_0,i_1)$ belongs to the image relation. Hence the context separates the two selections. The count follows because a reflexive symmetric relation on $\mathcal I_v$ is specified by its unordered off-diagonal pairs.
		
		Finally, every selection inducing $H$ has cost at least $C_v^{\pi}(H)$, and the finite catalogue supplies a minimizing selection whenever this value is finite. Replacing any selection by this minimizer preserves contextual sufficiency by the equivalence just proved and cannot increase the total additive cost. Conversely, each retained minimizer is an actual subtree selection. Minimizing over retained entries therefore gives the same optimum, including infeasibility.
	\end{proof}
	
	The case $|\mathcal I_v|=1$ is included: every image relation is the same singleton diagonal. A context may still make every selection insufficient, but cannot distinguish selections by their sufficiency status. The class-count bound is an upper bound for a fixed subtree; it is attained across the permitted models when $\pi_v$ is the identity in Theorem~\ref{thm:interface-lower-bound}.
	
	\subsubsection{Cost removal after projection}
	
	Let $\mathsf{ReachRel}_v^{\pi}=\{H:C_v^{\pi}(H)<+\infty\}$. For each retained image relation, store its exact cost and a minimizing subtree selection.
	
	\begin{corollary}[Cost removal at a projected interface]
		\label{cor:projected-removal}
		A family $\mathsf{KeepRel}_v^{\pi}\subseteq\mathsf{ReachRel}_v^{\pi}$ preserves every optimum in the context class of Theorem~\ref{thm:projected-interface} if and only if
		\begin{equation}
			\forall H\in\mathsf{ReachRel}_v^{\pi}\;\exists H'\in\mathsf{KeepRel}_v^{\pi}:\;
			H'\subseteq H\ \land\ C_v^{\pi}(H')\leq C_v^{\pi}(H).
		\end{equation}
		Its unique inclusion-minimal preserving family is the subfamily not dominated by a proper subrelation of no greater cost.
	\end{corollary}
	
	\begin{proof}
		Image-relation inclusion is preserved by the factored first-parent composition and all subsequent lifts and local intersections. This proves sufficiency of the condition. For necessity, apply the tagged-context construction in Appendix~D.3 to the interface carrier $\mathcal I_v$ and an image relation $H$ at which the condition fails. Pull each context transition back along $\pi_v$: a transition accepting interface value $i$ accepts every hole state in $\pi_v^{-1}(i)$. This is a $\pi_v$-restricted context, and the neutral transitions ensure admissibility. With its tag observation fixed, a subtree selection is sufficient exactly when its image relation is contained in $H$. The full profile has a feasible selection of cost $C_v^{\pi}(H)$; every feasible retained entry has larger cost, or none exists. Thus the optimum changes. Finiteness and strict inclusion yield the unique irredundant family by the descending-chain argument used in Corollary~\ref{cor:profile-frontier}.
	\end{proof}
	
	\subsubsection{Exact recurrence for a tree-decomposition separator}
	
	For the representation constructed from $\mathcal T_\Xi$, a state at node $v$ is a bag assignment. At a nonroot node define
	\begin{equation}
		\mathsf{Sep}_v=\Bag(v)\cap\Bag(\parentof(v)),\;
		\pi_v(a)=a|_{\mathsf{Sep}_v},\;
		\mathcal I_v=\pi_v(S_v).
	\end{equation}
	At the root one may take $\pi_v$ to be the identity. More generally, choose a root projection through which the decoder factors, $\rho=\rho_{\mathrm{int}}\circ\pi_{\rootof(T)}$. An empty separator has one assignment. All state carriers here are those remaining after trimming. The parent transition checks a child assignment only on the shared variables; all constraints assigned to the parent concern its own bag. Hence $\Gamma_v$ is invariant under replacement of any child state by another retained state with the same child-interface value. This remains true after trimming: both replacements use retained incident states, and trimming deletes exactly the transitions incident to a deleted state.
	
	The same recurrence applies to any family of surjections $\pi_v:S_v\to\mathcal I_v$ for which each parent transition factors through every child projection separately and the root decoder factors as above. Parent-fiber interfaces satisfy these conditions by Corollary~\ref{cor:parent-interface}. For child image relations $(H_u)_u$, define
	\begin{equation}
		\begin{aligned}
			\Lift_v^{\pi}((H_u)_u)=\{(a,b)\in S_v^2:{}&\exists\boldsymbol\alpha\in\Pred_v(a),\ \boldsymbol\alpha'\in\Pred_v(b),\\
			&\forall u\in\children(v),\ (\pi_u(\alpha_u),\pi_u(\alpha'_u))\in H_u\}.
		\end{aligned}
	\end{equation}
	At a leaf the child condition is empty. Recall that $\mathsf{ERel}_v$ consists of the equivalence relations on $S_v$. The local costs $\lambda_v$ are computed on these relations before projection. Set the minimum of an empty family to $+\infty$.
	
	\begin{proposition}[Exact projected-profile recurrence]
		\label{prop:separator-dp}
		The interface costs satisfy
		\begin{equation}
			\begin{aligned}
				C_v^{\pi}(H)=\min\{&\lambda_v(J)+\sum_{u\in\children(v)}C_u^{\pi}(H_u):\\
				&H=\pi_v^{[2]}\bigl(J\cap\Lift_v^{\pi}((H_u)_u)\bigr),\;
				J\in\mathsf{ERel}_v,\ H_u\in\mathsf{ReachRel}_u^{\pi}\}.
			\end{aligned}
		\end{equation}
		Keeping minimizing local and child choices reconstructs a selection of cost $C_v^{\pi}(H)$ with image relation $H$. At the root, minimize over entries disjoint from $\{(i,j)\in\mathcal I_{\rootof(T)}^2:\rho_{\mathrm{int}}(i)\neq\rho_{\mathrm{int}}(j)\}$ to obtain the full optimum. A nonroot table has at most $2^{\binom{|\mathcal I_v|}{2}}$ relation indices; for the separator choice, $|\mathcal I_v|\leq\dmax^{|\mathsf{Sep}_v|}$.
	\end{proposition}
	
	\begin{proof}
		Fix a selection $R\subseteq U_v$ and its child restrictions $R\cap U_u$. The full parent relation equals the local equality relation intersected with $\Lift_v^{\pi}((\CompatRel_u^{\pi}(R\cap U_u))_u)$. One inclusion follows by projecting actual child witnesses. For the reverse inclusion, the displayed lift supplies two predecessor tuples. For each child-interface pair, choose full child-state witnesses with those images and runs agreeing on the selected child observations. Replacing the predecessor entries by these witnesses preserves the two transitions, one child coordinate at a time, by the factorization property. The child witnesses therefore assemble into parent runs with the required local agreement. Projecting this parent relation proves the semantic recurrence.
		
		Every selection decomposes into disjoint local and child selections, whose costs add. Replacing their costs by the corresponding minima gives one inequality in the cost recurrence. Conversely, minimizing local and child selections are actual selections. Their union realizes the displayed image relation by the semantic recurrence and has exactly the summed cost, proving the other inequality. Induction on the tree establishes reconstruction. At the root, decoder factorization makes a full-state pair an opposite-result pair exactly when its image has different decoded values. The stated image-relation criterion therefore gives the same optimum. The table bound follows from reflexivity and symmetry of the image relations, and the interface-carrier bound follows from the separator domains.
	\end{proof}
	
	\subsubsection{Parent-fiber interfaces and closed roots}
	\label{app:parent-interface}
	\begin{proof}[Proof of Corollary~\ref{cor:parent-interface}]
		For a nonroot node $v$, let $a\sim_v^{\mathrm{par}}b$ mean $\Fiber_v(a)=\Fiber_v(b)$, and let $\pi_v^{\mathrm{par}}$ map a state to its equivalence class. Equality of sets makes this an equivalence relation, and the class map is onto. With the sibling coordinates and parent state fixed, a transition containing $a$ exists precisely when that retained tuple belongs to $\Fiber_v(a)$. Equal fibers therefore give invariance under replacement by $b$. Conversely, if a map permits such replacement for every fixed tuple, states sharing a map value must have equal fibers. Every admissible partition thus refines $\sim_v^{\mathrm{par}}$, proving the coarsest-partition assertion for this local connection.
		
		At each node, invariance in all child coordinates permits replacements one coordinate at a time. Proposition~\ref{prop:separator-dp} therefore applies simultaneously throughout the tree. Local observation equalities are imposed on full states before projection, so they need not be constant on parent-fiber classes. With $\pi_{\rootof(T)}^{\mathrm{par}}=\rho$ and the identity decoder on $\operatorname{im}\rho$, the root test is that the image relation contain no off-diagonal pair. The cost recurrence and its backpointers preserve a minimum-cost sufficient selection, including the absence of one.
		
		For the trimmed bag construction, assignments with the same separator restriction have equal parent fibers by overlap consistency. Distinct separator restrictions require distinct values in the parent bag on a shared variable, so their parent fibers are disjoint. Each retained state is useful and hence has a nonempty parent fiber. Those fibers therefore cannot be equal. Parent-fiber equality coincides exactly with separator-assignment equality on the retained states.
	\end{proof}
	
	For a fixed decoder one can avoid a root table altogether: enumerate its local and child choices, test each resulting relation against $\BadPairs_\rho$, and keep the cheapest sufficient witness. Every candidate is a valid selection, and every sufficient selection has an equally cheap recurrence candidate, so this scan preserves the optimum. It removes root-table materialization, not the enumeration of child choices, and does not return a reusable unrestricted root profile.
	
	\paragraph{Local complexity of projection.}
	Write $\mathsf{LocCount}_v=|\{J:\lambda_v(J)<+\infty\}|$ and $\mathsf{ProfCount}_u=|\mathsf{ReachRel}_u^\pi|$. Node $v$ considers at most $\mathsf{LocCount}_v\prod_{u\in\children(v)}\mathsf{ProfCount}_u$ local--child combinations. The first factor is at most $\Bell(|S_v|)$ and each child factor at most $2^{\binom{|\mathcal I_u|}{2}}$. A lift and image computation are polynomial in the explicit transition and state tables. Small separators improve the child factors when the local factor remains controlled; they do not by themselves improve the worst-case width bound. In particular, copied bags can have full-bag separators. The root-filtered count likewise gives no general reduction in the number of combinations or resident-memory bytes.
	
	This recurrence changes the interface representation but does not replace local filtering by its image. In general, $\pi_v^{[2]}(J\cap K)$ is strictly smaller than $\pi_v^{[2]}(J)\cap\pi_v^{[2]}(K)$. For example, on $S_v=\{a_0,a_1,b_0,b_1\}$, map $a_0,a_1$ to $i_0$ and $b_0,b_1$ to $i_1$. Let $J$ be the equivalence relation with sole nonsingleton class $\{a_0,b_0\}$, and let $K$ be the equivalence relation with sole nonsingleton class $\{a_1,b_1\}$. Both images contain $(i_0,i_1)$, while $J\cap K$ is the diagonal and its image does not. Filtering before projection is therefore essential. The correctness checks exercise these projected recurrences, while the performance measurements in Section~\ref{sec:evaluation} use the stated full-state implementations. No projected-recurrence timing is inferred from them.
	
	\subsection{Cost-Aware Reduction of Reusable Profiles}
	\label{app:profile-removal}
	
	\paragraph{Monotonicity under context composition.}
	If $K'\subseteq K$ at the hole, replacing $K$ by $K'$ cannot introduce a
	compatible pair at any ancestor. To see this, every predecessor pair admitted
	by a lift using $K'$ is also admitted by the same lift using $K$. Intersection
	with the fixed local equality relation preserves inclusion. Induction along
	the path to the context root proves inclusion of the resulting root
	relations. Thus a sufficient composite remains sufficient after the
	replacement. This argument also covers contexts that exclude some subtree
	states or have no sufficient subtree selection.
	
	\paragraph{A context realizing a prescribed conflict relation.}
	Fix $K\in\mathsf{ReachRel}_v$. Choose any total order on the finite boundary
	state space $S_v$, solely to enumerate unordered pairs, and define
	\begin{equation}
		\mathsf{ConfPairs}(K)=
		\{\{a,b\}:a,b\in S_v,\ a\neq b,\ (a,b)\notin K\}.
	\end{equation}
	Construct a unary context whose only child is the hole. For each
	$\{a,b\}\in\mathsf{ConfPairs}(K)$ with $a<b$, introduce two distinct root
	states $\mathsf{edge}(a,b,0)$ and $\mathsf{edge}(a,b,1)$. Its transitions
	include
	\begin{equation}
		((a),\mathsf{edge}(a,b,0)),\;
		((b),\mathsf{edge}(a,b,1)).
	\end{equation}
	The root decoder returns the last coordinate. A single context observation,
	called $c_{\mathrm{tag}}$, has the same value
	$\mathsf{pairtag}(a,b)$ at these two states. Pair tags are distinct for
	distinct unordered pairs.
	
	For every $a\in S_v$, also introduce a root state $\mathsf{neutral}(a)$ and
	transition $((a),\mathsf{neutral}(a))$. Its decoded result is $0$, and its
	observation value is a distinct $\mathsf{neutraltag}(a)$. All neutral tags are
	distinct from all pair tags. There are no other root states or transitions.
	Give $c_{\mathrm{tag}}$ cost zero and select it. The context has at most
	$2\binom{|S_v|}{2}+|S_v|=|S_v|^2$ root states. Every boundary state has an
	extension through its neutral state, so the context is admissible.
	
	Two context extensions agree on $c_{\mathrm{tag}}$ and have different
	results exactly when they use the two endpoint states for one member of
	$\mathsf{ConfPairs}(K)$. Therefore, for every subtree selection $R$,
	\begin{equation}
		\label{eq:tagged-context-test}
		\mathsf{Suff}_{\mathfrak C[\mathfrak X]}(R\cup\{c_{\mathrm{tag}}\})
		\;\Longleftrightarrow\;
		\CompatRel_v(R)\subseteq K.
	\end{equation}
	Reflexivity and symmetry of the subtree relations justify expressing the
	condition using unordered off-diagonal pairs. If
	$\mathsf{ConfPairs}(K)=\varnothing$, the construction consists only of
	neutral states and the result is constant, as required.
	
	\paragraph{Boolean context observations.}
	A single many-valued observation is not necessary for the separation. There are $|S_v|+|\mathsf{ConfPairs}(K)|$ distinct tags, at most $|S_v|+\binom{|S_v|}{2}$. Encode these tags injectively as bit strings and replace $c_{\mathrm{tag}}$ by one Boolean observation for each bit. Selecting all at most $\lceil\log_2(|S_v|+\binom{|S_v|}{2})\rceil$ observations preserves equality of tags and therefore Equation~\eqref{eq:tagged-context-test}. They may all have zero cost; more generally, their fixed total cost contributes equally to both compared profiles. This preserves the necessity argument under Boolean context observations, but still concerns the declared unrestricted context class rather than a particular application interface.
	
	\begin{proof}[Proof of Theorem~\ref{thm:profile-removal}]
		Suppose Equation~\eqref{eq:profile-coverage} holds. Fix an admissible context
		and a context observation selection. Every feasible full-profile subtree
		selection induces some $K\in\mathsf{ReachRel}_v$. The condition supplies a
		retained $K'\subseteq K$ with $C_v(K')\leq C_v(K)$. Choose its minimizing
		witness. Monotonicity under context composition preserves sufficiency, and
		the additive total cost does not increase. The retained family is a
		restriction of the underlying choices, so the reverse inequality between
		optima is immediate. If the underlying problem is infeasible, its restriction
		is also infeasible. Hence all contextual optima, including $+\infty$, agree.
		
		Conversely, suppose Equation~\eqref{eq:profile-coverage} fails at
		$K\in\mathsf{ReachRel}_v$. Use the tagged context just constructed. A
		minimizing witness for $K$ is sufficient by
		Equation~\eqref{eq:tagged-context-test}, so the full-profile optimum is at
		most $C_v(K)$. Every feasible retained entry must be a subrelation of $K$.
		By failure of Equation~\eqref{eq:profile-coverage}, each such entry has cost
		strictly greater than $C_v(K)$. If there is none, the retained optimum is
		$+\infty$. Finiteness of the profile ensures a strict gap whenever a retained
		optimum exists. Thus this context has a different optimum, proving necessity.
	\end{proof}
	
	\begin{proof}[Proof of Corollary~\ref{cor:profile-frontier}]
		Starting from any reachable relation outside $\mathsf{FrontRel}_v$, replace
		it by a proper subrelation of no greater cost. Strict inclusion and finiteness
		ensure termination at a frontier relation. This proves
		Equation~\eqref{eq:profile-coverage} for $\mathsf{FrontRel}_v$.
		
		Now let a retained family preserve all contextual optima and let
		$K\in\mathsf{FrontRel}_v$. Theorem~\ref{thm:profile-removal} supplies a
		retained $K'\subseteq K$ with $C_v(K')\leq C_v(K)$. Frontier membership rules
		out proper inclusion, so $K'=K$. Every preserving family therefore contains
		the entire frontier, establishing both uniqueness and inclusion-minimality.
		
		For the algorithmic statement, the local observation scan is monotone under
		relation inclusion: taking the same subsequent observation decisions
		preserves inclusion, and their costs add equally. At an internal node,
		replace any discarded child entry by a retained subrelation of no greater
		cost. Monotonicity of the lift, followed by intersection with the same local
		equality relation, gives a parent candidate that is a subrelation of the
		underlying candidate and is no more expensive. Its witness is the union of
		the selected local and child witnesses, whose observation sets are disjoint.
		
		Inductively, the pruned candidate family covers every candidate obtainable
		from the full child profiles by such a replacement. Conversely, every
		pruned candidate is a genuine observation selection. In particular, if a
		full-profile entry is nondominated, its covering candidate must have the same
		relation and exact minimum cost; otherwise that entry would be dominated or
		its stated cost would not be minimal. Deleting dominated parent candidates
		therefore leaves exactly the true frontier and a minimizing witness for each
		retained relation. Applying the root sufficiency criterion proves the root
		optimality and reconstruction claims. No claim is made that costs of deleted
		relations remain available.
	\end{proof}
	
	\subsubsection{Cost profiles for restriction-and-decoder contexts}
	\label{app:cut-profiles}
	\begin{proposition}[Indispensable entries for unary cut tests]
		\label{prop:cut-profile}
		Consider the construction of Theorem~\ref{thm:interface-lower-bound} with $s\geq2$ and strictly positive observation costs. Restrict contexts to observation-free unary boundary restrictions with a deterministic Boolean decoder, including constant-result tests. The unique inclusion-minimal subfamily of its exact relation-indexed cost profile preserving every optimum in this class has
		\begin{equation}
			1+\frac{3^s-2^{s+1}+1}{2}
		\end{equation}
		entries. Distinct reachable relations nevertheless remain distinguishable by their sufficiency status in this context class.
	\end{proposition}
	
	\begin{proof}
		For disjoint nonempty boundary sets $A_0,A_1$, the forbidden unordered pairs are precisely $\{\{a,b\}:a\in A_0,b\in A_1\}$. In the all-relations construction, only the observation assigned to a pair deletes that pair. A sufficient selection must therefore contain exactly these observations or a superset. Strict positivity makes the set of these observations the unique optimum. Different nonempty complete bipartite pair sets induce different unique optimal selections and different boundary relations. Each corresponding entry is indispensable for its own test. Constant-result contexts have the unique empty optimum, supplying one further entry. Retaining these entries suffices, because every context in the specified class has one of these tests. The count of distinct nonempty tests is derived below. Finally, the class includes the single-pair tests with $A_0=\{a\}$ and $A_1=\{b\}$, which distinguish any two different boundary relations. Hence reducing the cost profile does not merge semantic classes.
	\end{proof}
	
	\paragraph{Counting distinct observation-free unary tests.}
	In an observation-free unary restriction-and-decoder context, each of the
	$s$ boundary states is either excluded, decoded as $0$, or decoded as $1$.
	A nonconstant decoder uses both labels. There are
	$3^s-2\cdot2^s+1$ such assignments: exclude those missing one of the labels,
	and add back the single assignment missing both. Swapping $0$ and $1$ leaves
	the forbidden pairs unchanged and has no fixed assignment in this family.
	Conversely, a nonempty complete bipartite conflict graph determines its two
	nonempty parts up to that swap, while all isolated vertices are excluded.
	The number of distinct sufficiency tests is therefore
	\begin{equation}
		\frac{3^s-2^{s+1}+1}{2}.
	\end{equation}
	This gives $6$ tests at $s=3$ and $25$ at $s=4$. The tagged construction above
	realizes all $2^{\binom{s}{2}}$ symmetric off-diagonal conflict relations,
	including the empty relation. It is a strictly richer context class, not a
	reinterpretation of observation-free unary contexts.

	\section{Representation-Dependent Complexity}
	\subsection{Proof of Arbitrary-Clutter Expressiveness}
	\label{app:complexity-proofs}
	
	\begin{theorem}[Arbitrary discernibility clutters]
		\label{thm:arbitrary-hypergraph}
		For every finite ground set $U$ and finite clutter $\mathcal H\subseteq2^U$, there is a one-node exact representation whose discernibility clutter is $\mathcal H$.
	\end{theorem}
	
	\begin{proof}[Proof of Theorem~\ref{thm:arbitrary-hypergraph}]
		First suppose $\mathcal H\neq\varnothing$ and $\varnothing\notin\mathcal H$. Let $T$ be a one-node tree with root $\rootof(T)$ and state space
		\begin{center}
			$S_{\rootof(T)}=\{\mathsf{row}_\star\}\cup\{\mathsf{row}_E:E\in\mathcal H\}.$
		\end{center}
		Because the root is also a leaf, define
		\begin{center}
			$\Gamma_{\rootof(T)}=\{(\langle\rangle,r_{\mathrm{tab}}):r_{\mathrm{tab}}\in S_{\rootof(T)}\},$
		\end{center}
		where $\langle\rangle$ is the empty child tuple. Set $\mathcal Z=S_{\rootof(T)}$, let $F_\delta(r_{\mathrm{tab}})=1$ for every $r_{\mathrm{tab}}\in\mathcal Z$, and let $h_{\rootof(T)}(r_{\mathrm{tab}})=r_{\mathrm{tab}}$. Thus $\Comp(\delta)=S_{\rootof(T)}$ and the state-map image is exactly the run set.
		
		Define
		\begin{center}
			$\rho(\mathsf{row}_\star)=1,\; \rho(\mathsf{row}_E)=0\text{ for every }E\in\mathcal H.$
		\end{center}
		For every $c\in U$, take $V_c=\Bool$, assign $\beta(c)=\rootof(T)$, and define
		\begin{center}
			$o_c(\mathsf{row}_\star)=0,\; o_c(\mathsf{row}_E)=\begin{cases}1,&c\in E,\\0,&c\notin E.\end{cases}$
		\end{center}
		The only opposite-result state pairs are $(\mathsf{row}_\star,\mathsf{row}_E)$ and $(\mathsf{row}_E,\mathsf{row}_\star)$, and their discernibility set is exactly $E$. Hence $\Disc_Q(\delta)=\mathcal H$. Since $\mathcal H$ is a clutter, $\DiscClutter(\delta)=\mathcal H$.
		
		If $\mathcal H=\varnothing$, use one root state, a constant result, and constant observation values. If $\varnothing\in\mathcal H$, the clutter property implies $\mathcal H=\{\varnothing\}$. Use two root states with opposite result values and identical values for every observation. Their opposite-result discernibility set is $\varnothing$.
	\end{proof}
	
	\subsection{Coordinate Observations on the Full Boolean Cube}
	\label{app:full-cube}
	
	Let $Q:\Bool^n\to\Bool$. A coordinate $i\in\{1,\ldots,n\}$ is essential when some assignment $x\in\Bool^n$ satisfies $Q(x)\neq Q(x^{\oplus i})$, where $x^{\oplus i}$ flips only coordinate $i$. Define
	\begin{equation}
		\Ess(Q)=\{i\in\{1,\ldots,n\}:\exists x\in\Bool^n,\ Q(x)\neq Q(x^{\oplus i})\}.
	\end{equation}
	
	\begin{proposition}
		A coordinate set $R$ is sufficient on the full Boolean cube if and only if $\Ess(Q)\subseteq R$. Consequently, the essential-variable set is the unique inclusion-minimal sufficient set. Given a circuit $Q$ and a binary-encoded nonnegative integer $\mathsf{CardBound}$, deciding whether a sufficient coordinate set of size at most $\mathsf{CardBound}$ exists is $\mathsf{coNP}$-complete.
	\end{proposition}
	
	\begin{proof}
		If an essential coordinate $i$ is absent from $R$, a witnessing pair $x,x^{\oplus i}$ agrees on $R$ and has opposite results. Conversely, two assignments agreeing on every essential coordinate can be connected by changing nonessential coordinates one at a time; no such change alters $Q$. This proves the characterization.
		
		If $\mathsf{CardBound}\geq n$, the answer is immediate. Assume henceforth that $0\leq\mathsf{CardBound}<n$. The decision problem asks whether $|\Ess(Q)|\leq\mathsf{CardBound}$. A no-instance has an NP certificate consisting of $\mathsf{CardBound}+1$ distinct essential coordinates and one witnessing assignment for each, so the problem is in $\mathsf{coNP}$. For hardness, reduce circuit unsatisfiability. Given $\varphi(x)$, set $Q(x,b)=b\land\varphi(x)$ and $\mathsf{CardBound}=0$. The empty set is sufficient exactly when $Q$ is constant, which holds exactly when $\varphi$ is unsatisfiable.
	\end{proof}
	
	\subsection{Explicit Circuits for the Succinct Hardness Reduction}
	\label{app:hardness}
	
	For a succinct instance, the valuation encoding has length $d$. A finite-valued observation circuit maps $\Bool^{d_{\mathrm{model}}}$ to $\Bool^{\ell_c}$, with its output width $\ell_c$ and ordered output gates specified in the input. Its equality test compares those strings bitwise. Compatibility and the Boolean result are circuits on the same primitive encoding; costs and the budget are binary-encoded nonnegative rationals. The compatible domain is nonempty as assumed in Section~\ref{sec:setting}.
	
	\paragraph{Proof of Theorem~\ref{thm:sigma-two}.}
	
	\begin{proof}
		For membership, encode a selected observation set by $\chi\in\Bool^{|U|}$, where $\chi_c=1$ exactly when $c$ is selected. The instance is positive exactly when
		\begin{equation}
			\begin{aligned}
				\exists\chi\in\Bool^{|U|}\;\biggl[&\sum_{c\in U}\chi_c\cdot w(c)\leq\mathsf{Budget}
				\land\forall z,z'\;\biggl(\bigl(F_\delta(z)\land F_\delta(z')\land Q(z)\neq Q(z')\bigr)\\
				&\Longrightarrow\bigvee_{c\in U}\bigl(\chi_c=1\land\Obs_c(z)\neq\Obs_c(z')\bigr)\biggr)\biggr].
			\end{aligned}
		\end{equation}
		For fixed $\chi,z,z'$, circuit evaluation, bitwise comparison of designated output strings, exact rational addition, and budget comparison take polynomial time. The displayed existential-universal formula places the problem in $\Sigma_2^{\mathsf P}$.

		For hardness, reduce from circuit-form $\mathsf{QSAT}_2$ \citep{stockmeyer1976polynomial}. Let its instance be
		\begin{center}
			$\exists x_1,\ldots,x_n\ \forall y_1,\ldots,y_m\ \varphi(x,y),$
		\end{center}
		where $\varphi$ is a Boolean circuit.
		If $n=0$, add one unused existential variable. The observation set is
		\begin{center}
			$U=\{t_1,f_1,\ldots,t_n,f_n\},$
		\end{center}
		all costs are one, and the cost bound is $\mathsf{Budget}=n$. For $a\in\Bool^n$, define the assignment encoding
		\begin{center}
			$R_a=\{t_i:a_i=1\}\cup\{f_i:a_i=0\}.$
		\end{center}
		Thus $R_a$ contains exactly one observation from every pair $\{t_i,f_i\}$.
		
		A model encoding contains a two-bit type tag, an index field of width $d_I=\lceil\log_2(n+1)\rceil$, an assignment field $a\in\Bool^n$, and a universal field $y\in\Bool^m$. Compatibility requires every field not used by the selected tag to be zero. Consequently, each semantic model below has a unique encoding.
		\begin{enumerate}[label=(\roman*),leftmargin=*]
			\item The reference model $z_\star$ uses the reference tag and has zero in the index, assignment, and universal fields. It is always compatible and has the all-zero observation vector.
			\item A forcing model $z_i^{\mathrm{force}}$ uses the forcing tag, has index $i$ with $1\leq i\leq n$, and has zero assignment and universal fields. Its only nonzero observations are $t_i$ and $f_i$.
			\item A falsifier model $z_{a,y}^{\mathrm{false}}$ uses the falsifier tag, has zero in the index field, and is compatible exactly when $\neg\varphi(a,y)$. Its observations are
			\begin{center}
				$\Obs_{t_i}(z_{a,y}^{\mathrm{false}})=1-a_i,\; \Obs_{f_i}(z_{a,y}^{\mathrm{false}})=a_i.$
			\end{center}
		\end{enumerate}
		The remaining tag, out-of-range forcing indices, and all noncanonical payloads are incompatible. Equality tests, multiplexers, zero tests, and one copy of the circuit for $\neg\varphi$ implement the compatibility and observation functions with polynomial size.
		
		The result is the NOR of all observation bits. Consequently,
		$Q(z_\star)=1$, while every forcing or falsifier model has result $0$.
		Any sufficient set must separate $z_\star$ from every forcing model.
		The forcing model for $i$ differs from $z_\star$ only on
		$\{t_i,f_i\}$, so a sufficient set must contain at least one observation
		from every such pair. Because all costs are one, every sufficient set of
		cost at most $n$ contains exactly one observation from each pair.
		It therefore has the form $R_x$ for a unique $x\in\Bool^n$.
		
		Fix a falsifier $z_{a,y}^{\mathrm{false}}$. Its zero-valued observations are exactly $R_a$. Since the reference vector is zero, $R_x$ agrees with the falsifier on all selected observations exactly when $R_x\subseteq R_a$. Both sets contain one element from each pair and have cardinality $n$, so this condition is equivalent to $R_x=R_a$, and hence to $x=a$. Therefore $R_x$ separates the reference from every compatible falsifier if and only if no $y$ satisfies $\neg\varphi(x,y)$, equivalently if and only if $\forall y\,\varphi(x,y)$. The equality and zero tests, one copy of the input circuit, and the displayed observation circuits have polynomial total size. The construction is nonempty, uses Boolean observations and unit costs, and has the declared NOR result. This completes the reduction and the theorem.
		
	\end{proof}
	
	\subsection{Explicit Selection and Compilation Barriers}
	\label{app:explicit-complexity}
	
	\begin{proof}[Proof of Theorem~\ref{thm:explicit-np}]
		Given the membership vector of $R\subseteq U$, compute each local equality relation and then the single relation $\CompatRel_v(R\cap U_v)$ at every node. This is not the cost-profile dynamic program: there is no enumeration of alternative selections or child-profile combinations. At $v$, enumerate at most $|\Gamma_v|^2$ transition pairs and test the pair of child states in each already computed child relation. Each transition explicitly lists all its children, so these tests, local observation comparisons, and the final decoder comparison require polynomial time in the explicit input length, even without an arity bound. The root relation criterion decides sufficiency. Binary-encoded rational costs have polynomial-bit sums and admit exact polynomial-time comparison with the budget. Thus the problem is in $\mathsf{NP}$. The nonempty-run condition and optional trimming can themselves be checked in polynomial time on the explicit tree.
		
		For hardness, take a finite simple graph $G_{\mathrm{vc}}=(V_{\mathrm{vc}},E_{\mathrm{vc}})$ and a vertex-cover budget $b_{\mathrm{vc}}$. Create an observation $c_x$ of unit cost for every $x\in V_{\mathrm{vc}}$. The tree has one node with states $s_{\mathrm{ref}}^{\mathrm{vc}}$ and $s_e^{\mathrm{vc}}$ for $e\in E_{\mathrm{vc}}$; every state is admitted. The decoder is $1$ on the reference and $0$ on every edge state. All observations are $0$ on the reference, and
		\begin{equation}
			o_{c_x}(s_e^{\mathrm{vc}})=\mathbf 1[x\in e].
		\end{equation}
		The only opposite-result pairs are the reference paired with an edge state. Their discernibility sets are exactly $\{c_x:x\in e\}$. Hence $R$ is sufficient exactly when the vertices whose observations are selected form a vertex cover, and its cost is the number of those vertices. The construction has polynomial size, a nonempty run set, Boolean observations, and one-node canonical semantics. NP-completeness of vertex cover completes the reduction \citep{karp1972reducibility}.
	\end{proof}
	
	\begin{proof}[Proof of Corollary~\ref{cor:general-compilation-barrier}]
		The hypothesized compiler followed by the verifier in Theorem~\ref{thm:explicit-np} places succinct budgeted selection in $\mathsf{NP}$. The compiler need not output the semantic state maps extensionally; it must output the finite tables and preserve every sufficient selection and its cost. Its correctness is part of the hypothesis, not an obligation for the nondeterministic verifier to establish. Theorem~\ref{thm:sigma-two} then gives $\Sigma_2^{\mathsf P}\subseteq\mathsf{NP}$; the reverse inclusion always holds. Under the stated arity and state bound, Corollary~\ref{cor:small-representation-barrier} instead gives deterministic polynomial-time optimization and the stronger collapse.
	\end{proof}
	
	\begin{corollary}[Barrier to uniformly small explicit exact representations]
		\label{cor:small-representation-barrier}
		Suppose a polynomial-time algorithm maps every succinct instance of length $N_{\mathrm{succ}}$ to a polynomial-length explicit exact representation of maximum arity two and maximum node-state cardinality $s=O(\sqrt{\log N_{\mathrm{succ}}})$, preserving the observation catalogue, costs, and sufficient selections. Then $\mathsf P=\Sigma_2^{\mathsf P}$.
	\end{corollary}
	
	\begin{proof}
		The state bound gives $\Omega_s=2^{\binom{s}{2}}=N_{\mathrm{succ}}^{O(1)}$. Since $\Bell(s)\leq\Omega_s$, every factor in Theorem~\ref{thm:fpt} is polynomial in the succinct input length when the arity is at most two and the explicit output length is polynomial. Thus the compiler followed by that algorithm decides succinct selection in polynomial time. Theorem~\ref{thm:sigma-two} gives the stated collapse.
	\end{proof}
	
	The unrestricted compilation statement has a weaker hypothesis and a weaker collapse than the small-state statement. Neither excludes compact representations for particular instances or families. The statements concern a uniform polynomial-time transformation; existence of a short representation without an efficient construction does not satisfy that hypothesis.
	
	\subsection{A Conditional Lower Bound for Boolean Constraint Encodings}
	\label{app:eth-proof}
	
	\paragraph{Complexity hypothesis and parameter.}
	The reduction below is unconditional. Item~(ii) of Theorem~\ref{thm:eth-treewidth} uses only the assumption $\mathsf{NP}\not\subseteq\bigcap_{\varepsilon>0}\mathsf{DTIME}(2^{n^{\varepsilon}})$. Item~(iii) uses the Satisfiability Hypothesis (SH): for every constant $\varepsilon>0$, CNF-SAT on inputs of length $L$ cannot be solved in $O(2^{L^{1-\varepsilon}})$ time, where $L$ counts variables, clauses and literal occurrences \citep{stearns1990power,mithardness2026sh}. The Exponential-Time Hypothesis \citep{impagliazzo2001ksat} is not used. The width parameter in Theorem~\ref{thm:eth-treewidth} is the width of the supplied primal-graph decomposition. The bound is uniform over its value and the complete target encoding length. A bound in terms of the minimum primal treewidth is ruled out as well, since that width is no greater than the supplied width in the reduction.
	
	\paragraph{Finite observation instance.}
	Let $\Phi_{\mathrm{sat}}$ be a $3$-CNF on variables $x_1,\ldots,x_{n_{\mathrm{sat}}}$ with clauses $A_1,\ldots,A_{m_{\mathrm{sat}}}$. Assume $n_{\mathrm{sat}}\geq1$. Repeated literals and duplicate clauses can be removed in polynomial time, tautological clauses discarded, and empty clauses decided immediately. The resulting number of distinct clauses is $O(n_{\mathrm{sat}}^3)$. The bounds below are stated in terms of $n_{\mathrm{sat}}+m_{\mathrm{sat}}$, so no sparsification is needed. A formula with no clauses is handled by the same construction.
	
	Use observations $c_{i,+}$ and $c_{i,-}$ for $1\leq i\leq n_{\mathrm{sat}}$, all of cost one, with budget $n_{\mathrm{sat}}$. Index the complete cases by
	\begin{equation}
		\mathcal R_{\mathrm{sat}}=\{0,1,\ldots,n_{\mathrm{sat}}+m_{\mathrm{sat}}\}.
	\end{equation}
	Case $0$ has result $1$ and every observation value $0$. Case $i$, for $1\leq i\leq n_{\mathrm{sat}}$, has result $0$ and precisely the two observation values $c_{i,+},c_{i,-}$ equal to $1$. Case $n_{\mathrm{sat}}+j$ has result $0$ and precisely the observation values corresponding to the literals in clause $A_j$ equal to $1$: positive $x_i$ corresponds to $c_{i,+}$ and negative $\neg x_i$ to $c_{i,-}$. These definitions permit two cases to have identical observation rows; complete cases are indexed valuations, not necessarily distinct rows of the outcome relation.
	
	\begin{lemma}[Satisfiability and budgeted selection]
		\label{lem:sat-selection}
		The finite instance just defined has a sufficient set of cost at most $n_{\mathrm{sat}}$ if and only if $\Phi_{\mathrm{sat}}$ is satisfiable.
	\end{lemma}
	
	\begin{proof}
		Every variable case has a result opposite to the reference case. Distinguishing them forces at least one observation from each pair $\{c_{i,+},c_{i,-}\}$. The unit costs and budget force exactly one from every pair and no further observation. Interpret the selected member as the truth value of $x_i$. A clause case is distinguished from the reference exactly when some observation corresponding to a literal of that clause is selected, equivalently when the interpreted assignment satisfies that clause. All nonreference cases have the same result, so no other pair creates a constraint. This proves both directions.
	\end{proof}
	
	\paragraph{Boolean encoding with unique auxiliaries.}
	Set $\ell_{\mathrm{idx}}=\lceil\log_2(n_{\mathrm{sat}}+m_{\mathrm{sat}}+1)\rceil$. The primitive tuple is $\boldsymbol\iota=(\iota_1,\ldots,\iota_{\ell_{\mathrm{idx}}})\in\Bool^{\ell_{\mathrm{idx}}}$, interpreted as an unsigned binary index. Let $\mathsf{eq}_r(\boldsymbol\iota)$ test equality to the fixed integer $r$ using a conjunction of its $\ell_{\mathrm{idx}}$ indexed literals. Define
	\begin{equation}
		\begin{aligned}
			F_{\mathrm{sat}}(\boldsymbol\iota)&=\bigvee_{r=0}^{n_{\mathrm{sat}}+m_{\mathrm{sat}}}\mathsf{eq}_r(\boldsymbol\iota),\\
			Q_{\mathrm{sat}}(\boldsymbol\iota)&=\mathsf{eq}_0(\boldsymbol\iota),\\
			\Obs_{c_{i,+}}^{\mathrm{sat}}(\boldsymbol\iota)&=\mathsf{eq}_i(\boldsymbol\iota)\lor\bigvee_{j:x_i\in A_j}\mathsf{eq}_{n_{\mathrm{sat}}+j}(\boldsymbol\iota),\\
			\Obs_{c_{i,-}}^{\mathrm{sat}}(\boldsymbol\iota)&=\mathsf{eq}_i(\boldsymbol\iota)\lor\bigvee_{j:\neg x_i\in A_j}\mathsf{eq}_{n_{\mathrm{sat}}+j}(\boldsymbol\iota).
		\end{aligned}
	\end{equation}
	An empty disjunction is false. Expand every occurrence of $\mathsf{eq}_r$ separately. Implement conjunctions and disjunctions by fan-in-two formula trees and negation by unary gates. Distinct formula occurrences have distinct auxiliary variables: no intermediate gates are shared, either within a formula or between formulas. Only the primitive index variables are shared. If an output is itself a primitive literal, use a fresh output variable and a unary or binary gate constraint for it.
	
	For each gate, place its explicit Boolean graph relation on the input and output variables; each scope has size at most three and each table has at most eight tuples. Force the compatibility output to $1$, designate the result output as $b_{\mathrm{res}}$, and the observation outputs as $y_c$. Every primitive assignment uniquely determines all gate outputs by evaluation of the acyclic formulas. Conversely, the functional gate constraints force precisely those outputs. The solutions therefore project bijectively onto the valid indices in $\mathcal R_{\mathrm{sat}}$, and recover the stated result and observation values. This is a constraint encoding in the exact sense of Definition~\ref{def:constraint-encoding}, with $\dmax=2$. The valid index $0$ guarantees nonemptiness independently of satisfiability of $\Phi_{\mathrm{sat}}$.
	
	There are $O(n_{\mathrm{sat}}+m_{\mathrm{sat}})$ equality-test occurrences across all these formulas: each variable contributes two forcing tests, each clause at most three literal occurrences, and the compatibility formula one test per valid index. Each equality test has $O(\ell_{\mathrm{idx}})$ gates. Hence the number of variables and constraints is $O((n_{\mathrm{sat}}+m_{\mathrm{sat}}+1)(\ell_{\mathrm{idx}}+1))$, and their binary encoding length is polynomial in the $3$-CNF length.
	
	\begin{lemma}[Logarithmic-width decomposition]
		\label{lem:indexed-width}
		The encoding admits a polynomial-size primal decomposition of width at most $\ell_{\mathrm{idx}}+2$, constructible in polynomial time.
	\end{lemma}
	
	\begin{proof}
		Let $X_{\mathrm{idx}}=\{\iota_1,\ldots,\iota_{\ell_{\mathrm{idx}}}\}$. For each gate constraint, form a bag containing $X_{\mathrm{idx}}$ and all variables in its scope. It has at most $\ell_{\mathrm{idx}}+3$ variables. Connect each gate bag to the bags of gates supplying its nonprimitive inputs, following the underlying formula tree. A nonprimitive gate output occurs in its defining gate bag and, unless it is a final output, in its unique consuming gate bag; these bags are adjacent. All occurrences of an index variable are in every bag, so they are connected. Attach the compatibility assertion as a unary-constraint bag containing $X_{\mathrm{idx}}$ and its output. Join each formula component at its root bag to a new central bag $X_{\mathrm{idx}}$. The resulting bag graph is a tree, every constraint scope is covered, and the connected-bag condition holds for each variable. Thus it is a valid primal decomposition with the claimed width and polynomial size. The central bag is a decomposition device, not a constraint on the primitive values.
	\end{proof}
	
	\begin{proof}[Proof of Theorem~\ref{thm:eth-treewidth}]
		The reduction is the construction above. Lemma~\ref{lem:sat-selection} gives the equivalence with satisfiability, the encoding has polynomial length, and Lemma~\ref{lem:indexed-width} supplies a decomposition of width $t_{\mathrm{dec}}\leq\ell_{\mathrm{idx}}+2=\lceil\log_2(n_{\mathrm{sat}}+m_{\mathrm{sat}}+1)\rceil+2$. The target constraints are explicit Boolean gate graphs of arity at most three, and all observation costs are one.
		
		\emph{Item (i).} Run the assumed algorithm on the constructed instance. Since $g$ is nondecreasing and $N_\Xi$ is polynomial in $n_{\mathrm{sat}}+m_{\mathrm{sat}}$, the running time is at most $2^{2^{g(\ell_{\mathrm{idx}}+2)}}\poly(n_{\mathrm{sat}}+m_{\mathrm{sat}})$.
		
		\emph{Item (ii).} Let $g(t)=o(t)$. Replacing $g$ by its running maximum keeps it $o(t)$ and makes it nondecreasing. Fix $\varepsilon>0$. For all sufficiently large instances, $g(\ell_{\mathrm{idx}}+2)\leq\varepsilon(\ell_{\mathrm{idx}}+2)\leq\varepsilon(\log_2(n_{\mathrm{sat}}+m_{\mathrm{sat}}+1)+3)$, so the time in item~(i) is $2^{O((n_{\mathrm{sat}}+m_{\mathrm{sat}})^{\varepsilon})}$. Since $\varepsilon$ is arbitrary, $3$-SAT on formulas of length $L$ is decidable in time $2^{L^{\varepsilon}}$ for every $\varepsilon>0$. Every language in $\mathsf{NP}$ reduces to $3$-SAT with polynomial blow-up, which gives the stated inclusion.
		
		\emph{Item (iii).} Let $\kappa<1$ and $g(t)=\kappa t$. Splitting long clauses with fresh variables converts a CNF formula of length $L$ in linear time into an equisatisfiable $3$-CNF with $n_{\mathrm{sat}}+m_{\mathrm{sat}}\leq2L$. By item~(i), its satisfiability is decided in time
		\begin{equation}
			2^{2^{\kappa(\log_2(2L+1)+3)}}\poly(L)=2^{O(L^{\kappa})},
		\end{equation}
		which is $O(2^{L^{1-\varepsilon}})$ for $\varepsilon=(1-\kappa)/2$ and contradicts SH.
		
		The same conclusions hold for an algorithm parameterized by the minimum primal treewidth, which is no larger than the supplied width.
	\end{proof}
	
	\paragraph{Level of tightness.}
	For a supplied Boolean decomposition, Corollary~\ref{cor:constraint-treewidth-fpt} gives the upper bound
	\begin{equation}
		2^{2^{2t_{\mathrm{dec}}+O(1)}}\poly(N_\Xi),
	\end{equation}
	and Theorem~\ref{thm:eth-treewidth}(iii) excludes $2^{2^{\kappa t_{\mathrm{dec}}}}\poly(N_\Xi)$ for every fixed $\kappa<1$ under SH. The two bounds have the same double-exponential form, and the coefficient of $t_{\mathrm{dec}}$ in the inner exponent of an optimal algorithm lies between $1$ and $2$. Under a hypothesis stated in the number of variables alone, such as the weak form of ETH that excludes $2^{n^{1-\varepsilon}}$-time algorithms for $3$-SAT, the elementary bound $m_{\mathrm{sat}}=O(n_{\mathrm{sat}}^3)$ gives the same conclusion for every fixed $\kappa<1/3$ without sparsification. The exact coefficient and the dependence on larger domain cardinalities remain open.
	For a one-node explicit representation, the local Bell-number bound already yields $2^{O(s\log(s+1))}\poly(N)$ rather than the general fixed-arity $2^{O(s^2)}$ estimate.
	
	The logarithmic-width construction concerns a single budgeted decision instance. Its hardness does not depend on retaining or materializing an unrestricted contextual profile. It complements the cost-preserving translation to abduction in Appendix~A.1 with a parameter-controlled reduction into observation selection.

	\section{Scope and Bounded Semantic Encodings}
	\subsection{Detailed Scope Conditions}
	\label{app:scope}
	
	\paragraph{Surjectivity onto the valid-run set.}
	Projection soundness alone can admit a tree run assembled from locally possible tuples that no compatible valuation realizes. Surjectivity excludes these spurious combinations and is used by the bottom-up recurrence for discernibility sets, the relation dynamic program, and the full-abstraction theorem for the sufficiency-status contextual criterion. For an independently proposed representation, the obligation is finite and decidable but may be expensive. For the representation constructed in Theorem~\ref{thm:constraint-tree-construction}, overlap consistency and the connected-bag condition establish surjectivity directly. Appendix~\ref{app:one-sided} states the guarantees available when only one inclusion between the semantic image and the admitted run set has been established.
	
	\paragraph{Representation construction and width.}
	Every finite instance has a one-node exact representation, and Appendix~E.1 shows that its state space may encode the complete outcome relation. Theorem~\ref{thm:constraint-tree-construction} systematically constructs an exact representation from a finite-domain constraint encoding and a supplied tree decomposition. It does not find a minimum-width decomposition, prove that a particular EVM encoding has small width, minimize state count across alternative representations, or guarantee that the resulting dynamic program is practical when either the width or the finite-domain cardinality is large. Appendix~C.5 remains the more general representation-level statement.
	
	\paragraph{Quotient and sufficiency-status contextual lower bound.}
	The quotient induced by the coarsest congruence family is canonical only among congruence quotients of the fixed representation. It need not minimize state count across alternative representations. Conversely, Theorem~\ref{thm:interface-lower-bound} applies to summary functions that must support unrestricted bottom-up reuse under every one-hole finite-state context for the sufficiency-status contextual criterion. Restricted contract families may realize fewer relations, and a monolithic solver need not materialize this interface.
	
	\paragraph{Domain cardinality and width.}
	The parameter $\dmax$ counts domain values, not encoding bits. A single $256$-bit word has $2^{256}$ values, and a machine-state variable containing an unrestricted storage map has a much larger carrier. Splitting carriers into Boolean coordinates changes the primal graph; the Boolean specialization is still doubly exponential in supplied width. Neither the relative encoding theorem nor the experiments establish a small width for a deployed contract. Shared inputs alone do not force width to grow with the execution horizon: before local operators are flattened, a single primitive-valuation variable can occur in every successive bag together with two adjacent machine-state variables, yielding a path decomposition of width two. This observation does not bound the width or domain size of a concrete flattened encoding.
	
	\paragraph{Observation locality.}
	Each candidate observation factors through one node state. A candidate depending on several subtrees may be assigned to an ancestor whose state records the required joint information, but this can increase the parameter $s$. The framework exposes that representational cost rather than assuming it away.
	
	\paragraph{EVM trust boundary.}
	The bounded correspondence theorem is relative to one supplied typed operational semantics over finite domains. A concrete use must identify the intended fork and justify that operational semantics against a trusted or mechanized semantics. The 40-byte witness fixes its initial stack, storage, calldata domain, static-call status, and sufficient-gas assumption. It is verified directly and does not execute the full translation, certificate, flattening, and tree-decomposition workflow. No deployed-contract width or acquisition-latency measurement is reported.
	
	\paragraph{Bounded deterministic setting.}
	A set sufficient for one transaction schedule, environment, and bound may fail for a longer trace or broader threat model. Nondeterministic result semantics, adaptive observation policies, probabilistic acquisition, and unbounded safety are outside the present claims. The complete discernibility clutter and the family of all inclusion-minimal sufficient sets can have exponential output even when one optimum is computable by the relation dynamic program.

	\subsubsection{Contextual scope and observation acquisition}
	\label{app:acquisition-discussion}
	
	The contextual-index construction and the reuse experiment address different claims. The exhaustive sweep checks the full selected-subset relation, while the cost-assignment study records the attainable table size of the same deliberately constructed model. The reuse studies measure closed-context queries after a fixed subtree has been processed, and the controlled comparison separates caching from the chosen recurrence. Neither shows that real contracts normally realize every relation, that the generic complexity bound is tight as a running-time lower bound, or that all contexts arising in EVM analysis require the unrestricted summary. In particular, the fixed-decoder optimum of the index construction is easy even though the reusable interface has many semantic classes.
	
	For a software-analysis application, observation selection must also be separated from data acquisition. The compatibility constraints, observation functions, and result semantics specify an offline selection problem without revealing the actual compatible case. A service might separately supply a transaction field, a storage value, or a bounded-trace measurement for that case. Such an application must specify which queries are independently available, what uncertainty remains before acquisition, and which costs are additive. Shared retrieval costs or a derived value that requires purchasing its inputs require a different catalogue or cost model. Our synthetic costs measure neither chain-query latency nor gas consumption. A deployed-contract study would additionally require reproducible code and state provenance, a concrete execution environment, and validated bounded encodings. The present results establish representation-level evidence and leave that end-to-end application unmeasured.
	
	\subsection{One-Sided Certificates for Tree-Structured Representations}
	\label{app:one-sided}
	
	Suppose the state maps, decoder, and observation factorizations are fixed. Define
	\begin{center}
		$\boldsymbol{h}(z)=(h_v(z))_{v\in\Nodes(T)},\; \mathsf{AdmittedRuns}=\Runs(T,\Gamma).$
	\end{center}
	Let $\operatorname{im}(\boldsymbol{h})$ be the image of compatible valuations. For a run family $\mathcal X$, define
	\begin{center}
		$\operatorname{OPT}(\mathcal X)=\min\{w(R):R\subseteq U,\ R\text{ separates every opposite-result pair in }\mathcal X\},$
	\end{center}
	with the convention that the minimum of an empty feasible family is $+\infty$.
	
	\begin{proposition}
		If $\operatorname{im}(\boldsymbol{h})\subseteq\mathsf{AdmittedRuns}$, every set sufficient for $\mathsf{AdmittedRuns}$ is sufficient for the compatible valuations and $\operatorname{OPT}(\operatorname{im}(\boldsymbol{h}))\leq\operatorname{OPT}(\mathsf{AdmittedRuns})$. If $\mathsf{AdmittedRuns}\subseteq\operatorname{im}(\boldsymbol{h})$, every set sufficient for the compatible valuations is sufficient for $\mathsf{AdmittedRuns}$ and $\operatorname{OPT}(\mathsf{AdmittedRuns})\leq\operatorname{OPT}(\operatorname{im}(\boldsymbol{h}))$. Equality of the two run families gives equality of the sufficient-set families and optimum values.
	\end{proposition}
	
	\begin{proof}
		Each inclusion is an inclusion between the corresponding families of opposite-result pairs. Separating the larger family separates the smaller one, and minimization over a stronger constraint family cannot produce a lower cost.
	\end{proof}
	
	\subsection{Detailed Certificate Queries}
	\label{app:certificate}
	
	\subsubsection{Bounded-encoding validation schema}
	\label{app:bounded-encoding-schema}
	The compositional results require exact finite functions for the bounded result and every candidate observation. We obtain them relative to a supplied typed operational semantics over finite domains, an explicitly declared trusted computing base, and accepted certificates for the finite-domain obligations. Let $\mathcal N$ index such semantics instances and fix $\nu\in\mathcal N$. Section~\ref{app:operational-definitions} specifies the source machine, successor, padded trace, and graph predicates.
	
	For a fixed execution bound $k$, write $\Trace_k$, $\mathsf{Graph}_Q$, and $\mathsf{Graph}_c$ for the accepted trace and graph predicates, and use the superscript $\mathrm{src}$ for their source-semantics counterparts. Appendix~\ref{app:validation-interfaces} states their definitions and the trusted-base requirements.

	\begin{theorem}[Relative correctness of bounded unrolling]
		\label{thm:bounded-correspondence}
		Suppose every required source-to-target translation judgment is accepted relative to $\TrustedBase_\nu$ and every initial-state and transition obligation in Section~\ref{sec:obligations} has an accepted certificate. Then every $z\in\Comp(\delta)$ determines exactly one target trace satisfying $\Trace_k$, exactly one result value satisfying $\mathsf{Graph}_Q$, and exactly one value satisfying $\mathsf{Graph}_c$ for every $c\in U$. The target trace agrees pointwise with $\boldsymbol{\varsigma}^{\mathrm{src}}(z)$, and the unique result and observation values are $Q_\nu^{\mathrm{src}}(z)$ and $\Obs_{\nu,c}^{\mathrm{src}}(z)$.
	\end{theorem}
	
	The proof is in Section~\ref{subsec:bounded-correspondence}; Section~\ref{sec:obligations} lists the quantified obligations. The guarantee is relative to the supplied semantics and trusted computing base; refinement to a particular EVM fork remains a separate obligation.

	\begin{proposition}[Constraint encoding from the validated bounded unrolling]
		\label{prop:constraint-network-form}
		Under the assumptions of Theorem~\ref{thm:bounded-correspondence}, with $Q$ and $(\Obs_c)_{c\in U}$ instantiated by $Q_\nu^{\mathrm{src}}$ and $(\Obs_{\nu,c}^{\mathrm{src}})_{c\in U}$, definitional flattening of the accepted target encoding constructs a constraint encoding $\Xi_k$. Every auxiliary operator constraint is the graph of its declared target operator. This graph is represented either explicitly or by using the declared polynomial-time evaluator and comparing its encoded output with the proposed output coordinate.
	\end{proposition}
	
	The proof is given in Section~\ref{app:flattening-proof}.
	In this appendix, instantiate $Q(z)=Q_\nu^{\mathrm{src}}(z)$ and $\Obs_c(z)=\Obs_{\nu,c}^{\mathrm{src}}(z)$. A complete validation record identifies the supplied semantics and trusted computing base, contains all accepted translation derivations, a compatible-valuation witness, and an accepted certificate for every obligation. Independently proposed tree representations also require the exactness obligations in Section~\ref{app:representation-obligations}.

	\subsubsection{Validation interfaces and bounded graph predicates}
	\label{app:validation-interfaces}
	
	\begin{definition}[Declared trusted computing base]
		\label{def:trusted-computing-base}
		A declared trusted computing base $\TrustedBase_\nu$ relates the supplied source operational semantics to the target semantics used to validate source-to-target translations and to construct the finite-domain constraint encoding. The source semantics provides the values and operators of the bounded machine semantics, and the target semantics provides the finite encoded counterparts used by the validator. A sort is a declared type for expressions, and its source and target carriers are the finite sets interpreting that sort in the source and target semantics, respectively.
		For each sort $\tau$, the trusted computing base fixes the corresponding finite carriers and their encoding; definitional flattening introduces auxiliary finite-domain variables for nested target subterms together with local constraints defining their values. The trusted computing base supplies:
		\begin{enumerate}[label=(\roman*),leftmargin=*]
			\item for every source sort $\tau$, finite source and target carriers with a fixed bijection $\operatorname{enc}_\tau$, and for every finite carrier used by the constraint encoding, a fixed indexing, binary labels, and decidable equality;
			\item compositional source and target expression semantics such that, for every source operator $\mathsf{op}:\tau_1\times\cdots\times\tau_m\to\tau$, there is a type-preserving target operator $\widehat{\mathsf{op}}$ satisfying
			\begin{center}
				$\operatorname{enc}_\tau(\llbracket\mathsf{op}\rrbracket_{\mathrm{src}}(a_1,\ldots,a_m))
				=
				\llbracket\widehat{\mathsf{op}}\rrbracket_{\mathrm{tgt}}
				(\operatorname{enc}_{\tau_1}(a_1),\ldots,\operatorname{enc}_{\tau_m}(a_m));$
			\end{center}
			\item for every target operator or predicate used in definitional flattening, either its explicit finite graph or a uniform deterministic evaluator whose running time is polynomial in the combined binary encoding length of its description and indexed arguments;
			\item deterministic checker interfaces $\CheckValid(\phi,\zeta)$ and $\CheckUnsat(\phi,\zeta)$, where $\phi$ is a target-language formula and $\zeta$ is a certificate supplied to the checker. Each interface returns a value in $\Bool$; acceptance by $\CheckValid$ soundly certifies that $\phi$ is valid in the target semantics, and acceptance by $\CheckUnsat$ soundly certifies that $\phi$ is unsatisfiable in the target semantics.
		\end{enumerate}
		These components constitute $\TrustedBase_\nu$. Source values are identified below with their target encodings.
	\end{definition}
	Let $\Delta$ be a finite typing context assigning a declared sort to every free variable. A syntactic validator checks judgments $\Delta\vdash e\rightsquigarrow\phi:\tau$ by verifying variables, constants, the declared operator mapping, the operand structure of the acyclic expression graph, and child types.
	
	\begin{lemma}[Local translation correctness relative to the trusted computing base]
		\label{lem:local-translation}
		If $\Delta\vdash e\rightsquigarrow\phi:\tau$ is accepted relative to $\TrustedBase_\nu$, then under every well-typed valuation of $\Delta$, the target value of $\phi$ is the canonical encoding of the source value of $e$.
	\end{lemma}
	
	The proof of Lemma~\ref{lem:local-translation} is given in Section~\ref{subsec:local-translation}. The operational definitions below specify the successor, padded trace, result, and observation functions used in the bounded correspondence theorem.
	
	\subsubsection{Operational definitions used by the validation theorem}\label{app:operational-definitions}
	
	Write
	\begin{equation}
		\begin{aligned}
			\OpSem_\nu=\bigl(&\mathcal Z_\nu,\mathcal M_\nu,
			\Init_\nu^{\mathrm{src}},\Valid_\nu^{\mathrm{src}},
			\Halt^{\mathrm{src}},\Bad^{\mathrm{src}},\Rules_\nu,\\
			&\{g_\xi^{\mathrm{src}},\mathsf{upd}_\xi^{\mathrm{src}}\}_{\xi\in\Rules_\nu}\bigr).
		\end{aligned}
	\end{equation}After fixing $\nu$, we suppress the subscript $\nu$ on the source and target halting predicates, bad-state predicates, rule guards, rule updates, bounded trace predicate, result and observation graph predicates, and translated observation terms. Their dependence on the fixed pair $(\OpSem_\nu,\TrustedBase_\nu)$ is implicit unless another semantics instance is explicitly introduced.
	
	Here $\mathcal Z_\nu$ and $\mathcal M_\nu$ are the finite valuation and machine-state carriers, $\Rules_\nu$ is a finite rule set, and
	\begin{equation}
		\begin{aligned}
			\Init_\nu^{\mathrm{src}},\Valid_\nu^{\mathrm{src}}&:\mathcal Z_\nu\times\mathcal M_\nu\to\Bool,\\
			\Halt^{\mathrm{src}},\Bad^{\mathrm{src}}&:\mathcal M_\nu\to\Bool,\\
			g_\xi^{\mathrm{src}}&:\mathcal Z_\nu\times\mathcal M_\nu\to\Bool,\\
			\mathsf{upd}_\xi^{\mathrm{src}}&:\mathcal Z_\nu\times\mathcal M_\nu\to\mathcal M_\nu
			\text{ for every }\xi\in\Rules_\nu.
		\end{aligned}
	\end{equation}
	The source nonhalting step relation is
	\begin{equation}
		\Step_\nu^{\mathrm{src}}(z,\varsigma,\varsigma')
		\Longleftrightarrow
		\neg\Halt^{\mathrm{src}}(\varsigma)\land
		\bigvee_{\xi\in\Rules_\nu}
		\left[g_\xi^{\mathrm{src}}(z,\varsigma)\land \varsigma'=\mathsf{upd}_\xi^{\mathrm{src}}(z,\varsigma)\right].
	\end{equation}
	The finite obligations below make this relation total and functional on compatible valid nonhalting states. Fix a source compatibility predicate
	$F_\delta^{\mathrm{src}}:\mathcal Z_\nu\to\Bool.$
	In this section, the general valuation domain $\mathcal Z$ from Section~\ref{sec:setting} is instantiated by $\mathcal Z_\nu$, and the compatibility function $F_\delta$ is the validated target translation of $F_\delta^{\mathrm{src}}$. Hence, under the canonical encoding convention,
	$\Comp(\delta)=\{z\in\mathcal Z_\nu:F_\delta^{\mathrm{src}}(z)=1\}=\{z\in\mathcal Z_\nu:F_\delta(z)=1\}.$
	
	The validated target translations of the source compatibility predicate, initial-state relation, validity predicate, halting predicate, bad-state predicate, rule guards, and rule updates are denoted by $F_\delta$, $\Init_\nu$, $\Valid_\nu$, $\Halt$, $\Bad$, $G_\xi$, and $\mathsf{upd}_\xi^{\mathrm{tgt}}$. For every target sort $\tau$, let the if-then-else operator $\ITE:\Bool\times\tau\times\tau\to\tau$ denote conditional choice, with $\ITE(1,a,b)=a$ and $\ITE(0,a,b)=b$ for all $a,b$ in the target carrier of $\tau$. Fix an order $\xi_1,\ldots,\xi_m$ of $\Rules_\nu$, set $\Theta_{m+1}(Z,\varsigma)=\varsigma$, and define
	\begin{equation}
		\begin{aligned}
			\Theta_j(Z,\varsigma)&=\ITE\bigl(G_{\xi_j}(Z,\varsigma),\mathsf{upd}_{\xi_j}^{\mathrm{tgt}}(Z,\varsigma),\Theta_{j+1}(Z,\varsigma)\bigr),\\
			\Next_\nu(Z,\varsigma)&=\ITE\bigl(\Halt(\varsigma),\varsigma,\Theta_1(Z,\varsigma)\bigr).
		\end{aligned}
	\end{equation}
	The finite obligations require initial totality, functionality, and validity; rule coverage on compatible valid nonhalting states; successor validity on compatible valid nonhalting states; and agreement of all simultaneously enabled updates on compatible valid nonhalting states. Section~\ref{sec:obligations} states the corresponding validity and unsatisfiability queries with all rule quantifiers explicit.
	
	Fix an integer $k\geq0$. For $z\in\Comp(\delta)$, define the bounded source trace
	\begin{equation}
		\boldsymbol{\varsigma}^{\mathrm{src}}(z)=\left(\varsigma_0^{\mathrm{src}}(z),\ldots,\varsigma_k^{\mathrm{src}}(z)\right)
	\end{equation}
	by requiring $\Init_\nu^{\mathrm{src}}(z,\varsigma_0^{\mathrm{src}}(z))$ and, for every $t\in\{0,\ldots,k-1\}$,
	\begin{equation}
		\begin{aligned}
			\Halt^{\mathrm{src}}(\varsigma_t^{\mathrm{src}}(z))
			&\Longrightarrow \varsigma_{t+1}^{\mathrm{src}}(z)=\varsigma_t^{\mathrm{src}}(z),\\
			\neg\Halt^{\mathrm{src}}(\varsigma_t^{\mathrm{src}}(z))
			&\Longrightarrow \Step_\nu^{\mathrm{src}}\!\left(z,\varsigma_t^{\mathrm{src}}(z),\varsigma_{t+1}^{\mathrm{src}}(z)\right).
		\end{aligned}
	\end{equation}
	The accepted obligations establish existence and uniqueness of this sequence. Equivalently, a terminating source execution is padded to length $k$ by repeating its terminal state after the first halting position. For every $c\in U$, let
	\begin{equation}
		a_c^{\mathrm{src}}:\mathcal Z_\nu\times\mathcal M_\nu^{k+1}\to V_c
	\end{equation}
	denote the supplied bounded source observation expression. Define
	\begin{equation}
		\begin{aligned}
			Q_\nu^{\mathrm{src}}(z)&=\bigvee_{t=0}^{k}\Bad^{\mathrm{src}}(\varsigma_t^{\mathrm{src}}(z)),\\
			\Obs_{\nu,c}^{\mathrm{src}}(z)&=a_c^{\mathrm{src}}(z,\boldsymbol{\varsigma}^{\mathrm{src}}(z))\text{ for every }c\in U.
		\end{aligned}
	\end{equation}
	
	Let $Z\in\mathcal Z_\nu$ and $\boldsymbol{\varsigma}=(\varsigma_0,\ldots,\varsigma_k)\in\mathcal M_\nu^{k+1}$. Define
	\begin{equation}
		\Trace_k(Z,\boldsymbol{\varsigma})=F_\delta(Z)\land\Init_\nu(Z,\varsigma_0)\land\bigwedge_{t=0}^{k-1}\bigl[\varsigma_{t+1}=\Next_\nu(Z,\varsigma_t)\bigr].
	\end{equation}
	For each candidate observation $c\in U$, the validator certifies a finite-valued target term
	\begin{equation}
		\mathsf{ObsTerm}_c:\mathcal Z_\nu\times\mathcal M_\nu^{k+1}\to V_c
	\end{equation}
	corresponding to $a_c^{\mathrm{src}}$ on the padded trace. The result and observation graph predicates have types
	\begin{equation}
		\begin{aligned}
			\mathsf{Graph}_Q&:\mathcal Z_\nu\times\Bool\to\Bool,\\
			\mathsf{Graph}_c&:\mathcal Z_\nu\times V_c\to\Bool
		\end{aligned}
	\end{equation}
	For $b\in\Bool$ and $y\in V_c$, define
	\begin{equation}
		\begin{aligned}
			\mathsf{Graph}_Q(Z,b)&=\exists\boldsymbol{\varsigma}\left[\Trace_k(Z,\boldsymbol{\varsigma})\land\left((b=1)\Longleftrightarrow\bigvee_{t=0}^{k}\Bad(\varsigma_t)\right)\right],\\
			\mathsf{Graph}_c(Z,y)&=\exists\boldsymbol{\varsigma}\left[\Trace_k(Z,\boldsymbol{\varsigma})\land y=\mathsf{ObsTerm}_c(Z,\boldsymbol{\varsigma})\right].
		\end{aligned}
	\end{equation}
	
	\subsubsection{Trusted computing base and translation judgments} \label{subsec:local-translation}
	
	Recall that $\Delta$ is a finite typing context assigning a declared sort to every free variable. For a variable $x$, the validator accepts
	\begin{equation}
		\Delta\vdash x\rightsquigarrow x:\tau
	\end{equation}
	only when $\Delta(x)=\tau$. A source constant is accepted only with its declared exact target encoding. For a source operator $\mathsf{op}:\tau_1\times\cdots\times\tau_m\to\tau$, the validator accepts
	\begin{equation}
		\Delta\vdash \mathsf{op}(e_1,\ldots,e_m)\rightsquigarrow\widehat{\mathsf{op}}(\phi_1,\ldots,\phi_m):\tau
	\end{equation}
	only after accepting $\Delta\vdash e_i\rightsquigarrow\phi_i:\tau_i$ for every $i$. The validator checks that the target term has the structure prescribed by the translation rules, that each operator is the corresponding entry in $\TrustedBase_\nu$, and that all subterms have the required sorts. The extensional source-target correctness of each operator entry is supplied by Definition~\ref{def:trusted-computing-base}, not inferred from syntactic identity. Array select, store, tuple construction, projection, conditional choice, and extensional equality are handled only when their source and target interpretations occur in the trusted operator mapping.
	
	\begin{proof}[Proof of Lemma~\ref{lem:local-translation}]
		Fix an accepted judgment $\Delta\vdash e\rightsquigarrow\phi:\tau$ and a well-typed source valuation $\eta$ of $\Delta$. Let $\widehat\eta$ be the target valuation defined by
		\begin{equation}
			\widehat\eta(x)=\operatorname{enc}_{\Delta(x)}(\eta(x))
		\end{equation}
		for every variable $x$ declared by $\Delta$. We prove
		\begin{equation}
			\llbracket\phi\rrbracket_{\mathrm{tgt}}(\widehat\eta)
			=
			\operatorname{enc}_{\tau}(\llbracket e\rrbracket_{\mathrm{src}}(\eta))
		\end{equation}
		by structural induction on the accepted translation derivation.
		
		If the final rule translates a variable $x$, then $\phi=x$ and $\Delta(x)=\tau$. Therefore
		\begin{equation}
			\llbracket x\rrbracket_{\mathrm{tgt}}(\widehat\eta)
			=
			\widehat\eta(x)
			=
			\operatorname{enc}_{\tau}(\eta(x))
			=
			\operatorname{enc}_{\tau}(\llbracket x\rrbracket_{\mathrm{src}}(\eta)).
		\end{equation}
		If the final rule is the constant rule, the validator accepts only the declared exact target encoding of that source constant, so the required equality follows directly from item~\textup{(i)} of Definition~\ref{def:trusted-computing-base}.
		
		Suppose the final rule translates $\mathsf{op}(e_1,\ldots,e_m)$ to $\widehat{\mathsf{op}}(\phi_1,\ldots,\phi_m)$, where $\mathsf{op}:\tau_1\times\cdots\times\tau_m\to\tau$. The premises of the accepted derivation give accepted translations of all children. The induction hypothesis gives, for every $i\in\{1,\ldots,m\}$,
		\begin{equation}
			\llbracket\phi_i\rrbracket_{\mathrm{tgt}}(\widehat\eta)
			=
			\operatorname{enc}_{\tau_i}(\llbracket e_i\rrbracket_{\mathrm{src}}(\eta)).
		\end{equation}
		Compositionality of the target semantics and the extensional correctness equality in item~\textup{(ii)} of Definition~\ref{def:trusted-computing-base} then yield
		\begin{equation}
			\begin{aligned}
				&\llbracket\widehat{\mathsf{op}}(\phi_1,\ldots,\phi_m)\rrbracket_{\mathrm{tgt}}(\widehat\eta)\\
				&=\llbracket\widehat{\mathsf{op}}\rrbracket_{\mathrm{tgt}}
				\bigl(\llbracket\phi_1\rrbracket_{\mathrm{tgt}}(\widehat\eta),\ldots,
				\llbracket\phi_m\rrbracket_{\mathrm{tgt}}(\widehat\eta)\bigr)\\
				&=\operatorname{enc}_{\tau}
				\bigl(\llbracket\mathsf{op}\rrbracket_{\mathrm{src}}
				(\llbracket e_1\rrbracket_{\mathrm{src}}(\eta),\ldots,
				\llbracket e_m\rrbracket_{\mathrm{src}}(\eta))\bigr)\\
				&=\operatorname{enc}_{\tau}
				\bigl(\llbracket\mathsf{op}(e_1,\ldots,e_m)\rrbracket_{\mathrm{src}}(\eta)\bigr).
			\end{aligned}
		\end{equation}
		These are all possible final rules of an accepted derivation. Array selection, array update, tuple construction, projection, conditional choice, and extensional equality are instances of the operator case because the validator accepts them only through the declared trusted operator mapping.
	\end{proof}
	
	The relative validation record contains the following accepted derivations for the supplied semantics $\OpSem_\nu$:
	\begin{center}
		$\begin{aligned}
			\Delta_Z
			&\vdash
			F_\delta^{\mathrm{src}}(Z)
			\rightsquigarrow
			F_\delta(Z):\Bool,\\
			\Delta_{Z,\varsigma}
			&\vdash
			\Init_\nu^{\mathrm{src}}(Z,\varsigma)
			\rightsquigarrow
			\Init_\nu(Z,\varsigma):\Bool,\\
			\Delta_{Z,\varsigma}
			&\vdash
			\Valid_\nu^{\mathrm{src}}(Z,\varsigma)
			\rightsquigarrow
			\Valid_\nu(Z,\varsigma):\Bool,\\
			\Delta_{\varsigma}
			&\vdash
			\Halt^{\mathrm{src}}(\varsigma)
			\rightsquigarrow
			\Halt(\varsigma):\Bool,\\
			\Delta_{\varsigma}
			&\vdash
			\Bad^{\mathrm{src}}(\varsigma)
			\rightsquigarrow
			\Bad(\varsigma):\Bool,\\
			\Delta_{Z,\varsigma}
			&\vdash
			g_\xi^{\mathrm{src}}(Z,\varsigma)
			\rightsquigarrow
			G_\xi(Z,\varsigma):\Bool,\\
			\Delta_{Z,\varsigma}
			&\vdash
			\mathsf{upd}_\xi^{\mathrm{src}}(Z,\varsigma)
			\rightsquigarrow
			\mathsf{upd}_\xi^{\mathrm{tgt}}(Z,\varsigma):\mathcal M_\nu
			\text{ for every }\xi\in\Rules_\nu,\\
			\Delta_{Z,\boldsymbol{\varsigma}}
			&\vdash
			a_c^{\mathrm{src}}(Z,\boldsymbol{\varsigma})
			\rightsquigarrow
			\mathsf{ObsTerm}_c(Z,\boldsymbol{\varsigma}):V_c
			\text{ for every }c\in U.
		\end{aligned}$
	\end{center}
	Each derivation is checked relative to the declared trusted computing base. Each validity query below is accompanied by a certificate $\zeta$ satisfying $\CheckValid(\phi,\zeta)=1$, and each unsatisfiability query is accompanied by a certificate $\zeta$ satisfying $\CheckUnsat(\phi,\zeta)=1$.
	
	\subsubsection{Proof of relative bounded correspondence} \label{subsec:bounded-correspondence}
	
	\begin{proof}[Proof of Theorem~\ref{thm:bounded-correspondence}]
		Fix $z\in\Comp(\delta)$. Initial totality and functionality discussed in Appendix~\ref{sec:obligations} give a unique target initial state for every compatible valuation. Lemma~\ref{lem:local-translation} identifies this state with the canonical encoding of the unique source initial state. Moreover, initial validity gives $\Valid_\nu(z,\varsigma_0)$. Thus, at time $0$, the target state is the encoding of the source state and is target-valid.
		
		Assume inductively that, for some $t<k$, the target state $\varsigma_t$ is the encoding of $\varsigma_t^{\mathrm{src}}(z)$ and satisfies $\Valid_\nu(z,\varsigma_t)$. If $\varsigma_t$ is nonhalting, the rule-coverage obligation in Equation~\eqref{eq:rule-coverage-obligation} gives at least one rule $\xi\in\Rules_\nu$ with $G_\xi(z,\varsigma_t)=1$. By Lemma~\ref{lem:local-translation}, the enabled target guards coincide with the enabled source guards. The deterministic-agreement obligation in Equation~\eqref{eq:deterministic-agreement-obligation} makes the target updates of all enabled rules equal, and applying Lemma~\ref{lem:local-translation} to the accepted update translations identifies this common value with the canonical encoding of the source successor. The ordered conditional defining $\Next_\nu$ therefore selects the encoding of the source successor independently of the rule order. Hence $\varsigma_{t+1}=\Next_\nu(z,\varsigma_t)$ is the encoding of $\varsigma_{t+1}^{\mathrm{src}}(z)$, and successor validity gives $\Valid_\nu(z,\varsigma_{t+1})$. 
		
		If $\varsigma_t$ is halted, the outer conditional defining $\Next_\nu$ gives $\varsigma_{t+1}=\varsigma_t$. The source trace uses the same terminal-state repetition convention, so $\varsigma_{t+1}^{\mathrm{src}}(z)=\varsigma_t^{\mathrm{src}}(z)$, and the source-target correspondence is preserved. Induction on $t$ therefore gives a target trace satisfying $\Trace_k$ whose state at every position is the encoding of the corresponding state of the padded bounded source trace. Initial functionality and the functional definition of $\Next_\nu$ make this target trace unique.
		
		Finally, the accepted translations of the bad-state predicate and the bounded observation expressions identify their target values with the corresponding source values along this trace. Therefore, for every $b\in\Bool$, $\mathsf{Graph}_Q(z,b)$ holds exactly when $b=Q_\nu^{\mathrm{src}}(z)$; and for every $c\in U$ and $y\in V_c$, $\mathsf{Graph}_c(z,y)$ holds exactly when $y=\Obs_{\nu,c}^{\mathrm{src}}(z)$. This proves existence, uniqueness, and the claimed relative correspondence.
	\end{proof}
	
	\subsubsection{Proof of the finite-domain constraint-network construction}\label{app:flattening-proof}
	
	\paragraph{Expression representation and construction size.}
	The accepted, explicitly unrolled expressions are represented by a typed directed acyclic graph. A node identifies a variable, constant, or operator occurrence together with its trace operands; shared subexpressions with identical operands may share a node. Distinct time instances with different trace operands do not. In the proof below, a term occurrence means such a graph node, not a copy obtained by unfolding every path through the graph. Let $g_{\mathrm{expr}}$ and $e_{\mathrm{expr}}$ be its node and operand-edge counts, and let $|Z|$ denote the number of primitive fields. Flattening introduces one auxiliary per graph node and one defining constraint per auxiliary, together with the primitive, trace, result, and observation variables and the displayed top-level equalities. Thus the variable and constraint counts are $O(g_{\mathrm{expr}}+|Z|+k+|U|)$, and the total number of operand references is $O(e_{\mathrm{expr}}+|Z|+k+|U|)$. Encoded domains, constants, and operator descriptions are included in the input size. Referencing the supplied operator evaluators, or the explicit graph tables already supplied, gives polynomial total construction size and time in this unrolled input. Constructing unsupplied extensional operator tables is not part of that claim. The bound is in the explicitly unrolled graph, not in the binary length of the execution horizon. An expression already supplied as a tree is the special case without shared nodes.

	\begin{proof}[Proof of Proposition~\ref{prop:constraint-network-form}]
		Let $\mathcal E_k$ collect typed target-term occurrences in $F_\delta(Z)$, $\Init_\nu(Z,\varsigma_0)$, $\Next_\nu(Z,\allowbreak\varsigma_t)$ for $t\in\{0,\ldots,k-1\}$, $\Bad(\varsigma_t)$ for $t\in\{0,\ldots,k\}$, and $\mathsf{ObsTerm}_c(Z,\allowbreak\boldsymbol{\varsigma})$ for $c\in U$. Include all occurrences in the Boolean result term
		\begin{center}
			$q_k(\boldsymbol{\varsigma})=\bigvee_{t=0}^{k}\Bad(\varsigma_t).$
		\end{center}
		The variables of $\Xi_k$ are the primitive coordinates $Z$, the trace variables $\varsigma_0,\ldots,\varsigma_k$, the result variable $b_{\mathrm{res}}$, the observation variables $(y_c)_{c\in U}$, and one auxiliary variable $x_e$ in the finite target carrier of every occurrence $e\in\mathcal E_k$.
		
		For a variable occurrence $e$ denoting a primitive or trace variable $x$, add the equality constraint $x_e=x$. For a constant occurrence $e$ of sort $\tau$, add the unary constraint fixing $x_e$ to its declared canonical target encoding. For every operator occurrence
		\begin{center}
			$e=\widehat{\mathsf{op}}(e_1,\ldots,e_m)$
		\end{center}
		add the graph constraint
		\begin{center}
			$(x_{e_1},\ldots,x_{e_m},x_e)\in\mathsf{Graph}(\widehat{\mathsf{op}}).$
		\end{center}
		The graph is supplied in one of the two forms permitted by item~\textup{(iii)} of Definition~\ref{def:trusted-computing-base}. Add the top-level constraints
		\begin{center}
			$\begin{aligned}
				x_{F_\delta(Z)}&=1,\\
				x_{\Init_\nu(Z,\varsigma_0)}&=1,\\
				\varsigma_{t+1}&=x_{\Next_\nu(Z,\varsigma_t)}
				\text{ for every }t\in\{0,\ldots,k-1\},\\
				b_{\mathrm{res}}&=x_{q_k(\boldsymbol{\varsigma})},\\
				y_c&=x_{\mathsf{ObsTerm}_c(Z,\boldsymbol{\varsigma})}
				\text{ for every }c\in U.
			\end{aligned}$
		\end{center}
		Set $Z_{\Xi_k}=Z$. All domains are nonempty finite canonically indexed carriers. Every constraint is an equality, a unary constant constraint, or a declared operator graph with the required membership procedure. Hence $\Xi_k$ is a finite-domain constraint network in the sense of Definition~\ref{def:constraint-network}.
		
		We first establish the flattening invariant. For any assignment satisfying all variable, constant, and operator-graph constraints, induction in a topological order of the expression graph gives
		\begin{center}
			$\alpha(x_e)=\llbracket e\rrbracket_{\mathrm{tgt}}(\alpha)$
		\end{center}
		for every occurrence $e\in\mathcal E_k$, where the right-hand side uses the primitive and trace values assigned by $\alpha$. The variable and constant cases follow from their equality constraints. In the operator case, the induction hypothesis fixes every argument coordinate and functionality of the declared target operator fixes the output coordinate. Consequently, once the primitive and trace variables are fixed, all auxiliary variables have exactly one possible assignment.
		
		Fix $z\in\Comp(\delta)$. Theorem~\ref{thm:bounded-correspondence} supplies a unique target trace $\boldsymbol{\varsigma}(z)$ satisfying $\Trace_k(z,\boldsymbol{\varsigma}(z))$. Assign every auxiliary variable the target value of its occurrence on this trace, set
		\begin{center}
			$\begin{aligned}
				b_{\mathrm{res}}&=\bigvee_{t=0}^{k}\Bad(\varsigma_t(z)),\\
				y_c&=\mathsf{ObsTerm}_c(z,\boldsymbol{\varsigma}(z))
				\text{ for every }c\in U,
			\end{aligned}$
		\end{center}
		and use the coordinates of $z$ for $Z$. The flattening invariant and $\Trace_k$ show that all constraints are satisfied, so every compatible valuation has an extension in $\Sol(\Xi_k)$.
		
		To prove uniqueness, let $\alpha$ and $\alpha'$ be two solutions with the same projection onto $Z_{\Xi_k}$. The top-level constraints and the flattening invariant imply that both trace tuples satisfy $\Trace_k$ for that common valuation. ATheorem~\ref{thm:bounded-correspondence} implies that the two traces are equal. The flattening invariant then makes all auxiliary variables equal, and the result and observation equations make $b_{\mathrm{res}}$ and every $y_c$ equal. Thus $\alpha=\alpha'$.
		
		Conversely, let $\alpha\in\Sol(\Xi_k)$ and let $z=\pi_{Z_{\Xi_k}}(\alpha)$. The constraint $x_{F_\delta(Z)}=1$ and the flattening invariant give $F_\delta(z)=1$, so $z\in\Comp(\delta)$. The remaining top-level constraints give $\Trace_k(z,\boldsymbol{\varsigma})$ and
		\begin{center}
			$\begin{aligned}
				\alpha(b_{\mathrm{res}})&=\bigvee_{t=0}^{k}\Bad(\varsigma_t),\\
				\alpha(y_c)&=\mathsf{ObsTerm}_c(z,\boldsymbol{\varsigma})
				\text{ for every }c\in U.
			\end{aligned}$
		\end{center}
		Theorem~\ref{thm:bounded-correspondence} identifies these values with $Q_\nu^{\mathrm{src}}(z)$ and $\Obs_{\nu,c}^{\mathrm{src}}(z)$. Therefore projection onto $Z_{\Xi_k}$ is a bijection from $\Sol(\Xi_k)$ to $\Comp(\delta)$, and the distinguished result and observation variables satisfy Definition~\ref{def:constraint-encoding} under the instantiation in Proposition~\ref{prop:constraint-network-form}.
	\end{proof}
	
	\subsubsection{Initial and transition obligations} \label{sec:obligations}
	All obligations in this subsection are target-language formulas interpreted by $\TrustedBase_\nu$. By the accepted derivations above and Lemma~\ref{lem:local-translation}, they are equivalent, under the canonical encodings, to the corresponding obligations for the supplied source predicates, guards, and updates.
	
	Nonemptiness is checked by providing a well-typed valuation $Z_0$ for which direct evaluation under $\TrustedBase_\nu$ yields $F_\delta(Z_0)=1$. Initial totality is validity of
	\begin{equation}
		F_\delta(Z)\Longrightarrow\exists\varsigma\ \Init_\nu(Z,\varsigma).
	\end{equation}
	Initial functionality and initial validity are established by the unsatisfiability of
	\begin{equation}
		F_\delta(Z)\land\Init_\nu(Z,\varsigma)\land\Init_\nu(Z,\varsigma')\land \varsigma\neq\varsigma'
	\end{equation}
	and
	\begin{equation}
		F_\delta(Z)\land\Init_\nu(Z,\varsigma)\land\neg\Valid_\nu(Z,\varsigma).
	\end{equation}
	Rule coverage is established by the unsatisfiability of
	\begin{equation}\label{eq:rule-coverage-obligation}
		F_\delta(Z)\land\Valid_\nu(Z,\varsigma)\land\neg\Halt(\varsigma)\land\bigwedge_{\xi\in\Rules_\nu}\neg G_\xi(Z,\varsigma).
	\end{equation}
	For every rule $\xi\in\Rules_\nu$, successor validity is established by the unsatisfiability of
	\begin{equation}
		F_\delta(Z)\land\Valid_\nu(Z,\varsigma)\land\neg\Halt(\varsigma)\land G_\xi(Z,\varsigma)\land\neg\Valid_\nu(Z,\mathsf{upd}_\xi^{\mathrm{tgt}}(Z,\varsigma)).
	\end{equation}
	For every ordered pair $(\xi,\xi')\in\Rules_\nu^2$, deterministic agreement is established by the unsatisfiability of
	\begin{equation}\label{eq:deterministic-agreement-obligation}
		F_\delta(Z)\land\Valid_\nu(Z,\varsigma)\land\neg\Halt(\varsigma)\land G_\xi(Z,\varsigma)\land G_{\xi'}(Z,\varsigma)\land \mathsf{upd}_\xi^{\mathrm{tgt}}(Z,\varsigma)\neq \mathsf{upd}_{\xi'}^{\mathrm{tgt}}(Z,\varsigma).
	\end{equation}
	Every displayed validity or unsatisfiability claim is accepted only through the corresponding checker interface in $\TrustedBase_\nu$. All equalities and operator applications use the exact target interpretations declared by that base.
	
	Representations obtained from Theorem~\ref{thm:constraint-tree-construction} are exact by construction. An independently proposed representation can instead be validated by the obligations below.

	\subsubsection{Validating a proposed representation}
	
	For an independently proposed tree model, every state carrier is a declared finite target carrier and every table entry uses canonical labels. A validated target term $\widehat h_v(Z,\boldsymbol{\varsigma})$ determines the state at node $v$ from a bounded trace, and $h_v(z)$ is its value on the unique trace supplied by Theorem~\ref{thm:bounded-correspondence}.
	
	\begin{proposition}[Sound validation of a proposed representation]
		\label{prop:decomposition-certificate}
		If the finite-domain obligations of projection soundness, surjectivity onto the valid-run set, root-decoding consistency, and observation factorization are valid, then the proposed tree, state spaces, transition relations, state maps, decoder, and local observation maps form an exact tree-structured finite-state representation.
	\end{proposition}
	
	Section~\ref{app:representation-obligations} gives the four formulas and the proof. Surjectivity is essential: projection soundness alone can admit locally consistent runs that no compatible valuation realizes.
	
	\subsubsection{Exact tree-structured representation obligations}\label{app:representation-obligations}
	
	The predicate $\ValidRun_\Gamma$ is defined before Definition~\ref{def:exact-decomposition}. Because every state space and transition relation is finite, relation membership can be encoded by a finite disjunction of equality conjunctions. Projection soundness is the unsatisfiability of
	\begin{center}
		$\Trace_k(Z,\boldsymbol{\varsigma})\land\neg\ValidRun_\Gamma((\widehat{h}_v(Z,\boldsymbol{\varsigma}))_{v\in \Nodes(T)}).$
	\end{center}
	Surjectivity onto the valid-run set is the validity of
	\begin{center}
		$\ValidRun_\Gamma((\omega_v)_{v\in \Nodes(T)})\Longrightarrow\exists Z,\boldsymbol{\varsigma}\left[\Trace_k(Z,\boldsymbol{\varsigma})\land\bigwedge_{v\in \Nodes(T)}\widehat{h}_v(Z,\boldsymbol{\varsigma})=\omega_v\right].$
	\end{center}
	Root-decoding consistency is the unsatisfiability of
	\begin{center}
		$\Trace_k(Z,\boldsymbol{\varsigma})\land\left[\rho(\widehat{h}_{\rootof(T)}(Z,\boldsymbol{\varsigma}))\neq\bigvee_{t=0}^{k}\Bad(\varsigma_t)\right].$
	\end{center}
	For every $c\in U$, observation factorization is the unsatisfiability of
	\begin{center}
		$\Trace_k(Z,\boldsymbol{\varsigma})\land\left[o_c(\widehat{h}_{\beta(c)}(Z,\boldsymbol{\varsigma}))\neq \mathsf{ObsTerm}_c(Z,\boldsymbol{\varsigma})\right].$
	\end{center}
	Each query is accompanied by a certificate accepted by the appropriate checker interface. A trimmed representation can be obtained by enumerating all finite runs or by a bottom-up feasibility pass followed by a top-down coaccessibility pass. Trimming concerns the explicit tree relation and does not replace the surjectivity query connecting that relation to compatible valuations.
	
	\begin{proof}[Proof of Proposition~\ref{prop:decomposition-certificate}]
		Theorem~\ref{thm:bounded-correspondence} determines a unique trace $\boldsymbol{\varsigma}(z)$ for every $z\in\Comp(\delta)$, so each $h_v$ is a total function on $\Comp(\delta)$.Projection soundness gives
		\begin{equation}
			\{(h_v(z))_{v\in \Nodes(T)}:z\in\Comp(\delta)\}\subseteq\Runs(T,\Gamma).
		\end{equation}
		For the reverse inclusion, take an arbitrary run $\boldsymbol{\omega}=(\omega_v)_{v\in \Nodes(T)}\in\Runs(T,\Gamma)$. The surjectivity condition supplies $Z$ and $\boldsymbol{\varsigma}$ such that $\Trace_k(Z,\boldsymbol{\varsigma})$ holds and $\widehat{h}_v(Z,\boldsymbol{\varsigma})=\omega_v$ for every node $v$. Since $\Trace_k$ includes $F_\delta(Z)$, the valuation $z$ represented by $Z$ belongs to $\Comp(\delta)$. The uniqueness part of Theorem~\ref{thm:bounded-correspondence} implies $\boldsymbol{\varsigma}=\boldsymbol{\varsigma}(z)$, and hence $h_v(z)=\omega_v$ for every $v$. Therefore
		\begin{equation}
			\{(h_v(z))_{v\in \Nodes(T)}:z\in\Comp(\delta)\}=\Runs(T,\Gamma).
		\end{equation}
		Root-decoding consistency and observation factorization give $Q(z)=\rho(h_{\rootof(T)}(z))$ and $\Obs_c(z)=o_c(h_{\beta(c)}(z))$ for every $z\in\Comp(\delta)$ and every $c\in U$. These are precisely the remaining conditions in Definition~\ref{def:exact-decomposition}.
	\end{proof}

	\section{Finite Bytecode Illustration and the Boolean Special Case}
	\subsection{Concrete EVM Instance: Operational Equations and Artifact Manifest}
	\label{app:bytecode}
	
	\subsubsection{Fixed execution model}
	
	Let $\mathbb W=\{0,\ldots,2^{256}-1\}$ be the EVM word domain. A stack is a finite sequence of words, written with its top element on the left. The concrete machine state records the program counter, stack, calldata, storage, and a halting flag. Define the initial storage map $\sigma_0:\mathbb W\to\mathbb W$ by $\sigma_0(\kappa)=0$ for every $\kappa\in\mathbb W$. Execution starts at program counter $0$ with an empty stack, storage component $\sigma_0$, and halting flag false. The call is nonstatic and gas is assumed sufficient for every instruction on every listed path. Calldata consists of five 32-byte words $i,u_0,a_0,u_1,a_1\in\Bool$ at byte offsets $0,32,64,96,128$; all bytes outside these words are zero. The bad-state predicate is
	\begin{center}
		$\Bad(\varsigma)\Longleftrightarrow\operatorname{storage}_{\varsigma}[0]=1.$
	\end{center}
	
	The proof uses only the following instruction equations. Let $\mathsf{stk}$ be a stack tail, and let
	\begin{center}
		$x,y,\mathsf{dest},\kappa,\mathsf{val}\in\mathbb W$
	\end{center}
	be words.
	\begin{enumerate}[leftmargin=*]
		\item $\mathsf{PUSH}n$ pushes its unsigned $n$-byte immediate value and advances the program counter by $n+1$ bytes.
		\item $\mathsf{CALLDATALOAD}$ transforms $x::\mathsf{stk}$ into $\mathsf{CalldataWord}(x)::\mathsf{stk}$, where $\mathsf{CalldataWord}(x)$ is the 32-byte big-endian calldata word beginning at byte offset $x$, with missing bytes read as zero.
		\item $\mathsf{ISZERO}$ transforms $x::\mathsf{stk}$ into $\mathbf 1[x=0]::\mathsf{stk}$.
		\item $\mathsf{AND}$ transforms $x::y::\mathsf{stk}$ into $(x\mathbin{\&}y)::\mathsf{stk}$. On Boolean words this is conjunction.
		\item $\mathsf{JUMP}$ transforms $\mathsf{dest}::\mathsf{stk}$ by setting the program counter to $\mathsf{dest}$, provided $\mathsf{dest}$ addresses a $\mathsf{JUMPDEST}$ instruction.
		\item $\mathsf{JUMPI}$ transforms $\mathsf{dest}::x::\mathsf{stk}$ by setting the program counter to $\mathsf{dest}$ when $x\neq0$ and otherwise advancing to the next instruction; a taken destination must address $\mathsf{JUMPDEST}$.
		\item $\mathsf{JUMPDEST}$ leaves the stack and storage unchanged and advances to the next instruction.
		\item $\mathsf{SSTORE}$ transforms $\kappa::\mathsf{val}::\mathsf{stk}$ by setting $\operatorname{storage}[\kappa]=\mathsf{val}$ and advancing to the next instruction.
		\item $\mathsf{STOP}$ sets the halting flag to true.
	\end{enumerate}
	All other components remain unchanged in each rule. Let $\InitStates_{\PBranch}$ be the set of the $32$ initial states specified above, one for each input in $\Bool^5$, and let $\operatorname{Reach}_{\PBranch}$ be the set of states reachable from $\InitStates_{\PBranch}$ by zero or more applications of the listed instruction equations. For every nonhalting state $\varsigma\in\operatorname{Reach}_{\PBranch}$, exactly one listed instruction equation is applicable and determines a unique successor; the path analysis in the proof of Proposition~\ref{prop:concrete-execution} establishes this definedness and uniqueness claim. Denote the successor by $\operatorname{step}_{\PBranch}(\varsigma)$. Thus
	\begin{center}
		$\operatorname{step}_{\PBranch}:\{\varsigma\in\operatorname{Reach}_{\PBranch}:\neg\Halt(\varsigma)\}\to\operatorname{Reach}_{\PBranch}.$
	\end{center}
	For this concrete instance, fix the bounded-unrolling horizon to $k=21$. On reachable states, define
	\begin{center}
		$\Next_{\PBranch}:\operatorname{Reach}_{\PBranch}\to\operatorname{Reach}_{\PBranch},$
	\end{center}
	with
	\begin{center}
		$\Next_{\PBranch}(\varsigma)=
		\begin{cases}
			\varsigma,&\Halt(\varsigma),\\
			\operatorname{step}_{\PBranch}(\varsigma),&\neg\Halt(\varsigma).
		\end{cases}$
	\end{center}
	A stuttering transition after halting is a semantic padding step and is not counted as an instruction transition. These equations, together with the fixed sufficient-gas and nonstatic assumptions, are the complete operational basis of Proposition~\ref{prop:concrete-execution}.
	
	\subsubsection{Bytecode and resolved instructions}
	
	The runtime bytecode is
	\begin{verbatim}
		60003515610013576060356080351661001b565b
		602035604035165b156100265760016000555b00
	\end{verbatim}
	It has $40$ bytes. Its SHA-256 digest is
	\begin{center}
		\nolinkurl{e5d34ba8b844c86a9a93c325f5b4696356b17c0a452c812fd7b6ca1a87b19082}.
	\end{center}
	The resolved instruction sequence is
	\begin{verbatim}
		0x00: PUSH1 0x00
		0x02: CALLDATALOAD
		0x03: ISZERO
		0x04: PUSH2 0x0013
		0x07: JUMPI
		0x08: PUSH1 0x60
		0x0a: CALLDATALOAD
		0x0b: PUSH1 0x80
		0x0d: CALLDATALOAD
		0x0e: AND
		0x0f: PUSH2 0x001b
		0x12: JUMP
		0x13: JUMPDEST
		0x14: PUSH1 0x20
		0x16: CALLDATALOAD
		0x17: PUSH1 0x40
		0x19: CALLDATALOAD
		0x1a: AND
		0x1b: JUMPDEST
		0x1c: ISZERO
		0x1d: PUSH2 0x0026
		0x20: JUMPI
		0x21: PUSH1 0x01
		0x23: PUSH1 0x00
		0x25: SSTORE
		0x26: JUMPDEST
		0x27: STOP
	\end{verbatim}
	The destinations $0x13$, $0x1b$, and $0x26$ address displayed $\mathsf{JUMPDEST}$ instructions.
	
	\begin{proposition}[Concrete execution]
		\label{prop:concrete-execution}
		Let the calldata words at offsets $0$, $32$, $64$, $96$, and $128$ be $i,u_0,a_0,u_1,a_1\in\Bool$. Execution reaches a state satisfying $\Bad$ exactly when
		\begin{center}
			$\ITE(i,u_1\land a_1,u_0\land a_0)=1,$
		\end{center}
		and every execution halts after at most $21$ instruction transitions.
	\end{proposition}
	
	\begin{proof}
		The first five instructions load $i$, apply $\mathsf{ISZERO}$, and select a branch. When $i=1$, the condition supplied to the first $\mathsf{JUMPI}$ is zero, so execution continues at $0x08$. The seven instructions from $0x08$ through $0x12$ load calldata words $u_1,a_1$, compute $u_1\land a_1$, and jump to $0x1b$. When $i=0$, the condition is one, so execution jumps to $0x13$. The six instructions from $0x13$ through $0x1a$ load $u_0,a_0$ and compute $u_0\land a_0$.
		
		At $0x1b$, the common suffix applies $\mathsf{ISZERO}$. If the selected conjunction is zero, $\mathsf{JUMPI}$ transfers control to $0x26$, and $\mathsf{STOP}$ is reached without changing storage. If the conjunction is one, the jump is not taken. The instructions at $0x21$ and $0x23$ push value $1$ and key $0$, respectively. Hence the stack at $0x25$ has key $0$ on top and value $1$ immediately below it, so $\mathsf{SSTORE}$ sets $\operatorname{storage}[0]=1$. No later instruction changes storage. Thus $\Bad$ is reached exactly when the selected conjunction is one.
		
		The longest path is the $i=1$ path with a true selected conjunction. It contains five selector instructions, seven branch instructions, four common-test instructions, three storage-write instructions, and two terminating instructions, for a total of $21$ transitions. All other paths omit either one branch instruction or the three storage-write instructions and are shorter.
	\end{proof}
	
	\subsubsection{Discernibility and path separation}
	\label{app:witness-discernibility}
	
	\begin{proposition}[Exact witness discernibility clutter]
		\label{prop:witness-hypergraph}
		\begin{equation}
			\DiscClutter(\delta)=\{\{c_i\},\{p_0,q_0\},\{p_0,r_0\},\{q_0,r_0\},\{p_1,q_1\},\{p_1,r_1\},\{q_1,r_1\}\}.
		\end{equation}
	\end{proposition}
	
	\begin{proof}[Proof of Proposition~\ref{prop:witness-hypergraph}]
		The singleton is realized by changing only the selector while fixing one satisfying and one nonsatisfying branch. With selector $i=j$, comparing branch state $11$ with $00$, $01$, or $10$ realizes the three displayed branch-$j$ pairs. Conversely, every opposite-result input pair either changes the selector, so its discernibility set contains $\{c_i\}$, or fixes selector $j$ and compares branch conjunction values $1$ and $0$, so it contains one displayed branch-$j$ pair. The seven sets are pairwise incomparable.
	\end{proof}
	
	\begin{corollary}[Nonrepresentability by path-sensitizable Boolean gate trees]
		\label{cor:witness-not-path}
		No path-sensitizable Boolean gate tree over these seven observations has the same discernibility clutter.
	\end{corollary}
	
	\begin{proof}[Proof of Corollary~\ref{cor:witness-not-path}]
		For either branch, the clutter contains all three two-element subsets of $\{p_j,q_j,r_j\}$; Theorem~\ref{thm:triangle-obstruction} excludes this pattern.
	\end{proof}
	
	\subsubsection{Artifact manifest and exhaustive certificate}
	\label{app:artifact-schema}
	
	The companion artifact distributed with this manuscript contains the following files relative to the manuscript root:
	\begin{center}
		\begin{tabular}{@{}L{1.65in}L{2.55in}@{}}
			\toprule
			File & Role \\
			\midrule
			\nolinkurl{evm_witness_validator.py} & Bytecode parser, concrete interpreter, exhaustive checker, and deterministic certificate generator \\
			\nolinkurl{evm_witness_certificate.json} & Exhaustive certificate conforming to schema $\ArtifactSchema$ \\
			\bottomrule
		\end{tabular}
	\end{center}
	The validator is executed by
	\begin{verbatim}
		python3 evm_witness_validator.py
	\end{verbatim}
	
	\paragraph{Certificate schema.}
	A certificate conforming to $\ArtifactSchema$ is a UTF-8 JSON object with exactly the following fields.
	\begin{description}[leftmargin=1.35in,style=nextline]
		\item[\texttt{schema}] The string \texttt{evm-witness-certificate-v1}.
		\item[\texttt{bytecode\_hex}] The lowercase hexadecimal encoding of the literal runtime bytecode, without a prefix or embedded whitespace.
		\item[\texttt{bytecode\_sha256}] The lowercase 64-character SHA-256 digest of the byte sequence decoded from \texttt{bytecode\_hex}.
		\item[\texttt{input\_order}] The array \texttt{["i","u\_0","a\_0","u\_1","a\_1"]}.
		\item[\texttt{observation\_order}] The array \texttt{["c\_i","p\_0","q\_0","r\_0","p\_1","q\_1","r\_1"]}.
		\item[\texttt{executions}] An array of exactly $32$ records. Each record has exactly the fields \texttt{input}, \texttt{transition\_count}, and \texttt{bad}. The \texttt{input} field is a length-five array in \texttt{input\_order}; \texttt{transition\_count} is a nonnegative JSON integer; and \texttt{bad} is a JSON integer restricted to $\{0,1\}$.
		\item[\texttt{maximum\_transition\_count}] The maximum of the $32$ recorded transition counts.
		\item[\texttt{discernibility\_clutter}] The inclusion-minimal discernibility family encoded as an array of arrays of names from \texttt{observation\_order}.
	\end{description}
	All Boolean inputs are encoded by the JSON integers $0$ and $1$. The schema uses these integer encodings rather than the JSON Boolean literals \texttt{false} and \texttt{true}. The execution records are ordered lexicographically by their input arrays under $0<1$. Within each clutter member, observation names follow \texttt{observation\_order}; the clutter members are ordered lexicographically by their corresponding index sequences. No duplicate execution record or clutter member is permitted.
	
	The generator writes the certificate as UTF-8 JSON with object keys in lexicographic order, no insignificant whitespace, a comma between adjacent array or object entries, a colon between each key and value, and one final line-feed byte. These serialization rules determine a unique byte string for every valid certificate object.
	
	\paragraph{Validation conditions.}
	The validator rejects malformed bytecode, an invalid jump destination, an input array outside $\Bool^5$, a duplicate or missing input, an execution result different from Proposition~\ref{prop:concrete-execution}, a maximum transition count different from $21$, or a discernibility clutter different from Proposition~\ref{prop:witness-hypergraph}. It also recomputes the bytecode digest from the decoded bytes and rejects a mismatch. Thus the certificate records the literal program, the complete ordered input domain, all $32$ executions, the transition count and bad-state result of every execution, the maximum transition count, and the exact seven-member discernibility clutter. This exhaustive computation checks the concrete finite instance; the general representation theorems do not depend on it.
	Every sufficient set contains $c_i$ and at least two observations from each branch bundle. For nonnegative rational costs, the optimum value is
	\begin{equation}
		w(c_i)+\sum_{j\in\{0,1\}}\left(\sum_{c\in\{p_j,q_j,r_j\}}w(c)-\max_{c\in\{p_j,q_j,r_j\}}w(c)\right).
	\end{equation}
	The relation recurrence and exhaustive finite table give the same optimum under the stated acquisition model.
	
	\subsubsection{Direct four-state representation}
	\label{app:direct-evm-representation}
	
	A direct exact tree-structured finite-state representation is defined as follows. Let $v_i,v_0,v_1$ be leaves and let $v_\star$ be their parent with ordered children $(v_i,v_0,v_1)$. Set
	$
	S_{v_i}=\Bool,
	S_{v_j}=\Bool^2\text{ for }j\in\{0,1\},
	S_{v_\star}=\Bool.
	$
	The leaf relations are
	\begin{equation}
		\begin{aligned}
			\Gamma_{v_i}&=\{(\langle\rangle,0),(\langle\rangle,1)\},\\
			\Gamma_{v_j}&=\{(\langle\rangle,(u,a)):(u,a)\in\Bool^2\}\text{ for }j\in\{0,1\}.
		\end{aligned}
	\end{equation}
	The root relation is
	\begin{equation}
		\Gamma_{v_\star}=\{((i,(u_0,a_0),(u_1,a_1)),b)\in(\Bool\times\Bool^2\times\Bool^2)\times\Bool:b=\ITE(i,u_1\land a_1,u_0\land a_0)\}.
	\end{equation}
	Assign the observations by
	\begin{equation}
		\begin{aligned}
			\beta(c_i)&=v_i,&o_{c_i}(i)&=i,\\
			\beta(p_j)&=v_j,&o_{p_j}(u,a)&=u,\\
			\beta(q_j)&=v_j,&o_{q_j}(u,a)&=a,\\
			\beta(r_j)&=v_j,&o_{r_j}(u,a)&=u\oplus a
			\text{ for }j\in\{0,1\}.
		\end{aligned}
	\end{equation}
	Set the root decoder to $\rho(b)=b$. For $z=(i,u_0,a_0,u_1,a_1)\in\Bool^5$, define
	\begin{equation}
		\begin{aligned}
			h_{v_i}(z)&=i,\\
			h_{v_j}(z)&=(u_j,a_j)\text{ for }j\in\{0,1\},\\
			h_{v_\star}(z)&=\ITE(i,u_1\land a_1,u_0\land a_0).
		\end{aligned}
	\end{equation}
	The compatible domain is the full cube $\Bool^5$. Every compatible valuation induces a valid run, and every valid run uniquely determines one valuation in $\Bool^5$. The representation is therefore exact. The root of this hand-constructed representation has arity three. The binary-arity guarantee in Theorem~\ref{thm:constraint-tree-construction} concerns the representation constructed from a supplied tree decomposition; Appendix~C.5 also allows this ternary root. The branch component of state-space cardinality $4$ is not a state-minimality claim. Proposition~\ref{prop:three-state-decomposition} gives another exact representation with maximum local state-space cardinality $3$.
	
	Every state and transition in this direct representation occurs in a run induced by a Boolean input, so the representation is trimmed.
	
	\subsubsection{An exact representation with maximum local state-space cardinality 3}
	
	The branch component of state-space cardinality $4$ used in Section~\ref{sec:decomposition} stores $(u_j,a_j)$ directly and is convenient for exposition. It is not state-minimal.
	
	\begin{proposition}[Exact representation with maximum local state-space cardinality 3]
		\label{prop:three-state-decomposition}
		The concrete EVM instance admits an exact tree-structured finite-state representation with maximum local state-space cardinality $3$. Each branch uses three Boolean observation leaves, one node with state space of cardinality $3$, and one Boolean result node.
	\end{proposition}
	
	\begin{proof}
		For each branch $j\in\{0,1\}$, create leaves $v_{u_j}$, $v_{a_j}$, and $v_{r_j}$ with
		\begin{center}
			$\begin{aligned}
				S_{v_{u_j}}&=S_{v_{a_j}}=S_{v_{r_j}}=\Bool,\\
				\Gamma_{v_{u_j}}&=\Gamma_{v_{a_j}}=\Gamma_{v_{r_j}}
				=\{(\langle\rangle,0),(\langle\rangle,1)\}.
			\end{aligned}$
		\end{center}
		Assign $p_j,q_j,r_j$ to these leaves by
		\begin{center}
			$\begin{aligned}
				\beta(p_j)&=v_{u_j},&o_{p_j}(u)&=u,\\
				\beta(q_j)&=v_{a_j},&o_{q_j}(a)&=a,\\
				\beta(r_j)&=v_{r_j},&o_{r_j}(r)&=r.
			\end{aligned}$
		\end{center}
		Let $m_j$ have ordered children $(v_{u_j},v_{a_j})$, state space $S_{m_j}=\{0,1,2\}$, and transition relation
		\begin{center}
			$((u,a),\vartheta)\in\Gamma_{m_j}\Longleftrightarrow\vartheta=u+a.$
		\end{center}
		Let $t_j$ have ordered children $(m_j,v_{r_j})$, state space $S_{t_j}=\Bool$, and transition relation
		\begin{center}
			$\Gamma_{t_j}=\{((0,0),0),((1,1),0),((2,0),1)\}.$
		\end{center}
		The admitted child combinations are exactly those satisfying $r_j=u_j\oplus a_j$, and the state at $t_j$ is $u_j\land a_j$. Hence a valid branch run is in bijection with a Boolean pair $(u_j,a_j)$ and carries the correct values of all three observations and the branch conjunction.
		
		Add a selector leaf $v_i$ with
		\begin{center}
			$\begin{aligned}
				S_{v_i}&=\Bool,\\
				\Gamma_{v_i}&=\{(\langle\rangle,0),(\langle\rangle,1)\},\\
				\beta(c_i)&=v_i,\\
				o_{c_i}(i)&=i.
			\end{aligned}$
		\end{center}
		Let $v_\star$ be a root with ordered children $(v_i,t_0,t_1)$, state space $S_{v_\star}=\Bool$, transition relation
		\begin{center}
			$\Gamma_{v_\star}=\{((i,b_0,b_1),b)\in\Bool^3\times\Bool:b=\ITE(i,b_1,b_0)\},$
		\end{center}
		and decoder $\rho(b)=b$. For $z=(i,u_0,a_0,u_1,a_1)\in\Bool^5$, define the state maps by
		\begin{center}
			$\begin{aligned}
				h_{v_i}(z)&=i,\\
				h_{v_{u_j}}(z)&=u_j,\\
				h_{v_{a_j}}(z)&=a_j,\\
				h_{v_{r_j}}(z)&=u_j\oplus a_j,\\
				h_{m_j}(z)&=u_j+a_j,\\
				h_{t_j}(z)&=u_j\land a_j
				\text{ for }j\in\{0,1\},\\
				h_{v_\star}(z)&=\ITE(i,u_1\land a_1,u_0\land a_0).
			\end{aligned}$
		\end{center}
		Every assignment in $\Bool^5$ induces one valid run, and every valid run uniquely determines such an assignment. The decoder and local observation maps recover the result and all seven observations. The representation is therefore exact, its largest state space has cardinality three, and its root has arity three.
	\end{proof}
	
	The separation therefore does not imply a lower bound of four on the maximum local state-space cardinality. The seven-member discernibility clutter is not representable by a path-sensitizable Boolean gate tree by Theorem~\ref{thm:triangle-obstruction}, but that fact does not imply that maximum local state-space cardinality $4$ is necessary in an unrestricted exact tree-structured finite-state representation.
	
	\subsection{Path-Sensitizable Boolean Gate Trees as a Strict Special Case}
	Read-once characterizations and learning with value-injection queries concern related circuit structures but impose different conditions \citep{karchmer1993readonce,angluin2008value}. The class below is defined explicitly; no equivalence with those classes is assumed. Minimal-transversal generation is a separate output problem \citep{fredman1996dualization}.
	\label{sec:path-special-case}
	
	We identify a restricted Boolean subclass in which the discernibility clutter admits a root-to-leaf path characterization.
	
	\begin{definition}[Path-sensitizable Boolean gate tree]
		\label{def:boolean-path-instance}
		An exact tree-structured finite-state representation is a path-sensitizable Boolean gate tree if the following conditions hold:
		\begin{enumerate}[label=(\roman*),leftmargin=*]
			\item $S_v=\Bool$ for every node $v$;
			\item every internal relation is the graph of a deterministic Boolean operator, and every leaf admits both Boolean states;
			\item $\rho(0)\neq\rho(1)$;
			\item for every node $v$ and every $c\in B_v$, $o_c(0)\neq o_c(1)$;
			\item for every root-to-leaf path $P$, there are two valid runs $\boldsymbol{\omega},\boldsymbol{\omega}'$ such that $\omega_v\neq\omega'_v$ exactly for the nodes $v\in P$.
		\end{enumerate}
	\end{definition}
	
	For a root-to-leaf path $P$, define
	$E_P=\bigcup_{v\in P}B_v.$
	
	\begin{corollary}[Discernibility clutter of a path-sensitizable Boolean gate tree]
		\label{cor:path-hypergraph}
		For every path-sensitizable Boolean gate tree,
		$\DiscClutter(\delta)=\MinInc\{E_P:P\text{ is a root-to-leaf path of }T\}.$
	\end{corollary}
	
	The proof is given in Appendix~\ref{app:path-proofs}.
	To prove strictness, we use an invariant of every rooted-tree path hypergraph. Let $\mathcal P$ be the set of root-to-leaf paths. For $c\in U$, define its path support by
	$\mathcal P_c=\{P\in\mathcal P:\beta(c)\in P\}.$
	\begin{lemma}[Laminar path supports]
		\label{lem:laminar-path-supports}
		For any rooted tree, the family $(\mathcal P_c)_{c\in U}$ is laminar: for every $c,c'\in U$, either $\mathcal P_c\subseteq\mathcal P_{c'}$, $\mathcal P_{c'}\subseteq\mathcal P_c$, or $\mathcal P_c\cap\mathcal P_{c'}=\varnothing$. 
	\end{lemma}
	
	The proof is given in Appendix~\ref{app:path-proofs}.

	\begin{theorem}[Laminarity obstruction]
		\label{thm:triangle-obstruction}
		For any three distinct observations $c^{(1)},c^{(2)},c^{(3)}$, the discernibility clutter of a path-sensitizable Boolean gate tree cannot contain all three sets
		\begin{equation}
			\{c^{(1)},c^{(2)}\},\;\{c^{(1)},c^{(3)}\},\;\{c^{(2)},c^{(3)}\}.
		\end{equation}
	\end{theorem}
	
	The proof is given in Appendix~\ref{app:path-proofs}.
	An essential-argument condition is sufficient for path sensitization; Lemma~\ref{lem:path-realizability} gives the formal statement and proof.
	
	\paragraph{Scope of the separation.}
	The obstruction is combinatorial rather than EVM-specific. On the compatible domain $\{000,110,101,011\}$, the three-bit majority result with coordinate observations has discernibility clutter $\{\{x_1,x_2\},\{x_1,x_3\},\{x_2,x_3\}\}$. On the full Boolean cube, the same result and observations instead give the singleton clutter $\{\{x_1\},\{x_2\},\{x_3\}\}$, because each coordinate is essential. The bytecode illustration realizes the obstruction in a concrete bounded execution; it does not separate the framework from general CSP or abduction methods.
	
	\subsection{Proofs for the Path Specialization}
	\label{app:path-proofs}
	
	\begin{proof}[Proof of Corollary~\ref{cor:path-hypergraph}]
		Take two compatible valuations with opposite results, and let $\boldsymbol{\omega}$ and $\boldsymbol{\omega}'$ be their induced runs. Their root states differ. Whenever the states at an internal node differ, determinism implies that at least one corresponding child pair differs. Iterating this argument yields a root-to-leaf path on which the two runs differ at every node. Local observations distinguish the Boolean states, so the realized discernibility set contains the observation set of that path.
		
		Conversely, path sensitization supplies, for every root-to-leaf path, two valid runs that differ exactly at its nodes. The surjectivity condition in Definition~\ref{def:exact-decomposition} supplies compatible valuations inducing those runs. Their results are opposite, and their discernibility set is exactly the path observation set. Therefore every $E_P$ belongs to $\Disc_Q(\delta)$, while every member of $\Disc_Q(\delta)$ contains $E_P$ for some root-to-leaf path $P$. Taking inclusion-minimal members gives
		\begin{equation}
			\DiscClutter(\delta)=\MinInc\{E_P:P\text{ is a root-to-leaf path of }T\}.
		\end{equation}
	\end{proof}
	
	\begin{proof}[Proof of Lemma~\ref{lem:laminar-path-supports}]
		The nodes carrying two observations are either comparable in the ancestor order or lie in disjoint subtrees. In the first case, every root-to-leaf path through the descendant also passes through the ancestor. In the second case, no root-to-leaf path passes through both nodes. The corresponding path supports are therefore nested or disjoint.
	\end{proof}
	
	\begin{proof}[Proof of Theorem~\ref{thm:triangle-obstruction}]
		Suppose the three displayed pairs are members of the clutter. Corollary~\ref{cor:path-hypergraph} gives paths $P_{12}$, $P_{13}$, and $P_{23}$ realizing them. Restricted to these paths, the supports of $c^{(1)},c^{(2)},c^{(3)}$ are respectively $\{P_{12},P_{13}\}$, $\{P_{12},P_{23}\}$, and $\{P_{13},P_{23}\}$. These supports intersect pairwise, but none contains another, contradicting Lemma~\ref{lem:laminar-path-supports}.
	\end{proof}
	
	\begin{lemma}[Sufficient condition for path sensitization]
		\label{lem:path-realizability}
		Let a trimmed exact tree-structured finite-state representation satisfy conditions~\textup{(i)}--\textup{(iv)} of Definition~\ref{def:boolean-path-instance}. For every internal node $v$ with ordered children $u_1,\ldots,u_m$, let $\mathsf{gate}_v:\Bool^m\to\Bool$ be the deterministic Boolean operator whose graph is $\Gamma_v$. Suppose every argument of every $\mathsf{gate}_v$ is essential: for each $j\in\{1,\ldots,m\}$, there are $b_i\in\Bool$ for all $i\neq j$ such that
		\begin{center}
			$\mathsf{gate}_v(b_1,\ldots,b_{j-1},0,b_{j+1},\ldots,b_m)\neq \mathsf{gate}_v(b_1,\ldots,b_{j-1},1,b_{j+1},\ldots,b_m).$
		\end{center}
		Then condition~\textup{(v)} of Definition~\ref{def:boolean-path-instance} holds.
	\end{lemma}
	
	\begin{proof}
		Fix a root-to-leaf path $P$. At its leaf, choose the two admitted states $0$ and $1$. Construct two subtree runs upward along $P$. Suppose the runs already constructed at the path child $u_j$ have different boundary states. Essentiality of the $j$th argument of $\mathsf{gate}_v$ supplies a common tuple of sibling states for which changing the state of $u_j$ changes the parent state. Because the representation is trimmed, each required sibling state is the root state of a valid subtree run. Use the same such sibling run in both constructions. The resulting parent states differ, while the two runs agree at every node outside $P$. Repeating the construction at each ancestor yields two full runs whose states differ exactly at the nodes of $P$.
	\end{proof}

	\section{Experimental Methods and Counterexample-Guided Optimization}
	\subsection{Exact Fallback by Counterexample-Guided Constraint Generation}
	\label{sec:fallback}
	
	A small exact tree-structured representation is additional structure, not a prerequisite for correctness. When no useful representation is available, self-composition of two copies of the bounded encoding \citep{barthe2011selfcomposition} supports the established counterexample-guided constraint-generation pattern used in symbolic observability and sensor-placement synthesis \citep{bittner2012symbolic,diedrich2024critical}. For $R\subseteq U$, let $\Psi_R$ assert two compatible bounded traces with opposite results that agree on every observation in $R$. The set $R$ is sufficient exactly when $\Psi_R$ is unsatisfiable.
	
	Starting with no discernibility constraints, repeatedly solve a minimum-cost hitting-set master problem, query $\Psi_R$ for an observationally compatible opposite-result pair, and add its realized discernibility set. If that set is empty, no candidate subset can be sufficient. Otherwise the process continues until the two-copy query is unsatisfiable. Algorithm~\ref{alg:fallback} in Appendix~\ref{app:fallback} gives the exact procedure, and the proof of Theorem~\ref{thm:fallback} in the same appendix establishes finite termination and global optimality.
	
	\begin{theorem}[Finite termination and global optimality]
		\label{thm:fallback}
		Assume $U$ is finite and every formula query is solved exactly. Counterexample-guided constraint generation terminates. It returns infeasible exactly when no sufficient subset exists; otherwise it returns a globally minimum-cost sufficient observation set.
	\end{theorem}
	
	We include the theorem for completeness. The twin-plant and self-composition construction itself is standard; here it provides an exact fallback when no useful tree-structured representation is available. Its counterexample-guided constraint-generation form may require exponentially many counterexample iterations and difficult hitting-set instances. An exact tree-structured finite-state representation replaces this global refinement by local relation composition with an explicit parameterized bound.
	
	\subsubsection{Algorithm and optimality proof}
	\label{app:fallback}
	
	For $R\subseteq U$, use two independent instance valuations and traces and define
	\begin{center}
		$\begin{aligned}
			\Psi_R={}&\Trace_k(Z^0,\boldsymbol{\varsigma}^0)\land\Trace_k(Z^1,\boldsymbol{\varsigma}^1)\\
			&\land\left[\left(\bigvee_{t=0}^{k}\Bad(\varsigma_t^0)\right)\oplus\left(\bigvee_{t=0}^{k}\Bad(\varsigma_t^1)\right)\right]\\
			&\land\bigwedge_{c\in R}[\mathsf{ObsTerm}_c(Z^0,\boldsymbol{\varsigma}^0)=\mathsf{ObsTerm}_c(Z^1,\boldsymbol{\varsigma}^1)].
		\end{aligned}$
	\end{center}
	The formula is satisfiable exactly when two compatible valuations agree on $R$ and have opposite bounded results.
	
	\begin{algorithm}[H]
		\caption{Exact counterexample-guided observation selection}
		\label{alg:fallback}
		\begin{algorithmic}[1]
			\STATE $\mathcal H_{\mathrm{cur}}\leftarrow\varnothing$
			\WHILE{true}
			\STATE Solve the minimum-cost hitting-set problem for $\mathcal H_{\mathrm{cur}}$ and call the result $R$
			\STATE Solve $\Psi_R$
			\IF{$\Psi_R$ is unsatisfiable}
			\STATE \textbf{return} $R$
			\ENDIF
			\STATE Decode the traces and set $D\leftarrow\{c\in U:\mathsf{ObsTerm}_c(Z^0,\boldsymbol{\varsigma}^0)\neq \mathsf{ObsTerm}_c(Z^1,\boldsymbol{\varsigma}^1)\}$
			\IF{$D=\varnothing$}
			\STATE \textbf{return} infeasible
			\ENDIF
			\STATE $\mathcal H_{\mathrm{cur}}\leftarrow\MinInc(\mathcal H_{\mathrm{cur}}\cup\{D\})$
			\ENDWHILE
		\end{algorithmic}
	\end{algorithm}
	
	\begin{proof}[Proof of Theorem~\ref{thm:fallback}]
		The master solution intersects every stored edge, while a returned discernibility set $D$ is disjoint from that solution. Hence no stored edge is a subset of $D$. Adding $D$ therefore strictly enlarges the upward closure of the current family, and inclusion minimization preserves that closure. Since $2^U$ is finite, only finitely many satisfiable counterexample iterations are possible.
		
		If $D=\varnothing$, an opposite-result pair agrees on every candidate, so no sufficient subset exists. Conversely, if no sufficient subset exists, then $U$ itself is insufficient and an opposite-result pair with empty discernibility set exists; finite termination prevents any other final outcome. If the last query is unsatisfiable, the returned set is sufficient. Every sufficient set intersects every stored realized discernibility set, so the minimum-cost master solution is no more expensive than a global optimum. Since the returned master solution is sufficient, the costs are equal.
	\end{proof}
	
	\subsection{Experimental Construction and Detailed Reporting}
	\label{app:evaluation}
	
	\subsubsection{Experiment 1 construction and reference checks}
	\label{app:exp1-validation}
	
	\begin{table}[t]
		\caption{Experiment 1 correctness checks. Subsets are counted once per configuration, independently of cost assignments and solver repetitions. Discrepancies combine the reported sufficiency, quotient-preservation, optimality, and reconstruction checks. The separate contextual-index sweep is not included in these totals.}
		\label{tab:exp1-correctness}
		\centering\small
		\setlength{\tabcolsep}{4pt}
		\begin{tabular}{@{}lrrrr@{}}
			\toprule
			Test family & Configurations & Subsets & Cost tasks & Discrepancies \\
			\midrule
			Boolean chains & 90 & 40,320 & 270 & 0 \\
			EVM representations & 2 & 256 & 6 & 0 \\
			Boundary cases & 5 & 14 & 13 & 0 \\
			\midrule
			Total & 97 & 40,590 & 289 & 0 \\
			\bottomrule
		\end{tabular}
	\end{table}
	
	A Boolean-chain model has $p$ primitive inputs $x_0,\ldots,x_{p-1}$. Its auxiliary values are $q_0,\ldots,q_{p-1}$, with $q_0=x_0$. For each subsequent position, the generator samples an allowed relation on adjacent primitive inputs and a Boolean update table for $(x_{i-1},x_i,q_{i-1})$. Adjacent assignments are retained with probability $0.8$, with $(0,0)$ always retained to ensure nonemptiness. The update table determines $q_i$, and the result is $q_{p-1}$. Node states encode $(x_i,q_i)$ in at most four values. Enumerating primitive assignments, checking the adjacent-input constraints, and evaluating the update tables produces the reference observations and results without using tree transitions, the relation recurrence, or the SMT oracle.
	
	The first $\min(m,p)$ observations read distinct primitive inputs. When $m>p$, each additional observation samples a position and reads either its primitive input, its auxiliary value, or their parity; observations at the final position are restricted to the primitive input. Input counts, observation counts, and seeds give the 90 configurations in Table~\ref{tab:exp1-correctness}. Configurations with different observation counts can share the same primitive instance and are not independent samples. Their reference tables contain between 4 and 320 compatible assignments. The two EVM representations share the same 32-input reference table. The five boundary cases use explicitly specified two-row tables.
	
	For 96 configurations, the suite tests unit costs, positive integer costs sampled from $1$--$24$, and dyadic costs sampled from $\{0,1/8,\ldots,24\}$. The remaining zero-cost case uses only the all-zero assignment. Cost generation uses the instance seed, with seed $1000$ for the fixed examples. This gives 289 weighted tasks. Each task is solved by the three methods with and without quotient preprocessing, giving 1,734 records. The costs use the same checked float64 representation as Experiment 2; the oracle also retains exact integer cost units. Experiment 1 invokes the solvers sequentially in the driver process, so its timings are not used as isolated-process performance measurements.
	
	The exhaustive checker groups reference rows by their selected observation values and rejects a subset when one group contains both result values. For every subset, this decision is compared with the root relation criterion on the trimmed and quotient-reduced models. For each cost assignment, the checker minimizes over the entire reference list of sufficient subsets. An empty list requires an infeasibility answer. Otherwise, the returned observation names are converted back to a selection mask, whose reference sufficiency and cost are checked. Identical observation sets are not required when several optima exist. The saved summary reports zero discrepancies for all four check categories. Each of the six method/preprocessing settings yields 205 finite optima and 84 infeasibility decisions.
	
	These reference computations are separate from the optimization recurrences but share the sampled primitive tables, observation definitions, and cost utilities. They check the implementation on the enumerated inputs rather than supply a separately verified optimum certificate. The result records independently establish six-way status and exact-cost agreement for all 289 tasks. The 40,590 subset comparisons are counted once per configuration, not once per solver or cost assignment.
	
	The contextual-index sweep is recorded separately. For each $s\in\{2,3,4,5\}$, it enumerates every observation subset, constructs the expected relation by removing precisely the selected unordered state pairs and their reverses, and compares that relation with the recursively computed one. It also checks membership in the computed root cost table and its total cardinality. The four constructions account for $2+8+64+1024=1098$ subset checks, all with zero discrepancies. This verifies full relation values, including nontransitive relations, beyond the peak-cardinality measurements in Table~\ref{tab:index-data}; the constructions are not four additional random trials.
	
	The bytecode check evaluates all 32 Boolean inputs and compares execution with the stated result function. It records eight positive results and 24 negative results, with instruction counts between 17 and 21. The seven recorded discernibility masks agree with Appendix~G.1.3. Both tree representations give unit-cost optimum $5$, while the integer and dyadic assignments are checked against their own exhaustive optima. This remains a check of the specified forty-byte program and execution assumptions, not of a general EVM backend.
	
	\subsubsection{Experiment 2 generated instances and acquisition costs}
	
	The input generator uses complete binary trees with heap-order child indices. Each node initially has states $\{0,\ldots,s-1\}$ and every leaf admits every state. For each internal child-state tuple, the deterministic generator samples one output uniformly from that carrier. The relational generator does the same and, independently for each tuple at a nonroot internal node, draws a second output with probability $0.2$; it is included only if distinct. The root transition remains functional. Both families use the same observation rule: identity at every leaf, parity at each other nonroot node selected with probability $0.5$, and no root observation. These choices can make the complete catalogue insufficient in the relational family. Such cases are retained rather than resampled.
	
	The generator uses NumPy's default seeded generator. Scaling seeds are $1000$--$1009$; costs use the seed offset $91$. Cost units are sampled uniformly from integers $0$--$192$ and divided by $8$. The implementation checks nonnegativity, finiteness, integrality after multiplication by $8$, and a total unit sum below $2^{53}$. All subset costs are then exactly representable as float64 values. State labels, transition tuples, Boolean values, and relation bit encodings use exact integer representations. The experiment does not approximate word semantics with floating-point arithmetic.
	
	The main grid has 180 generated cases and 720 records, consisting of three quotient-preprocessed methods and a no-quotient Relation DP run per case. The timing study revisits 30 cases from this grid, using seeds $1000$--$1004$ at $n=63$ and three repetitions. The index study contains four structural constructions and five cost assignments each, yielding sixty solver records. Context reuse uses ten base models and two solver batches per model, yielding four hundred cumulative-prefix records. These are different units of accounting: cost assignments do not create new index structures, and context prefixes do not create independent solver invocations.
	
	\subsubsection{Solver and checking boundaries}
	
	Relation DP stores reached relations as integer bit sets and retains a minimizing selection mask at each cost entry. Its constructor precomputes equality masks and local lifting requirements. CSP DP explicitly pairs local transition rows, filters by selected observation equalities, joins child countermodel sets, and projects to separator assignments. Its root factor excludes equal-result pairs before projection; the empty root separator then records only whether a countermodel survives. The two implementations use separate recurrences but share model loading, cost validation, trimming, quotient code, and the entry-selection utility. Their agreement is consequently a cross-implementation check, not independence of every software component.
	
	SMT--CEGIS uses two copies of the same finite-state model, represented with bounded integer state variables and Boolean constraints. A minimum-cost hitting-set master is refined by opposite-result pairs. In the main grid, each completed candidate answer is checked by a newly constructed twin-model oracle over the underlying representation. For a finite optimum, the checker tests sufficiency and recomputes the selected cost; it does not search independently for a cheaper sufficient set. Infeasibility is checked by an opposite-result pair indistinguishable even under the whole catalogue. SMT unsatisfiability is trusted rather than accompanied by an independently checked proof object, so these implementation checks do not instantiate the stronger certificate interfaces of the general EVM correspondence theorem.
	
	The resource controls additionally cap a profile at 100,000 entries, a local combination product at 5,000,000, and paired factor rows at 2,000,000. The reported main-grid noncompletions are all parent-enforced timeouts. A killed worker does not write its partial phase data. Thus a missing optimization time cannot be interpreted as a completed or failed optimization stage. The global run budget is 169,200 seconds; the run ends normally after 31,166.487 seconds without exhausting it.
	
	The phase measurements further qualify the total-time comparison. At deterministic $s=4,n=63$, Relation DP has median optimization time $0.0146$ seconds and median checking time $43.428$ seconds, compared with median total time $43.468$ seconds. At $s=4,n=127$, the four completed cases have corresponding medians of $0.0279$, $77.352$, and $77.444$ seconds. Thus independent checking dominates these completed pipelines. The six timeouts in this configuration contain no intermediate phase records, so their limiting phase cannot be identified from the saved output. The shared timeout pattern of the structured methods is not evidence that the relation recurrence itself exhausted the budget. Across their 174 completed pairs, CSP DP has a median optimization-only ratio of $4.79$, while its total-time ratio remains $1.071$.
	
	\begin{table}[t]
		\caption{Median phase times in seconds for completed Relation DP and CSP DP pipelines at $s=4$. Optimization excludes solver construction; checking includes construction and solution of the fresh SMT query. The three medians in a row are computed separately.}
		\label{tab:phase-times}
		\centering\small
		\setlength{\tabcolsep}{4pt}
		\begin{tabular}{@{}lrcrrr@{}}
			\toprule
			Family and size & Method & Completed & Optimization & Checking & Total \\
			\midrule
			Deterministic, $15$ & Relation & 10/10 & 0.0052 & 0.302 & 0.316 \\
			Deterministic, $15$ & CSP & 10/10 & 0.0218 & 0.296 & 0.330 \\
			Deterministic, $63$ & Relation & 10/10 & 0.0146 & 43.428 & 43.468 \\
			Deterministic, $63$ & CSP & 10/10 & 0.1046 & 42.696 & 42.793 \\
			Deterministic, $127$ & Relation & 4/10 & 0.0279 & 77.352 & 77.444 \\
			Deterministic, $127$ & CSP & 4/10 & 0.2402 & 77.826 & 78.146 \\
			Relational, $15$ & Relation & 10/10 & 0.0022 & 0.043 & 0.054 \\
			Relational, $15$ & CSP & 10/10 & 0.0239 & 0.035 & 0.066 \\
			Relational, $63$ & Relation & 10/10 & 0.0053 & 0.053 & 0.084 \\
			Relational, $63$ & CSP & 10/10 & 0.0678 & 0.051 & 0.140 \\
			Relational, $127$ & Relation & 10/10 & 0.0072 & 0.080 & 0.163 \\
			Relational, $127$ & CSP & 10/10 & 0.1318 & 0.081 & 0.295 \\
			\bottomrule
		\end{tabular}
	\end{table}
	
	\begin{table}[t]
		\caption{Completed pipelines and median total time in seconds on the scaling grid. Each entry is completed cases out of ten, followed by the median among completed cases. A completed pipeline returns either an optimal selection or a correct infeasibility decision. Total time includes independent checking; a dash denotes no completed case.}
		\label{tab:scaling-checked}
		\centering
		\small
		\setlength{\tabcolsep}{4pt}
		\begin{tabular}{@{}lrrccc@{}}
			\toprule
			Family & $s$ & $n$ & Relation DP & CSP DP & SMT--CEGIS \\
			\midrule
			Deterministic & $2$ & $15$ & 10/10; 0.049 & 10/10; 0.048 & 10/10; 0.205 \\
			Deterministic & $2$ & $63$ & 10/10; 0.055 & 10/10; 0.057 & 10/10; 2.662 \\
			Deterministic & $2$ & $127$ & 10/10; 0.064 & 10/10; 0.068 & 10/10; 7.362 \\
			Deterministic & $3$ & $15$ & 10/10; 0.064 & 10/10; 0.065 & 10/10; 0.727 \\
			Deterministic & $3$ & $63$ & 10/10; 0.193 & 10/10; 0.216 & 5/10; 55.759 \\
			Deterministic & $3$ & $127$ & 10/10; 0.551 & 10/10; 0.592 & 0/10; -- \\
			Deterministic & $4$ & $15$ & 10/10; 0.316 & 10/10; 0.330 & 10/10; 1.179 \\
			Deterministic & $4$ & $63$ & 10/10; 43.468 & 10/10; 42.793 & 1/10; 226.593 \\
			Deterministic & $4$ & $127$ & 4/10; 77.444 & 4/10; 78.146 & 0/10; -- \\
			\midrule
			Relational & $2$ & $15$ & 10/10; 0.047 & 10/10; 0.047 & 10/10; 0.143 \\
			Relational & $2$ & $63$ & 10/10; 0.055 & 10/10; 0.056 & 10/10; 0.785 \\
			Relational & $2$ & $127$ & 10/10; 0.064 & 10/10; 0.070 & 10/10; 1.518 \\
			Relational & $3$ & $15$ & 10/10; 0.051 & 10/10; 0.056 & 10/10; 0.379 \\
			Relational & $3$ & $63$ & 10/10; 0.066 & 10/10; 0.082 & 10/10; 7.876 \\
			Relational & $3$ & $127$ & 10/10; 0.084 & 10/10; 0.122 & 8/10; 64.989 \\
			Relational & $4$ & $15$ & 10/10; 0.054 & 10/10; 0.066 & 10/10; 0.494 \\
			Relational & $4$ & $63$ & 10/10; 0.084 & 10/10; 0.140 & 8/10; 14.637 \\
			Relational & $4$ & $127$ & 10/10; 0.163 & 10/10; 0.295 & 0/10; -- \\
			\bottomrule
		\end{tabular}
	\end{table}
	
	\begin{table}[t]
		\caption{Scaling-grid optimization times in seconds, conditional on completion of the SMT-checked pipeline. Each cell gives completed records out of ten and their median optimization time; solver construction and answer checking are excluded. Missing phase records prevent identifying whether optimization completed in a timed-out pipeline.}
		\label{tab:scaling-opt-all}
		\centering\small
		\setlength{\tabcolsep}{4pt}
		\begin{tabular}{@{}lrrccc@{}}
			\toprule
			Family & $s$ & $n$ & Relation DP & CSP DP & SMT--CEGIS \\
			\midrule
			Deterministic & $2$ & $15$ & 10/10; 0.0012 & 10/10; 0.0024 & 10/10; 0.1437 \\
			Deterministic & $2$ & $63$ & 10/10; 0.0037 & 10/10; 0.0084 & 10/10; 2.5939 \\
			Deterministic & $2$ & $127$ & 10/10; 0.0057 & 10/10; 0.0119 & 10/10; 7.2851 \\
			Deterministic & $3$ & $15$ & 10/10; 0.0025 & 10/10; 0.0106 & 10/10; 0.6521 \\
			Deterministic & $3$ & $63$ & 10/10; 0.0075 & 10/10; 0.0288 & 5/10; 54.6964 \\
			Deterministic & $3$ & $127$ & 10/10; 0.0091 & 10/10; 0.0476 & 0/10; -- \\
			Deterministic & $4$ & $15$ & 10/10; 0.0052 & 10/10; 0.0218 & 10/10; 0.8550 \\
			Deterministic & $4$ & $63$ & 10/10; 0.0146 & 10/10; 0.1046 & 1/10; 165.2537 \\
			Deterministic & $4$ & $127$ & 4/10; 0.0279 & 4/10; 0.2402 & 0/10; -- \\
			\midrule
			Relational & $2$ & $15$ & 10/10; 0.0012 & 10/10; 0.0026 & 10/10; 0.0846 \\
			Relational & $2$ & $63$ & 10/10; 0.0031 & 10/10; 0.0086 & 10/10; 0.7136 \\
			Relational & $2$ & $127$ & 10/10; 0.0048 & 10/10; 0.0124 & 10/10; 1.4383 \\
			Relational & $3$ & $15$ & 10/10; 0.0015 & 10/10; 0.0120 & 10/10; 0.3169 \\
			Relational & $3$ & $63$ & 10/10; 0.0038 & 10/10; 0.0249 & 10/10; 7.7985 \\
			Relational & $3$ & $127$ & 10/10; 0.0047 & 10/10; 0.0417 & 8/10; 64.8848 \\
			Relational & $4$ & $15$ & 10/10; 0.0022 & 10/10; 0.0239 & 10/10; 0.4308 \\
			Relational & $4$ & $63$ & 10/10; 0.0053 & 10/10; 0.0678 & 8/10; 14.5451 \\
			Relational & $4$ & $127$ & 10/10; 0.0072 & 10/10; 0.1318 & 0/10; -- \\
			\bottomrule
		\end{tabular}
	\end{table}
	
	\subsubsection{Aggregation, censoring, and case composition}
	
	A completed case has status \texttt{optimal} or \texttt{infeasible}. Missing cost fields for infeasibility are not zero costs. Main-grid medians are computed from individual completed records in each configuration, not by averaging medians of the constant and nonconstant strata. A paired ratio uses the same instance and preprocessing setting in numerator and denominator. Timeouts are included in completion counts but excluded from finite-time ratios; those ratios are conditional on common completion and are not extrapolated to the missing cases.
	
	The 104 finite optima found by Relation DP include 22 constant-result cases and 82 nonconstant cases. SMT--CEGIS completes all 22 constant cases and 54 of those 82 nonconstant cases. Of the 70 infeasible cases, it completes 56. Corresponding median SMT-to-relation total-time ratios are $5.49$ over all 76 jointly completed finite optima and $47.66$ over the 56 jointly completed infeasibility cases. These strata explain why a pooled ratio alone is not an adequate account of acquisition optimization.
	
	The repeated-timing subset yields complete triplets for all 30 Relation DP and CSP DP cases and for 23 SMT--CEGIS cases. The median within-case coefficients of variation of total time are $1.12\%$, $1.09\%$, and $0.56\%$, respectively. Seven first SMT repetitions time out and the fourteen remaining repetitions of those cases are not executed. Repetitions are summarized within each case before any across-case aggregation. They are not additional independent instances.
	
	For repeated timings, three completed runs are first reduced to one median per case. Table~\ref{tab:timing-data} then takes a median over those per-case medians. The coefficient of variation uses the sample standard deviation across the three repetitions divided by their mean. A failed first repetition causes the two remaining repetitions to be recorded as \texttt{not\_run\_after\_failure}; these are not additional timeouts. Runtime variation is described, not used to infer a statistically significant ranking of algorithms.
	
	\begin{table}[t]
		\caption{Repeated-timing subset at $n=63$. Each entry gives complete three-run triplets out of five and the median of their within-case median total times in seconds. Incomplete triplets are excluded from the timing statistic.}
		\label{tab:timing-data}
		\centering\small
		\setlength{\tabcolsep}{7pt}
		\begin{tabular}{@{}lrccc@{}}
			\toprule
			Family & $s$ & Relation DP & CSP DP & SMT--CEGIS \\
			\midrule
			Deterministic & $2$ & 5/5; 0.053 & 5/5; 0.056 & 5/5; 4.525 \\
			Deterministic & $3$ & 5/5; 0.205 & 5/5; 0.224 & 3/5; 56.846 \\
			Deterministic & $4$ & 5/5; 41.898 & 5/5; 42.127 & 0/5; -- \\
			Relational & $2$ & 5/5; 0.054 & 5/5; 0.057 & 5/5; 1.478 \\
			Relational & $3$ & 5/5; 0.066 & 5/5; 0.082 & 5/5; 8.497 \\
			Relational & $4$ & 5/5; 0.083 & 5/5; 0.138 & 5/5; 18.774 \\
			\bottomrule
		\end{tabular}
	\end{table}
	\begin{table}[t]
		\caption{Contextual-index construction with five cost assignments per size. Peak table sizes are constant across those assignments. Times are medians of completed total pipeline times in seconds. The generic closed-model CSP computation need not retain the unrestricted contextual interface.}
		\label{tab:index-data}
		\centering\small
		\setlength{\tabcolsep}{4pt}
		\begin{tabular}{@{}rrrrrrr@{}}
			\toprule
			$s$ & $2^{\binom{s}{2}}$ & Relation peak & CSP peak & Relation time & CSP time & SMT time \\
			\midrule
			$2$ & 2 & 2 & 2 & 0.0444 & 0.0447 & 0.0945 \\
			$3$ & 8 & 8 & 4 & 0.0470 & 0.0459 & 0.1637 \\
			$4$ & 64 & 64 & 16 & 0.0479 & 0.0504 & 0.2708 \\
			$5$ & 1024 & 1024 & 256 & 0.0725 & 0.0801 & 0.7755 \\
			\bottomrule
		\end{tabular}
	\end{table}
	
	\subsubsection{Context batches and retained measurements}
	\label{app:smt-context-batches}
	
	The reuse study fixes ten trimmed 31-node deterministic models, five for each of $s=3$ and $s=4$, and samples a sequence of twenty observation-free unary contexts for each model. A context restricts the permitted boundary states and supplies a Boolean result decoder. Contexts are sampled with replacement, so a sequence can contain repeated contexts. Relation DP builds its root cost table once and scans it for each context. SMT--CEGIS reuses its base solver and paired encoding, but reconstructs the hitting-set master problem for each query. The observation catalogue and costs remain fixed throughout a sequence.

	All ten Relation DP batches finish; nine of the ten SMT batches finish. For $s=3$, the median cumulative Relation DP time rises from $0.00665$ seconds after one context to $0.00978$ seconds after twenty, while SMT--CEGIS rises from $2.163$ to $64.766$ seconds. For the completed $s=4$ batches, the respective twenty-context medians are $0.01797$ and $200.249$ seconds. The latter medians use different cohorts, as Appendix~H.2.5 makes explicit. Every one of the 180 context answers available from both methods has the same finite optimum cost.
	
	The twenty-context sequence shares one 300-second worker budget. If a batch times out, the runner records that failure at all twenty prefixes and retains no partial measurements. These entries therefore represent one censored batch, not twenty independent timeouts or evidence that its first context alone exceeded the limit. Reuse records also omit the separate post-optimization checking phase used in the scaling grid. These batches compare the two implemented reuse strategies. The matched cached-versus-rebuilt and cached-CSP comparisons in Section~\ref{sec:exp3} isolate profile reuse and representation costs.
	
	\begin{table}[t]
		\caption{Cumulative time in seconds for the first $c$ contexts of each completed twenty-context batch. The initial profile or SMT encoding is included. There are five base models at each $s$; one entire SMT batch at $s=4$ timed out and supplied no prefix measurements. The two methods' medians therefore use five and four batches, respectively, in that group.}
		\label{tab:reuse}
		\centering
		\small
		\setlength{\tabcolsep}{7pt}
		\begin{tabular}{@{}rrcccc@{}}
			\toprule
			$s$ & $c$ & Relation batches & Relation DP & SMT batches & SMT--CEGIS \\
			\midrule
			$3$ & $1$ & 5/5 & 0.00665 & 5/5 & 2.163 \\
			$3$ & $5$ & 5/5 & 0.00737 & 5/5 & 16.697 \\
			$3$ & $10$ & 5/5 & 0.00819 & 5/5 & 34.282 \\
			$3$ & $20$ & 5/5 & 0.00978 & 5/5 & 64.766 \\
			\midrule
			$4$ & $1$ & 5/5 & 0.01597 & 4/5 & 8.870 \\
			$4$ & $5$ & 5/5 & 0.01642 & 4/5 & 43.462 \\
			$4$ & $10$ & 5/5 & 0.01695 & 4/5 & 92.735 \\
			$4$ & $20$ & 5/5 & 0.01797 & 4/5 & 200.249 \\
			\bottomrule
		\end{tabular}
	\end{table}
	
	Each reuse base is a trimmed deterministic tree with $n=31$ and fixed observations and costs. Context generation uses the base seed offset $731$. For each query, a subset of at least two root states is sampled, each retained state is mapped to a Boolean context-root state, and the decoder is forced to contain both values. Queries are sampled with replacement. Restriction and decoding are the only context operations; context-local observations, changes to the subtree, and changes to acquisition costs are not tested.
	
	Relation DP builds the complete root cost table once. Each query removes entries whose relations intersect the context's forbidden state pairs and chooses a minimum-cost remaining entry. SMT--CEGIS retains its base SMT solver and uses temporary context assertions, while starting a new hitting-set master for each query. It does not memoize completed answers for duplicate contexts. Consequently, the comparison is between these two implemented strategies, not between caching and no caching with an otherwise identical solver.
	
	Each full sequence has one 300-second limit. At $s=4$, seed $1001$ times out for SMT--CEGIS; the runner supplies no partial prefix data from that batch. Appendix~H.2.5 therefore uses only completed batches at every prefix. The available answers from both methods agree for all 180 shared contexts across nine batches. The reuse path does not execute the independent post-optimization oracle used in the main grid, and its \texttt{verified} field is empty. Its cumulative times cannot be compared directly with the independently checked pipeline times as though the measurement boundaries were identical.

	\subsubsection{Root-table accounting and finite interface checks}
	\label{app:root-accounting}
	The twenty contextual-index inputs were regenerated with the documented decoder and their hashes matched the recorded inputs. The root-filtered check leaves all nonroot recurrence tables unchanged and discards insufficient root candidates before insertion. Its largest completed node table has $2,4,16,256$ entries at $s=2,3,4,5$, respectively, matching the paired-CSP counts; all twenty optimum costs agree. In the pairwise construction of the binary tree above the gadgets, the larger root child contains $2,4,8$ gadgets for $s=3,4,5$. These tables account for the remaining peaks. The reported full-profile peaks count all root relations and were predicted by the construction. Neither set of counts measures total memory or establishes a timing advantage.
	
	Parent-fiber projection with the fixed parity decoder was also checked on these twenty inputs and the one hundred controlled-reuse base models. Each projected optimum was compared with the complete root profile, and the returned selection underwent a fresh finite-state two-run check. All $120$ comparisons agree. These checks use a fixed decoder on each base and do not claim unrestricted reuse of its parent-fiber interfaces. Enumeration on the positive-cost all-relations construction gives the restricted cost-profile counts $2,7,26,91$ in Appendix~D.3.1. These are correctness and table-size checks, not additional timing samples.
	
	The available peak-resident-memory fields describe the full SMT-checked worker, including shared runtime and checking allocations. Across completed quotient-preprocessed records, the medians are 183.23 MiB for Relation DP (174 records), 183.34 MiB for CSP DP (174 records), 202.40 MiB for SMT--CEGIS (132 records). They are not optimization-only memory measurements, and missing worker data are not assigned zero memory.
	
	\subsubsection{Reproducibility material}
	\label{app:reproducibility}
	The available correctness records include per-method costs and selections, configuration-level discrepancy counts, bytecode executions, and contextual-index counts. The scaling records include per-instance status, exact cost units, selected observations, available phase timings, model hashes, and repetition and reuse records. The execution manifests, saved scaling-instance JSON files, and the complete per-subset reference-table directories for these two studies are not included in the available archive. In particular, their recorded timings cannot be assigned the hardware and software environment of the controlled-reuse study. The missing environment and input records limit exact runtime reproduction; aggregate agreement is not a substitute for those records. The scaling generator places its measured generation duration in model metadata included in the model hash. Recreating a seed without that duration does not recover the recorded hash; the reconstructed file must not be silently substituted for a saved input. The contextual-index generator does not have this timing-field obstacle.
	
	The contextual-index generator fixes the decoder to $\rho(j)=j\bmod 2$ on implementation labels $0,\ldots,s-1$. Regenerating its twenty size--cost instances reproduces all twenty model hashes recorded with their timings. These labels correspond to $1,\ldots,s$ in the theorem after a fixed relabeling; the decoder must be interpreted on the implementation labels. The decoded-pair criterion, not the numeric spelling of a state, determines the closed optimization. This hash check establishes the index inputs and decoder but does not recover the scaling-study execution environment.
	
	For controlled reuse, the retained materials include all $100$ model--context JSON files, expected answers, complete and frontier root profiles, and per-query records. The repeated-timing archive contains \texttt{runs.csv}, \texttt{queries.csv}, \texttt{build\_stages.csv}, \texttt{per\_base.csv}, \texttt{summary.csv}, and a manifest with configuration, source and input hashes, and execution environment. These files distinguish $8{,}000$ jobs from $2{,}680$ model--context tasks and retain optimization-completion and checking-completion status separately. All numerical tables are computed from unrounded records; displayed values at different precisions are not obtained by rounding one printed table into another.
	
	\subsubsection{Profile-reduction reference checks}
	\label{app:profile-checks}
	The profile-reduction suite contains $19$ finite configurations with $412$ enumerated observation subsets. Its reference procedure enumerates complete runs and groups them by the values of the selected observations, independently of the optimization recurrence. For every possible conflict relation at the boundary, it minimizes over all subset costs and compares the answer with full Relation DP, frontier Relation DP, and paired CSP. All $1{,}800$ solver--context comparisons agree, including infeasibility and reconstructed costs. The configurations cover zero costs, duplicate observations, an insufficient catalogue, and nontransitive compatibility relations. The suite also checks that removing each retained frontier relation changes the optimum for its corresponding separating context.
	
	The contextual-index constructions are evaluated at $s=2,3,4,5$ under positive costs and under all-zero costs, giving $2(2+8+64+1024)=2{,}196$ subset--relation checks. The positive-cost profiles retain every relation on their frontier, whereas zero costs permit all but the identity relation to be removed. Literal tagged contexts are constructed for every conflict relation at these sizes, giving $1{,}098$ checks of the context realization. These counts are separate from the $1{,}098$ selected-subset checks reported for the contextual-index sweep: cost assignments and context realizations do not constitute independent model samples. The profile suite and the bytecode check pass without a discrepancy. Their timings are not combined with performance measurements.
	
	\subsubsection{Controlled-reuse models, contexts, and measurements}
	\label{app:controlled-reuse}
	The controlled-reuse models use balanced full binary trees with postorder node indices and states $\{0,\ldots,s-1\}$ at each node. The five $(s,n)$ settings are $(3,31)$, $(3,63)$, $(4,31)$, $(4,63)$, and $(5,15)$, with seeds $1000$--$1009$ in each of the deterministic and feasible relational families. Generation uses Python's seeded pseudorandom generator. Each leaf admits every state. Internal child-state tuples are shuffled; the first $s$ tuples receive a permutation of the $s$ output states, and the remaining tuples receive sampled outputs. Consequently every state is reachable. At a nonroot internal node of the feasible relational family, a second sampled output is considered independently with probability $0.2$ and retained when distinct. The root transition remains functional.
	
	Every leaf and every node with a nonfunctional transition receives an identity observation. Each remaining nonroot internal node receives a parity observation with probability $0.5$; there is no root observation. Full-catalogue sufficiency follows because observed leaves and observed nondeterministic outputs determine every other node through functional transitions. Costs use seed offset $91$ and are integer units sampled uniformly from $1$--$192$, each unit representing $1/8$. All optimization and witness-cost comparisons use exact Python integers. No floating-point arithmetic is used for state relations, costs, or optimality decisions. The measured models are validated as trimmed, and no quotient preprocessing is applied.
	
	Observation-free contexts enumerate assignments of exclusion, result $0$, or result $1$ to each boundary state, retaining assignments that use both result labels. Their keys are the unordered cross-result pairs, so complementing the labels gives the same test. Tagged contexts are drawn from the nonempty conflict relations that cannot be represented by any of these observation-free tests. Each context family contributes at most twenty distinct keys. The resulting batches have seven keys at $s=3$ and forty at $s=4,5$. The two families share no key. Context order is shuffled with seed offset $731$ and then held fixed for every method. Each tagged context selects a zero-cost tag observation and uses the literal transitions in Appendix~D.3.
	
	Full cached Relation DP constructs the complete root cost profile once. Rebuilt Relation DP constructs the same profile separately for each context. Cached frontier Relation DP applies cost-aware dominance deletion after each local observation update and each node composition. Cached paired CSP explicitly joins ordered transition pairs, filters them by local observation equalities, and projects onto paired boundary states; it retains the unrestricted boundary profile rather than filtering for one fixed result at the root. This differs from the closed-root CSP computation in the scaling grid. All methods share input tables, cost units, and the final conflict-profile scan. Equal-cost candidates are ordered by their selection masks for deterministic reconstruction. The theorem requires some minimizing selection, not agreement on a prescribed tie-breaking choice.
	
	The fresh checker builds reachable ordered state pairs from the unpruned model for the returned fixed selection, verifies that no pair belongs to the context conflict relation, and recomputes the selected cost. It neither reads an optimization profile nor uses the bitmask lifting implementation. It checks sufficiency and witness-cost consistency, not minimum cost. For large instances, optimality is checked by agreement between implementations; no independently verified optimum proof object is claimed. For all $100$ bases, the saved complete Relation DP and paired-CSP root profiles agree exactly, and the saved frontier equals the cost-nondominated subfamily of the full profile.
	
	The timing manifest identifies an Intel Core i9-10900X processor at $3.70$ GHz, Python $3.11.5$, and Linux $7.0.0$ with glibc $2.39$. The implementation uses only the Python standard library, without a GPU or an SMT solver. Each of the four methods is measured ten times per base under each of two protocols, giving $8{,}000$ fresh-process jobs. Jobs are ordered in repetition blocks; each block contains all base--method--protocol combinations, shuffled using seed $731922$. Each job is pinned to one available CPU core, with a $120$-second budget and an $8$-GiB address-space limit. All jobs complete optimization and post-optimization checking.
	
	The first-build protocol performs no solver warm-up in its fresh process; it does not reset hardware caches. The prewarmed protocol performs three untimed solver constructions, profile builds, and complete query scans. Every method receives the same number of warm-up builds, including the rebuilding method. Garbage collection is requested before measurement and remains enabled. Model loading, validation, expected-answer loading, warm-up, process startup, logging, and object destruction outside the timed calls are excluded from optimization time. Constructor, profile-building, and query-scanning calls are timed with a nanosecond monotonic counter. Their sum is the reported optimization time. The rebuilt method repeats the constructor and profile-building calls for each context; cached methods execute them once.
	
	Every measured batch finishes its query scans before checking begins. The checking phase compares costs and selections with the retained reference answers and then independently propagates exact ordered state pairs for each fixed selection. Optimization completion is written before checking so that a later checking failure would remain distinguishable. The archive records $214{,}400$ query answers and $59{,}600$ measured builds. All costs and selections agree across methods, protocols, and repetitions for every model--context task. The fixed-selection check establishes sufficiency and cost consistency, not a proof that no cheaper selection exists. Objective validation rests on the exhaustive small-instance checks and the separate optimization implementations.
	
	The profile-validation measurement uses $400$ method batches and $10{,}720$ answers on these same inputs, with checking after each query. Those records establish complete-profile agreement and compression counts. Their interleaved-checking times are not pooled with the repeated-timing protocol, which checks after the batch. Consequently, differences between the two measurement schedules cannot be attributed solely to warm-up. The timing tables below use only the repeated measurements.
	
	For each base, protocol, and repetition, a method's optimization time is divided by the matching full cached Relation DP time. The median of ten paired ratios gives one value per base; tables then report the median across ten bases in each family--state--size setting. Percentile confidence intervals use $2{,}000$ resamples of those ten base values, with seed $731923$. Contexts and timing repetitions are not treated as independent base models. Absolute phase times are first reduced to a median within each base and then across bases. Separately computed phase medians need not add to the median of their sum. Checked-time ratios use optimization plus post-batch checking for both methods, with the same within-base aggregation.
	
	Within-base timing variation is summarized by the sample standard deviation of ten optimization times divided by their mean. The median coefficients of variation across bases range from $0.39\%$ to $2.22\%$ over the prewarmed setting--method combinations, compared with $0.41\%$ to $20.80\%$ for first-build measurements. These ranges describe setting-level medians rather than every individual job. For the rebuilding method, construction cost per build is its total constructor and profile-building time divided by the context count. Paired with the cached method's single construction, the setting medians range from $0.961$ to $0.994$ in first-build measurements and from $0.986$ to $1.002$ after warm-up. This supports near-proportional repeated construction cost under this protocol, although the experiment does not isolate the source of deviations in the shortest timings.
	
	Peak entries count the largest completed node table, and summed entries add completed node-table sizes over the tree. Neither is a byte-level peak-memory measurement. Relation combinations count child-profile tuples considered before combining with local equality choices. Dominated-entry removals include separate deletion events during local scans and node compositions; the total $1{,}214$ is not a count of root relations removed. Compression is measured once per base, not once per context or timing repetition. The $100$-base compression summaries are descriptive summaries of this experimental grid.
	
	\begin{table}[t]
		\caption{First-build optimization-time ratios with pointwise $95\%$ bootstrap intervals, relative to full cached Relation DP. D denotes deterministic and R feasible relational models. Each setting has ten bases and ten repetitions per method; resampling is over the per-base median paired ratios.}
		\label{tab:controlled-first-ratios}
		\centering\small
		\setlength{\tabcolsep}{4pt}
		\begin{tabular}{@{}crrccc@{}}
			\toprule
			Family & $s$ & $n$ & Rebuilt relation & Cached CSP & Cached frontier \\
			\midrule
			D & $3$ & $31$ & 6.698 [6.672, 6.717] & 4.051 [3.961, 4.137] & 1.053 [1.016, 1.060] \\
			D & $3$ & $63$ & 6.858 [6.834, 6.865] & 4.202 [4.023, 4.267] & 1.045 [1.027, 1.052] \\
			D & $4$ & $31$ & 39.294 [39.200, 39.448] & 5.836 [5.360, 6.195] & 0.925 [0.898, 0.987] \\
			D & $4$ & $63$ & 39.603 [39.522, 39.739] & 6.158 [5.828, 6.508] & 0.922 [0.889, 0.939] \\
			D & $5$ & $15$ & 38.875 [38.691, 38.933] & 4.677 [4.150, 5.754] & 0.993 [0.945, 1.012] \\
			R & $3$ & $31$ & 6.705 [6.664, 6.746] & 4.626 [4.579, 4.773] & 0.960 [0.948, 0.972] \\
			R & $3$ & $63$ & 6.859 [6.841, 6.894] & 4.956 [4.879, 5.074] & 0.957 [0.946, 0.973] \\
			R & $4$ & $31$ & 39.123 [39.054, 39.362] & 6.278 [5.949, 6.476] & 0.872 [0.855, 0.903] \\
			R & $4$ & $63$ & 39.521 [39.411, 39.579] & 6.530 [6.366, 6.837] & 0.870 [0.861, 0.891] \\
			R & $5$ & $15$ & 38.878 [38.789, 39.001] & 5.509 [5.074, 6.020] & 0.915 [0.888, 0.936] \\
			\bottomrule
		\end{tabular}
	\end{table}

	\begin{table}[t]
		\caption{Prewarmed optimization-time ratios with pointwise $95\%$ bootstrap intervals, relative to full cached Relation DP. D denotes deterministic and R feasible relational models. Each setting has ten bases and ten repetitions per method; resampling is over the per-base median paired ratios.}
		\label{tab:controlled-all-ratios}
		\centering\small
		\setlength{\tabcolsep}{4pt}
		\begin{tabular}{@{}crrccc@{}}
			\toprule
			Family & $s$ & $n$ & Rebuilt relation & Cached CSP & Cached frontier \\
			\midrule
			D & $3$ & $31$ & 6.877 [6.868, 6.891] & 4.157 [4.001, 4.241] & 1.044 [1.015, 1.052] \\
			D & $3$ & $63$ & 6.945 [6.916, 6.964] & 4.280 [4.049, 4.371] & 1.037 [1.024, 1.046] \\
			D & $4$ & $31$ & 39.810 [39.729, 39.903] & 5.903 [5.386, 6.365] & 0.922 [0.910, 0.981] \\
			D & $4$ & $63$ & 39.817 [39.737, 39.978] & 6.165 [5.890, 6.497] & 0.921 [0.888, 0.940] \\
			D & $5$ & $15$ & 39.432 [39.371, 39.522] & 4.735 [4.190, 5.809] & 0.992 [0.941, 1.009] \\
			R & $3$ & $31$ & 6.893 [6.863, 6.904] & 4.748 [4.716, 4.872] & 0.957 [0.942, 0.965] \\
			R & $3$ & $63$ & 6.952 [6.942, 6.962] & 5.043 [4.950, 5.156] & 0.951 [0.942, 0.964] \\
			R & $4$ & $31$ & 39.549 [39.479, 39.632] & 6.344 [5.983, 6.502] & 0.866 [0.850, 0.900] \\
			R & $4$ & $63$ & 39.716 [39.609, 39.837] & 6.487 [6.354, 6.861] & 0.866 [0.862, 0.888] \\
			R & $5$ & $15$ & 39.433 [39.298, 39.478] & 5.551 [5.134, 6.179] & 0.910 [0.885, 0.932] \\
			\bottomrule
		\end{tabular}
	\end{table}

	\begin{table}[t]
		\caption{Full cached Relation DP phase times in milliseconds. First denotes first-build and Warm prewarmed measurement. Scans and checking cover the entire seven- or forty-context batch, not one query. Each phase uses nested medians over repetitions and bases; Checked is the median sum of optimization and checking, so the printed phase medians need not add to it.}
		\label{tab:controlled-absolute}
		\centering\small
		\setlength{\tabcolsep}{4pt}
		\begin{tabular}{@{}lcrrrrrrr@{}}
			\toprule
			Protocol & Family & $s$ & $n$ & Constructor & Build & Scans & Checking & Checked \\
			\midrule
			First & D & $3$ & $31$ & 0.710 & 0.884 & 0.010 & 7.355 & 8.929 \\
			First & D & $3$ & $63$ & 1.428 & 1.801 & 0.010 & 15.363 & 18.637 \\
			First & D & $4$ & $31$ & 2.096 & 2.472 & 0.037 & 127.819 & 132.284 \\
			First & D & $4$ & $63$ & 4.287 & 5.136 & 0.036 & 267.154 & 276.535 \\
			First & D & $5$ & $15$ & 2.431 & 1.862 & 0.039 & 141.813 & 146.654 \\
			First & R & $3$ & $31$ & 0.870 & 0.786 & 0.010 & 8.925 & 10.622 \\
			First & R & $3$ & $63$ & 1.722 & 1.552 & 0.009 & 18.975 & 22.249 \\
			First & R & $4$ & $31$ & 2.654 & 1.988 & 0.036 & 155.441 & 160.221 \\
			First & R & $4$ & $63$ & 5.551 & 3.994 & 0.035 & 338.136 & 347.804 \\
			First & R & $5$ & $15$ & 3.153 & 1.700 & 0.041 & 171.728 & 176.570 \\
			\midrule
			Warm & D & $3$ & $31$ & 0.687 & 0.853 & 0.008 & 7.365 & 8.900 \\
			Warm & D & $3$ & $63$ & 1.406 & 1.781 & 0.008 & 15.395 & 18.608 \\
			Warm & D & $4$ & $31$ & 2.060 & 2.462 & 0.033 & 127.931 & 132.280 \\
			Warm & D & $4$ & $63$ & 4.255 & 5.106 & 0.032 & 265.460 & 274.583 \\
			Warm & D & $5$ & $15$ & 2.392 & 1.844 & 0.032 & 141.443 & 145.936 \\
			Warm & R & $3$ & $31$ & 0.842 & 0.761 & 0.008 & 8.893 & 10.532 \\
			Warm & R & $3$ & $63$ & 1.698 & 1.528 & 0.008 & 18.940 & 22.168 \\
			Warm & R & $4$ & $31$ & 2.635 & 1.961 & 0.033 & 155.360 & 159.996 \\
			Warm & R & $4$ & $63$ & 5.512 & 3.993 & 0.032 & 336.768 & 346.376 \\
			Warm & R & $5$ & $15$ & 3.102 & 1.672 & 0.034 & 171.615 & 176.450 \\
			\bottomrule
		\end{tabular}
	\end{table}

	\begin{table}[t]
		\caption{Checked-time ratios relative to full cached Relation DP and per-build construction ratios. Checked time adds post-batch answer checking, not process startup or warm-up. The last column compares mean construction time per rebuilt profile with the cached method\textquotesingle s single construction, using paired repetitions and bases.}
		\label{tab:controlled-checked}
		\centering\small
		\setlength{\tabcolsep}{4pt}
		\begin{tabular}{@{}lcrrcccc@{}}
			\toprule
			Protocol & Family & $s$ & $n$ & Rebuilt relation & Cached CSP & Cached frontier & Per build \\
			\midrule
			First & D & $3$ & $31$ & 2.027 & 1.548 & 1.007 & 0.961 \\
			First & D & $3$ & $63$ & 2.012 & 1.560 & 1.010 & 0.982 \\
			First & D & $4$ & $31$ & 2.330 & 1.162 & 0.993 & 0.990 \\
			First & D & $4$ & $63$ & 2.306 & 1.177 & 0.991 & 0.994 \\
			First & D & $5$ & $15$ & 2.097 & 1.098 & 1.004 & 0.980 \\
			First & R & $3$ & $31$ & 1.905 & 1.571 & 0.992 & 0.962 \\
			First & R & $3$ & $63$ & 1.867 & 1.589 & 0.996 & 0.982 \\
			First & R & $4$ & $31$ & 2.110 & 1.157 & 0.998 & 0.986 \\
			First & R & $4$ & $63$ & 2.056 & 1.152 & 0.999 & 0.991 \\
			First & R & $5$ & $15$ & 2.044 & 1.126 & 0.996 & 0.980 \\
			\midrule
			Warm & D & $3$ & $31$ & 2.023 & 1.553 & 1.009 & 0.986 \\
			Warm & D & $3$ & $63$ & 2.002 & 1.559 & 1.004 & 0.994 \\
			Warm & D & $4$ & $31$ & 2.332 & 1.170 & 0.997 & 1.002 \\
			Warm & D & $4$ & $63$ & 2.320 & 1.178 & 0.998 & 0.999 \\
			Warm & D & $5$ & $15$ & 2.103 & 1.104 & 1.001 & 0.993 \\
			Warm & R & $3$ & $31$ & 1.905 & 1.574 & 0.995 & 0.988 \\
			Warm & R & $3$ & $63$ & 1.864 & 1.594 & 0.995 & 0.995 \\
			Warm & R & $4$ & $31$ & 2.116 & 1.155 & 0.998 & 0.996 \\
			Warm & R & $4$ & $63$ & 2.058 & 1.149 & 0.999 & 0.996 \\
			Warm & R & $5$ & $15$ & 2.027 & 1.124 & 0.997 & 0.992 \\
			\bottomrule
		\end{tabular}
	\end{table}

	\begin{table}[t]
		\caption{Median per-base percentage reductions from full to frontier Relation DP. Each setting has ten bases. Entry counts describe explicit node tables, not memory bytes; combinations count considered child-profile tuples.}
		\label{tab:controlled-compression}
		\centering\small
		\setlength{\tabcolsep}{7pt}
		\begin{tabular}{@{}crrrrrr@{}}
			\toprule
			Family & $s$ & $n$ & Root & Peak & Summed & Combinations \\
			\midrule
			D & $3$ & $31$ & 0.00 & 18.33 & 4.04 & 8.76 \\
			D & $3$ & $63$ & 0.00 & 8.33 & 3.45 & 7.47 \\
			D & $4$ & $31$ & 16.67 & 20.83 & 10.82 & 25.25 \\
			D & $4$ & $63$ & 0.00 & 28.64 & 11.47 & 26.07 \\
			D & $5$ & $15$ & 0.00 & 0.00 & 2.56 & 6.06 \\
			R & $3$ & $31$ & 12.50 & 20.00 & 16.37 & 29.48 \\
			R & $3$ & $63$ & 0.00 & 20.00 & 16.66 & 30.41 \\
			R & $4$ & $31$ & 36.67 & 40.97 & 25.53 & 43.56 \\
			R & $4$ & $63$ & 20.00 & 40.18 & 24.86 & 45.02 \\
			R & $5$ & $15$ & 40.00 & 29.17 & 23.26 & 39.23 \\
			\bottomrule
		\end{tabular}
	\end{table}
	
	\clearpage

\end{document}